\documentclass[a4paper,11pt]{article}
\usepackage{jheppub}

\usepackage[most]{tcolorbox}
\usepackage{blkarray, bigstrut} %
\usepackage[english]{babel}
\usepackage{amsmath}
\usepackage{microtype}
\usepackage[dvipsnames]{xcolor}
\usepackage{esint}
\usepackage{babel}
\usepackage{color}
\usepackage{enumitem}
\usepackage{subfigure}

\usepackage{float}
\usepackage[noabbrev]{cleveref}
\usepackage{bbold}
\usepackage{amsfonts}
\usepackage{amssymb}
\usepackage{amsthm}
\usepackage{enumitem}
\usepackage{shuffle}
\usepackage{comment}
\usepackage{cancel}
\usepackage{blkarray}
\usepackage{multirow}
\usepackage{subfigure}
\usepackage{longtable}
\usepackage{savesym}
\savesymbol{div}
\usepackage{physics}
\restoresymbol{TXF}{div}
\usepackage{tikz}
\usepackage{tikz-3dplot}
\usepackage{xcolor}
\usetikzlibrary{patterns, decorations.markings, arrows}
\usetikzlibrary{arrows.meta}
\usepackage{mathtools}
\usepackage[export]{adjustbox}
\usepackage{tcolorbox}
\usepackage{soul}
\usepackage{xcolor}

\usetikzlibrary{snakes}
\usetikzlibrary{calc}
\usetikzlibrary{decorations}

\newcommand{\cO}{{\cal O}}

\renewcommand{\a}{\alpha}

\newcommand{\la}{\lambda}
\newcommand{\tl}{\widetilde{\lambda}}

\tikzset{
  rarrow/.style={
    decoration={,
      markings,
      mark=at position 0.65 with {\arrow{latex}}},
    postaction={decorate}
  },
  larrow/.style={
    decoration={,
      markings,
      mark=at position 0.55 with {\arrow{latex reversed}}
    },
    postaction={decorate}
  }
}

\tikzset{
  intRarrow/.style={
    decoration={
      markings,
      mark=at position 0.65 with {\arrow{latex}}
    },
    postaction={decorate}
  },
  intLarrow/.style={
    decoration={
      markings,
      mark=at position 0.55 with {\arrow{latex reversed}}
    },
    postaction={decorate}
  },
  extRarrow/.style={
    decoration={
      markings,
      mark=at position 0.7 with {\arrow{latex}}
    },
    postaction={decorate}
  },
  extLarrow/.style={
    decoration={
      markings,
      mark=at position 0.6 with {\arrow{latex reversed}}
    },
    postaction={decorate}
  }
}

\definecolor{mygreen}{RGB}{0,100,0}

\newcommand{\ab}[1]{\langle #1 \rangle}
\newcommand{\Sb}[1]{[ #1 ]}

\newcommand{\blackdot}[0]{\begin{tikzpicture}
	\draw[fill] (0,0) circle(2pt);
\end{tikzpicture}}

\newcommand{\whitedot}[0]{\begin{tikzpicture}
	\draw[thick] (0,0) circle(2pt);
\end{tikzpicture}}

\definecolor{mygreen}{RGB}{0,100,0}

\tikzset{
  rarrow/.style={
    decoration={,
      markings,
      mark=at position 0.65 with {\arrow{latex}}},
    postaction={decorate}
  },
  larrow/.style={
    decoration={,
      markings,
      mark=at position 0.55 with {\arrow{latex reversed}}
    },
    postaction={decorate}
  }
}

\tikzset{
  intRarrow/.style={
    decoration={
      markings,
      mark=at position 0.65 with {\arrow{latex}}
    },
    postaction={decorate}
  },
  intLarrow/.style={
    decoration={
      markings,
      mark=at position 0.55 with {\arrow{latex reversed}}
    },
    postaction={decorate}
  },
  extRarrow/.style={
    decoration={
      markings,
      mark=at position 0.7 with {\arrow{latex}}
    },
    postaction={decorate}
  },
  extLarrow/.style={
    decoration={
      markings,
      mark=at position 0.6 with {\arrow{latex reversed}}
    },
    postaction={decorate}
  }
}

\def\UVroutingCenteredArrow#1{%
  \pgfarrowtotallength{#1}%
  \pgfgetlastxy{\UVroutingArrowLength}{\UVroutingArrowUnused}%
  \pgfmathsetlengthmacro{\UVroutingArrowHalfLength}{0.5*\UVroutingArrowLength}%
  \pgftransformxshift{\UVroutingArrowHalfLength}%
  \arrow{#1}%
}
\tikzset{
  uv routing gluon/.style={draw=black,very thick},
  uv routing fermion/.style={draw=blue,very thick},
  uv routing scalar/.style={draw=black,very thick,dashed},
  uv routing out/.style={postaction={decorate},decoration={markings,
    mark=at position 0.5 with {\arrow{latex}}}},
  uv routing in/.style={postaction={decorate},decoration={markings,
    mark=at position 0.5 with {\arrow{latex reversed}}}},
  uv routing leg one/.style={postaction={decorate},decoration={markings,
    mark=at position 0.75 with {\arrow{latex}}}},
  uv routing box out/.style={postaction={decorate},decoration={markings,
    mark=at position 0.5 with {\UVroutingCenteredArrow{latex}}}},
  uv routing box in/.style={postaction={decorate},decoration={markings,
    mark=at position 0.5 with {\UVroutingCenteredArrow{latex reversed}}}},
  uv routing cross out/.style={postaction={decorate},decoration={markings,
    mark=at position 0.30 with {\arrow{latex}}}},
  uv routing cross in/.style={postaction={decorate},decoration={markings,
    mark=at position 0.30 with {\arrow{latex reversed}}}}
}

\newcommand{\RUV}{\mathcal{R}_{\mathrm{UV}}}
\newcommand{\Otw}{\Omega_{\mathrm{tw}}}

\preprint{MPP-2026-223}
\title{QCD Leading Singularities from On-Shell Diagrams and Grassmannian Integrals}
\author{S\'{e}rgio Carr\^{o}lo,}
\author{Qinglin Yang}

\affiliation{Max-Planck-Institut f\"{u}r Physik, Werner-Heisenberg-Institut, Boltzmannstr.8, 85748 Garching, Germany}

\emailAdd{scarrolo@mpp.mpg.de}
\emailAdd{qlyang@mpp.mpg.de}

\abstract{ 
We study leading singularities in quantum chromodynamics using on-shell diagrams. 
We start by showing how these correspond to differential forms in the Grassmannian $Gr(k,n)$ thereby extending the previous formulation of gluon amplitudes in pure Yang-Mills of Arkani-Hamed et al. to non-supersymmetric gauge theories with arbitrary matter content. This extension amounts to a simple deformation in which each edge is assigned an exponent depending on the corresponding particle type.  We then study this formula through examples and discuss how to generate higher-loop diagrams by applying BCFW bridges and inverse-soft factors. The resulting forms have higher-order poles associated with the ultraviolet behavior of the loop integrand. We extend a previous construction relating residues at these poles to derivatives of lower-loop non-planar on-shell diagrams and provide a simpler and complete classification of such operators.  Finally, we study the structure of leading singularities in QCD at all loop orders. We prove that, at four points, they span a finite-dimensional space, for which we construct a complete basis through a loop-by-loop analysis. We further establish an analogous result at higher multiplicities for a class of diagrams that we call generalized ladders. Remarkably, the expressions for these leading singularities simplify drastically in the limit where the number of loops goes to infinity, revealing an unexpected simplicity in the all-loop structure of QCD leading singularities.
}

\begin{document}

\maketitle

\section{Introduction}

Over the past decades, one of the central insights in the study of scattering amplitudes was the realization that these can be reformulated entirely in terms of on-shell, gauge-invariant building blocks (see \cite{Elvang:2013cua} for a review). This ``on-shell first'' philosophy has proven very fruitful, exposing how spurious and un-physical the usual complexity seen in traditional tools, such as Feynman diagrams, really is. At tree level, this led to the discovery of the Britto--Cachazo--Feng--Witten (BCFW) recursion relations \cite{Britto:2005fq}, where tree-level amplitudes are defined ultimately in terms of the simplest three-particle on-shell amplitudes. At loop level, the insight of generalized unitarity \cite{Bern:1994zx} provided a way to reconstruct loop integrands from their cuts, recursively relating higher-loop amplitudes to lower-loop and ultimately to tree-level building blocks. 

So far, it has been in planar maximally supersymmetric Yang-Mills ($\mathcal{N}{=}4$ sYM) theory \cite{Travaglini:2022uwo,Arkani-Hamed:2022rwr} that the on-shell methods have been exploited to a striking extent, uncovering a plethora of hidden properties of tree and loop amplitudes. At the integrand level, the extension of BCFW recursion to arbitrary loop order \cite{Arkani-Hamed:2010zjl} provided a systematic construction of loop integrands from purely on-shell four-dimensional data. It was first by studying the maximal cuts of these integrands, called {\it leading singularities} (LS), that a deep connection between scattering amplitudes in $\mathcal{N}=4$ sYM and the geometry of the Grassmannian \cite{Arkani-Hamed:2009ljj,Arkani-Hamed:2009nll} was revealed. This connection was later developed through the study of on-shell diagrams and the positive Grassmannian \cite{Arkani-Hamed:2012zlh} providing a unified framework to describe tree amplitudes and loop integrands in such a way as to make all their hidden symmetries completely manifest. Ultimately,  all these efforts culminated in the discovery of the Amplituhedron \cite{Arkani-Hamed:2013jha,Arkani-Hamed:2013kca}, where tree-level amplitudes and loop integrands correspond to canonical forms of a geometric region in the Grassmannian. From this perspective, physical principles such as locality and unitarity are seen as emergent rather than fundamental, which started out a much broader program aimed at reformulating perturbative quantum field theory in the language of {\it Positive Geometry} \cite{Arkani-Hamed:2017tmz,Herrmann:2022nkh}.

In going beyond $\mathcal{N}{=}4$ sYM to more physically relevant theories, such as quantum chromodynamics (QCD), considerably less is known and understood.  From a naive point of view, this can be obviously traced to the lack of enhanced symmetries at loop level, such as supersymmetry and dual-conformal invariance, but there have been hints coming from the Surfaceology program \cite{Arkani-Hamed:2023jry,Arkani-Hamed:2023swr} that non-supersymmetric amplitudes can be surprisingly simpler than we initially thought. More practically though, our understanding of QCD amplitudes at loop level lags much further behind.  While generalized unitarity has provided a systematic analytic framework for the computation of one-loop amplitudes at arbitrary multiplicity \cite{Bern:1994zx,Britto:2004nc,Giele:2008ve,Forde:2007mi}, its application to two loops and beyond has largely relied on numerical methods, with analytic results typically obtained through functional reconstruction at relatively low multiplicities \cite{Ita:2015tya,Abreu:2017xsl,Abreu:2017hqn}.

Generalized unitarity is the combination of two complementary perspectives. On the one hand, loop amplitudes are given by loop integrals of a single rational function, called the loop integrand, while on the other hand, after integration, they are expressed as a linear combination of basis integrals $f_i$ with rational coefficients. Schematically, this can be written as follows
\begin{equation}
    \mathcal{A}_n^{(L)} = \int_{\ell_1}\cdots \int_{\ell_L} \mathcal{I}^{(L)}_n = \sum_{i,j} c_{ij} \, R_i \, f_j \, ,
\end{equation}
where $c_{ij}$ are rational (numerical) coefficients, and $R_i$ are algebraic functions of the external kinematics. This equality, when taken at the integrand level, allows us to compute the coefficients $R_i$ above by taking unitarity \textit{cuts} of the loop integrand $\mathcal{I}$. In these cuts, internal propagators go on-shell and the integrand factorizes into products of lower-loop amplitudes, cf. the figure below.
\begin{equation}
  \vcenter{\hbox{\begin{tikzpicture}[scale=0.8]
    \coordinate (O) at (0,0);
    \foreach \a in {70,35,-35,-70} {
      \draw[very thick] (O)--++(\a:2.2);
      \draw[very thick] (O)--++(180-\a:2.2);
    }
    \draw[fill=black!12, thick] (O) circle (1.1);
    \foreach \y in {0.3,0,-0.3} {
      \fill (-1.8,\y) circle (0.04);
      \fill (1.8,\y) circle (0.04);
    }
    \node at (O) {$\mathcal{A}_{n}^{(L)}$};
  \end{tikzpicture}}}
  \quad\longrightarrow\quad
  \vcenter{\hbox{\begin{tikzpicture}[scale=0.8]
    \coordinate (L) at (-2,0);
    \coordinate (R) at (2,0);
    \draw[very thick] (L) to[out=55,in=125] (R);
    \draw[very thick] (L) to[out=-55,in=-125] (R);
    \foreach \a in {70,35,-35,-70} {
      \draw[very thick] (R)--++(\a:2.2);
      \draw[very thick] (L)--++(180-\a:2.2);
    }
    \draw[fill=black!12, thick] (L) circle (1.1);
    \draw[fill=black!12, thick] (R) circle (1.1);
    \draw[very thick, red, dashed] (0,1.7)--(0,-1.7);
    \foreach \y in {0.3,0,-0.3} {
      \fill (-3.8,\y) circle (0.04);
      \fill (3.8,\y) circle (0.04);
    }
    \node at (L) {$\mathcal{A}_{n'+2}^{(L-k-1)}$};
    \node at (R) {$\mathcal{A}_{n-n'+2}^{(k)}$};
    \node at (-0.4,1.5) {$\ell_1$};
    \node at (-0.4,-1.5) {$\ell_2$};
  \end{tikzpicture}}}
\end{equation}
Iterating this further leads us to compute maximal cuts of the loop integrand, which correspond to gluing tree-level amplitudes as
\begin{equation}
    \mathcal{L} = \int  \prod_i d^4\ell_i\ \delta(\ell_i^2) \prod_{v \in \text{vertices}} \mathcal{A}^\text{tree}_{v} \, .
\end{equation}
In QCD, because of BCFW recursion relations, we can then write these tree amplitudes in terms of the fundamental three-point amplitudes.  The corresponding diagrams will have all internal legs on the mass-shell and are thus called \textit{on-shell diagrams}.  Recently, in \cite{Carrolo:2026qpu}, diagrams were used to compute and classify all the possible prefactors for the maximal transcendental part of the two loop maximally-helicity violating (MHV) amplitudes in QCD. Besides this, these functions also contain other valuable physical insights of the integrated amplitudes, such as the ultraviolet (UV) and the infra-red (IR) behavior which is partially encoded in how the leading singularities between different loop orders and multiplicity are related. This makes studying on-shell diagrams a crucial part in refining our understanding of amplitudes post-integration. 

 After on-shell diagrams were introduced , many efforts have been devoted to studying them and their wider applications, not only to the non-planar amplitudes and form factors in $\mathcal{N}{=}4$ sYM \cite{Arkani-Hamed:2014bca,Franco:2015rma,Frassek:2015rka,Franco:2013nwa,Bourjaily:2016mnp} but also to $\mathcal{N}{=}8$ supergravity amplitudes \cite{Heslop:2016plj,Herrmann:2016qea}, and to gluon amplitudes in less supersymmetric theories \cite{Benincasa:2015zna,Benincasa:2016awv,Bourjaily:2025tpr,Brown:2022wqr}. Among all these studies, the central piece in understanding on-shell diagrams has been their dual formulation as differential forms in the Grassmannian. Very simply, in all these studies, the ubiquity of the Grassmannian comes from the fact that it encodes the geometry of (massless) momentum conservation in four dimensions. Thus, this constitutes the perfect playground for studying massless amplitudes and cuts thereof. Given any on-shell diagram in pure Yang-Mills (YM) with edges $\alpha_e$, the corresponding form in the Grassmannian is schematically given by
 \begin{equation}
     \mathcal{L} = \int \prod_i \frac{\dd \alpha_i}{ \alpha_i} \mathcal{J(\alpha)}^{-4} \delta[C(\alpha),\Lambda] \, ,
 \end{equation}
 where $\mathcal{J}$ is a combinatorial factor of the diagram and $\delta(C,\Lambda)$ encodes momentum conservation \cite{Arkani-Hamed:2012zlh}. In this work, we start by proving that this formula can be extended to a gauge theory with any matter content by assigning to each edge an exponent $\Delta_e$ corresponding to its particle type,
  \begin{equation}
     \mathcal{L} = \int \prod_e \frac{\dd \alpha_e}{ \alpha_e^{\Delta_e}} \mathcal{J(\alpha)}^{-4} \delta[C(\alpha),\Lambda] \, , \quad \Delta_e = \begin{cases}
         1 \, , \text{if gluon} \\
         0 \, , \text{if fermion} \\ 
         -1 \, , \text{if scalar}
     \end{cases} \, .
 \end{equation}
More invariantly, we will also show that an analogously simple deformation can also be written for fermions in face variables and we then illustrate it by working through examples of QCD leading singularities at one, two and three loops. In that context,  we discuss some subtleties in relating on-shell diagrams with unitarity cuts of the loop integrand. Then, we show how introducing fermions leads to more ways of recursively constructing diagrams and show how to do it through BCFW bridges and inverse-soft factors. 

These diagrams have higher order poles on the loci where $\mathcal{J}$ vanishes. As unitarity cuts, these correspond to places where the loop momentum blows up and are called ``poles at infinity''. Previously, it was shown \cite{Brown:2022wqr} that the residues on these poles correspond to some differential operator acting on non-planar diagrams. We extend this to any diagram in QCD and provide a simpler interpretation and formula for the respective operators. 

Finally, using our recursive construction, we take a first look at the all-loop structure of QCD leading singularities. To be more precise, we would like to find a general description of the kinematic prefactors in the maximal-weight part of QCD amplitudes, at fixed multiplicity but at all loop orders and in all helicity sectors. Generally speaking, this question is far more complicated than in $\mathcal{N}{=}4$ sYM theory because of the nontrivial UV behavior discussed above. Nonetheless, we show that at four points the leading singularities saturate and live in a finite dimensional space for which we provide a natural loop-by-loop basis. 
By studying ladder diagrams, we see that even though at finite loop order $L$ they look arbitrarily complicated, when we take $L\to\infty$ these factorize into strikingly simple linear monomials with rational roots. We show that this is a more generic feature of classes of diagrams that we call generalized ladders and thus this simplicity trivially carries over to higher multiplicity and other helicity sectors. This opens a new avenue for the exploration of loop amplitudes at higher loop orders in QCD.

The paper will be organized as follows: in the rest of this section, we give a comprehensive review of the Grassmannian formulation of on-shell diagrams in YM theory. We propose and show the main formula of this paper in section \ref{sec:QCDOSD-Grassman} and discuss many of its implications. In section \ref{sec:polesatinf}, we discuss how the poles at infinity of these diagrams are obtained from derivatives of lower-loop non-planar ones. Finally, in section \ref{sec:allloop}, we explore the all-loop structure of the residues at these poles, show that there are a finite number of leading singularities for all-loop scattering at four-points, provide a basis for them and study higher multiplicity. We conclude in section \ref{sec:discussion}.

\subsection{Lightning review of On-shell diagrams in the Grassmannian}
\label{sec:review-grass}

We now give a quick review of on-shell diagrams (OSDs) and their formulation as forms in the Grassmannian. We will start by seeing how the Grassmannian naturally arises from studying the geometry of momentum conservation and discuss the two fundamental building blocks from which all on-shell diagrams are built: the three-particle amplitudes.

\subsubsection*{Three particle amplitudes}

Scattering amplitudes for massless particles are little-group-covariant functions of the external particle's momenta, which we think of as
\begin{equation}
\label{eq:ampDatap}
	\mathcal{A}(p_1,\dots, p_n) \, , \text{ s.t. } p_i^2=0 \, , \quad \sum_{i=1}^{n} p_i^{\mu} = 0 \, , \forall \mu \in \{0,\dots ,3\} \, .
\end{equation}
We can trivialize the on-shell constraint in four dimensions by working in spinor-helicity variables, 
\begin{equation}
	p_{\mu} \rightarrow \mathbb{P}_{\alpha \dot{\alpha}} = p_{\mu}\sigma^{\mu} = \lambda_{\alpha}\widetilde{\lambda}_{\dot{\alpha}} \, ,\ \ \  \alpha,\dot{\alpha}=1,2
\end{equation}
where in the last step, we used that $\det \mathbb{P} = p^2 = 0$. For complex momenta, these spinors are defined up to an overall $GL(1)$ redundancy that rescales them as
\begin{equation}
	\lambda \rightarrow t \lambda \, , \quad \widetilde{\lambda} \rightarrow \frac{1}{t} \widetilde{\lambda} \, ,
\end{equation}
which is the action of Wigner's little group. Under these transformations, amplitudes are homogeneous functions
\begin{equation}
	\mathcal{A}(t \lambda_i, 1/t \widetilde{\lambda}_i) = t^{-2h_i}\mathcal{A}(\lambda_i,\widetilde{\lambda}_i) \, ,
\end{equation}
with the weight $h_i$ given by particle $i$'s helicity. In complex momenta, Lorentz transformations act independently on $\lambda$ and $\widetilde{\lambda}$ as $SL(2,\mathbb{C}) \otimes SL(2,\mathbb{C})$ transformations. The natural invariants, called spinor-helicity brackets are built by taking determinants,
\begin{equation}
	\ab{ij} = \epsilon_{\alpha \beta}\lambda_i^{\alpha} \lambda_j^{\beta} \, , \quad [ij] = 	\epsilon_{\dot{\alpha} \dot{\beta}}\widetilde{\lambda}_i^{\dot{\alpha}} \widetilde{\lambda}_j^{\dot{\beta}} \, ,
\end{equation}
and with these, the usual Mandelstam invariants are given by
\begin{equation}
	s_{ij} = (p_i + p_j)^2 = \ab{ij}[ij] \, .
\end{equation}
Moreover, because we are treating $\lambda$ and $\widetilde{\lambda}$ as independent, it is natural to split the kinematical data that the amplitude depends on in two matrices  
\begin{equation}
	\Lambda = 
	\begin{pmatrix}
		\lambda_1^1 & \lambda_2^1 & \dots & \lambda_n^1 \\ 
		\lambda_1^2 & \lambda_2^2 & \dots & \lambda_n^2 	
	\end{pmatrix} \, ,\quad 
	\widetilde{\Lambda} = 
	\begin{pmatrix}
		\widetilde{\lambda}_1^1 & \widetilde{\lambda}_2^1 & \dots & \widetilde{\lambda}_n^1 \\ 
		\widetilde{\lambda}_1^2 & \widetilde{\lambda}_2^2 & \dots & \widetilde{\lambda}_n^2
	\end{pmatrix} \text{ such that }
	\Lambda \cdot \widetilde{\Lambda}^T = 0 \, .
\end{equation}
Remarkably, the momentum conservation condition turned into a statement of orthogonality of the two matrices $\Lambda$ and $\widetilde{\Lambda}$. Now, because Lorentz transformations act as linear $2\times2$ transformations on these spinors, the 2-plane spanned by the rows of $\Lambda$ is left unchanged. Thus, more invariantly, momentum conservation is the statement that the \textbf{2-planes} spanned by $\Lambda$ and $\widetilde{\Lambda}$ are orthogonal! Already at this stage, it is clear that the way in which we should think about the kinematical data is in terms of k-planes in n-dimensions - \textbf{the Grassmannian $Gr(k,n)$}. 
This picture is very constraining in the case of the scattering of three particles. There, since it is impossible for two 2-planes to be orthogonal in three dimensions, one must degenerate into a line. Graphically, the two solutions can be represented as
\begin{equation}
\vcenter{\hbox{\begin{tikzpicture}[
    scale=0.5,
    line cap=round,
    line join=round
]

    \coordinate (A) at (0,0);
    \coordinate (B) at (5.2,0);
    \coordinate (C) at (7,3.4);
    \coordinate (D) at (1.8,3.4);

    \coordinate (O) at ($(A)!0.5!(C)$);

    \draw[black, thick] (A) -- (B) -- (C) -- (D) -- cycle;

    \draw[black, dashed, thick]
        ($(A)!0.5!(D)$) -- ($(B)!0.5!(C)$);
    \node[below, blue] at ($(O)+(0,-3.7)$)
    {$\lambda_1 \sim \lambda_2 \sim \lambda_3$};

    \draw[blue, very thick]
        ($(O)+(0,-3.7)$) -- ($(O)+(0,3.5)$);

    \draw[black, thick]
        ($(O)+(0,0.45)$) --
        ($(O)+(0.45,0.45)$) --
        ($(O)+(0.45,0)$);

    \node[blue, right] at ($(O)+(0,3.5)$) {$\Lambda$};
    \node[right] at (7,3.1) {$\widetilde{\Lambda}$};
    \begin{scope}[shift={(7.2,6.1)}]
    \draw[black, thick, line cap=round]
        (0,0.65) -- (0,0) -- (0.7,0);
    	\node[anchor=south, inner sep=1pt] at (0.4,0.04) {$3$};
	\end{scope}

\end{tikzpicture}}} \qquad \qquad \qquad 
\vcenter{\hbox{\begin{tikzpicture}[scale=0.5,
    line cap=round,
    line join=round]

    \coordinate (A) at (0,0);
    \coordinate (B) at (5.2,0);
    \coordinate (C) at (7,3.4);
    \coordinate (D) at (1.8,3.4);

    \coordinate (O) at ($(A)!0.5!(C)$);

    \draw[blue, thick] (A) -- (B) -- (C) -- (D) -- cycle;

    \draw[blue, dashed, thick]
        ($(A)!0.5!(D)$) -- ($(B)!0.5!(C)$);

    \draw[black, very thick]
        ($(O)+(0,-3.7)$) -- ($(O)+(0,3.5)$);
    \node[below, black] at ($(O)+(0,-3.7)$)
    {$\widetilde{\lambda}_1 \sim \widetilde{\lambda}_2 \sim \widetilde{\lambda}_3$};

    \draw[blue, thick]
        ($(O)+(0,0.45)$) --
        ($(O)+(0.45,0.45)$) --
        ($(O)+(0.45,0)$);

    \node[ right] at ($(O)+(0,3.5)$) {$\widetilde{\Lambda}$};
    \node[blue, right] at (7,3.1) {$\Lambda$};
	\begin{scope}[shift={(7.2,6.1)}]
    \draw[black, thick, line cap=round]
        (0,0.65) -- (0,0) -- (0.7,0);
    	\node[anchor=south, inner sep=1pt] at (0.4,0.04) {$3$};
	\end{scope}
\end{tikzpicture}}}
\end{equation}
which are mathematically equivalent to 
\begin{equation} \label{eq:3ptkin}
    \begin{cases}
    	\textcolor{blue}{\Lambda \in Gr(1,3)} \, , \quad \widetilde{\Lambda} \in Gr(2,3) \\
    	\widetilde{\Lambda} \in Gr(1,3) \, , \quad \textcolor{blue}{\Lambda \in Gr(2,3)} \\
    \end{cases} \, . 
\end{equation}
Notice that we have highlighted in blue the conditions on the $\Lambda$-plane for the sake of clarity. In each of these solutions, it is clear that the respective amplitude can either only depend on the angle or square brackets. Moreover, not only are their kinematics special, but also these amplitudes are fully fixed by requiring consistency with locality and little group homogeneity. Since in this paper we will be studying amplitudes in massless QCD, we only need two types of amplitudes: a pure-gluon one,
\begin{equation}
    \vcenter{\hbox{\begin{tikzpicture}[decoration={,markings,mark=at position 0.7 with {\arrow{latex}}}]
        \draw[fill, thick] (0,0) circle (0.2);
        \coordinate (p1) at ($({cos(0)},{sin(0)})$);
        \coordinate (p2) at ($({cos(120)},{sin(120)})$);
        \coordinate (p3) at ($({cos(-120)},{sin(-120)})$);
        \coordinate (p1a) at ($0.2*({cos(0)},{sin(0)})$);
        \coordinate (p2a) at ($0.2*({cos(120)},{sin(120)})$);
        \coordinate (p3a) at ($0.2*({cos(-120)},{sin(-120)})$);
        \node (p1t) at ($1.3*(p1)$){$1^-$};
        \node (p2t) at ($1.3*(p2)$){$2^-$};
        \node (p3t) at ($1.3*(p3)$){$3^+$};
        \draw[very thick, postaction={decorate}] (p1.center) to (p1a.center);
        \draw[very thick, postaction={decorate}] (p2.center) to (p2a.center);
        \draw[very thick, postaction={decorate}] (p3a.center) to (p3.center);
    \end{tikzpicture}}} = \frac{\ab{12}^4 }{\ab{12}\ab{23}\ab{31}}  \, , \quad
    \vcenter{\hbox{\begin{tikzpicture}[decoration={,markings,mark=at position 0.7 with {\arrow{latex}}}]
        \draw[thick] (0,0) circle (0.2);
        \coordinate (p1) at ($({cos(0)},{sin(0)})$);
        \coordinate (p2) at ($({cos(120)},{sin(120)})$);
        \coordinate (p3) at ($({cos(-120)},{sin(-120)})$);
        \coordinate (p1a) at ($0.2*({cos(0)},{sin(0)})$);
        \coordinate (p2a) at ($0.2*({cos(120)},{sin(120)})$);
        \coordinate (p3a) at ($0.2*({cos(-120)},{sin(-120)})$);
        \node (p1t) at ($1.3*(p1)$){$1^+$};
        \node (p2t) at ($1.3*(p2)$){$2^+$};
        \node (p3t) at ($1.3*(p3)$){$3^-$};
        \draw[very thick, postaction={decorate}] (p1a.center) to (p1.center);
        \draw[very thick, postaction={decorate}] (p2a.center) to (p2.center);
        \draw[very thick, postaction={decorate}] (p3.center) to (p3a.center);
    \end{tikzpicture}}} =\frac{\Sb{12}^4 }{\Sb{12}\Sb{23}\Sb{31}} \, ,
\end{equation}
and a fermion-gauge interaction,
\begin{equation}
    \vcenter{\hbox{\begin{tikzpicture}[decoration={,markings,mark=at position 0.7 with {\arrow{latex}}}]
        \draw[fill, thick] (0,0) circle (0.2);
        \coordinate (p1) at ($({cos(0)},{sin(0)})$);
        \coordinate (p2) at ($({cos(120)},{sin(120)})$);
        \coordinate (p3) at ($({cos(-120)},{sin(-120)})$);
        \coordinate (p1a) at ($0.2*({cos(0)},{sin(0)})$);
        \coordinate (p2a) at ($0.2*({cos(120)},{sin(120)})$);
        \coordinate (p3a) at ($0.2*({cos(-120)},{sin(-120)})$);
        \node (p1t) at ($1.3*(p1)$){$1_g^-$};
        \node (p2t) at ($1.3*(p2)$){$2^{-}_q$};
        \node (p3t) at ($1.3*(p3)$){$3^{+}_q$};
        \draw[very thick, postaction={decorate}] (p1.center) to (p1a.center);
        \draw[blue, very thick, postaction={decorate}] (p2.center) to (p2a.center);
        \draw[blue,very thick, postaction={decorate}] (p3a.center) to (p3.center);
    \end{tikzpicture}}} = \frac{\ab{12}^2 }{\ab{23}}  \, , \quad
    \vcenter{\hbox{\begin{tikzpicture}[decoration={,markings,mark=at position 0.7 with {\arrow{latex}}}]
        \draw[thick] (0,0) circle (0.2);
        \coordinate (p1) at ($({cos(0)},{sin(0)})$);
        \coordinate (p2) at ($({cos(120)},{sin(120)})$);
        \coordinate (p3) at ($({cos(-120)},{sin(-120)})$);
        \coordinate (p1a) at ($0.2*({cos(0)},{sin(0)})$);
        \coordinate (p2a) at ($0.2*({cos(120)},{sin(120)})$);
        \coordinate (p3a) at ($0.2*({cos(-120)},{sin(-120)})$);
        \node (p1t) at ($1.3*(p1)$){$1_g^+$};
        \node (p2t) at ($1.3*(p2)$){$2^{-}_q$};
        \node (p3t) at ($1.3*(p3)$){$3^{+}_q$};
        \draw[very thick, postaction={decorate}] (p1a.center) to (p1.center);
        \draw[blue, very thick, postaction={decorate}] (p2.center) to (p2a.center);
        \draw[blue,very thick, postaction={decorate}] (p3a.center) to (p3.center);
    \end{tikzpicture}}} =\frac{\Sb{31}^2 }{\Sb{23}}  \, .
    \label{eq:Ferm3ptamps}
\end{equation}
Finally, we note that throughout the entire paper, we have chosen the following three conventions
\begin{enumerate}
    \item \textbf{Black} vertices correspond to $[ij]=0$ and White vertices to $\ab{ij}=0$
    \item \textbf{Incoming} arrows denote \textbf{negative} helicity and \textbf{outgoing} arrows \textbf{positive} helicity
    \item \textcolor{blue}{Blue} lines denote \textcolor{blue}{fermions} and \textbf{black} lines denote \textbf{gluons}
\end{enumerate}
In addition to this, we assume throughout the paper that gluons are the gauge bosons of an $SU(N_c)$ gauge group, coupled to $N_f$ massless quark flavors in the fundamental representation. Whenever we consider the planar limit of QCD, we take $N_c \to \infty$ with the ratio $N_f/N_c$ held fixed (the Veneziano limit), so that quark loops are not suppressed. For a more in-depth discussion of this limit using 't Hooft's double-line notation, we refer to \cite{Carrolo:2026qpu}.

\subsubsection*{Gluing On-shell}

Taking the three-particle amplitudes above, we can glue them to make on-shell diagrams with more external particles. In general, gluing on-shell corresponds to taking the product of the amplitudes and integrating over the internal lines' phase spaces. Schematically, we write
\begin{equation}
	\int \prod_I \dd^3 \text{LIPS}(p_I) \prod_v \mathcal{A}_v = \int \prod_I \frac{\dd^2 \lambda_I \dd^2 \widetilde{\lambda}_I}{\text{GL}(1)} \prod_v \mathcal{A}_v \, .
\end{equation}
where $p_I$ are the momenta flow through all internal edges $I$, and the integration measure over $\lambda_I$ and $\tilde{\lambda}_I$ indicate the on-shell conditions $p_I^2=0$ for all internal momenta. The simplest example of this procedure is to glue a black and white vertex,
\begin{equation}
\begin{aligned}
\vcenter{\hbox{\begin{tikzpicture}[]
    		\coordinate (shiftv) at (0.6,0);
 
        		\coordinate (p1) at ($({cos(0)},{sin(0)})$);
       		\coordinate (p2) at ($({cos(120)},{sin(120)})$);
        		\coordinate (p3) at ($({cos(-120)},{sin(-120)})$);
        		\coordinate (p1a) at ($0.2*({cos(0)},{sin(0)})$);
        		\coordinate (p2a) at ($0.2*({cos(120)},{sin(120)})$);
        		\coordinate (p3a) at ($0.2*({cos(-120)},{sin(-120)})$);

        		\draw[ thick] (shiftv) circle (0.2);
        		\draw[very thick, extLarrow] ($(180:1)+ (shiftv)$) to ($(180:0.2) + (shiftv)$);
        		\draw[very thick, extLarrow] ($(60:0.2)+(shiftv)$) to ($(60:1)+(shiftv)$);
        		\draw[very thick, extRarrow] ($(-60:0.2)+(shiftv)$) to ($(-60:1)+(shiftv)$);
        		\draw[fill,thick] ($-1*(shiftv)$) circle (0.2);
        		\draw[very thick, extLarrow] ($(120:1)- (shiftv)$) to ($(120:0.2) - (shiftv)$);
        		\draw[very thick, extRarrow] ($(-120:1)-(shiftv)$) to ($(-120:0.2)-(shiftv)$);
        		
        		\node (p1t) at ($(120:1.3)-(shiftv)$){$2^+$};
        		\node (p2t) at ($(-120:1.3)-(shiftv)$){$1^{-}$};
        		\node (p3t) at ($(60:1.3)+(shiftv)$){$3^{-}$};
        		\node (p4t) at ($(-60:1.3)+(shiftv)$){$4^{+}$};
    \end{tikzpicture}}} &= \int \dd ^3 \text{LIPS}(I) \mathcal{A}(1^-,2^+,I^{-}) \mathcal{A}(-I^+,3^-,4^+) \delta^4_{\blackdot}\delta^4_{\whitedot}\\
	& = \frac{\ab{13}^4}{\ab{12}\ab{23}\ab{41}}\delta(\ab{34})\delta^{2\times2}(P_{\text{tot}}) \, .
\end{aligned}
\end{equation}
where we have used the subscript black/white dot to represent the respective momentum conservation conditions at each vertex. Notice that the resulting diagram above corresponds to a factorization channel with $\ab{34}=0$. The upshot of the diagrammatic representation is that we can directly \textit{read} that the kinematic conditions are $\ab{34}= [12] = 0$. 

In general, for a graph with $n_v$ vertices and $n_I$ internal edges, we count the number of constraints imposed on external data as
\begin{equation}
	\delta = 4n_v - 3n_I - 4  \, .
\end{equation}
For the  factorization channel above, we have only one condition, corresponding to $\delta=1$. From this equation, it is easy to see that diagrams that do not impose conditions on external kinematics always involve loops. For example, for four external gluons, one possible on-shell diagram with $\delta=0$ is
\begin{equation}
		\vcenter{\hbox{\begin{tikzpicture}[scale=0.8]
  \coordinate (p1) at (-0.6, 0.6);
  \coordinate (p2) at ( 0.6, 0.6);
  \coordinate (p3) at ( 0.6,-0.6);
  \coordinate (p4) at (-0.6,-0.6);

  \coordinate (p1aux) at ($(p1)+(135:1)$);
  \coordinate (p2aux) at ($(p2)+(45:1)$);
  \coordinate (p3aux) at ($(p3)+(-45:1)$);
  \coordinate (p4aux) at ($(p4)+(-135:1)$);

  \draw[very thick, intLarrow] (p1)--(p2);
  \draw[very thick, intRarrow] (p2)--(p3);
  \draw[very thick, intLarrow] (p3)--(p4);
  \draw[very thick, intLarrow] (p4)--(p1);

  \draw[very thick, extLarrow] (p1)--(p1aux);
  \draw[very thick, extLarrow] (p2)--(p2aux);
  \draw[very thick, extRarrow] (p3)--(p3aux);
  \draw[very thick, extRarrow] (p4)--(p4aux);

  \draw[fill, thick]       (p1) circle (0.2);
  \draw[fill=white, thick] (p2) circle (0.2);
  \draw[fill, thick]       (p3) circle (0.2);
  \draw[fill=white, thick] (p4) circle (0.2);


  \node at ($(p1aux)+(135:0.35)$) {$1$};
  \node at ($(p2aux)+(45:0.35)$) {$2$};
  \node at ($(p3aux)+(-45:0.35)$) {$3$};
  \node at ($(p4aux)+(-135:0.35)$) {$4$};
\end{tikzpicture}}} 
	= \frac{\ab{12}^3}{\ab{23}\ab{34}\ab{41}} \delta^{2\times 2}(\Lambda \cdot \widetilde{\Lambda}^T) \, ,
\end{equation}
which is exactly the tree-level amplitude. For what follows, it is useful to define the Parke-Taylor (PT) factor \cite{Parke:1986gb} for the scattering of two negative helicity gluons $i$ and $j$ as
\begin{equation}
    \text{PT}_{ij,n}:=\frac{\langle ij\rangle^4}{\langle12\rangle\cdots\langle n1\rangle} \, .
\end{equation}
Note that in the computation above, we have not yet used the nice geometric picture we had for momentum conservation. In fact, we already hinted at how we can think about amplitudes as objects in the Grassmannian. We do this by introducing an auxiliary $k$-plane $C$ such that
\begin{equation}
	C \cdot \widetilde{\Lambda } = 0 \, , \quad C^{\perp}  \cdot \Lambda = 0 \, .
    \label{eq:momconscond}
\end{equation}
If we then integrate over all $C$ that satisfy these conditions, then we will trivially get back the momentum conserving delta function, we write this as
\begin{equation}
	\delta^{2\times 2} (\Lambda \cdot \widetilde{\Lambda}) = \int \frac{\dd^{k\times n} C }{GL(k)} \delta^{k \times 2 }(C \cdot \widetilde{\Lambda}) \delta^{(n-k)\times 2} (C^{\perp} \cdot \Lambda) \, .
\end{equation}
where $k$ will correspond to the diagram's MHV degree or how many negative helicity particles it has. From these representations it is then clear that any differential form in the Grassmannian is automatically momentum-conserving and so the complexity of computing on-shell diagrams turns into obtaining differential forms in the respective subvariety of $Gr(k,n)$. For example, for the MHV three particle amplitude,
\begin{equation}
	\mathcal{A}^{\blackdot} \delta^4 = \int \frac{d^{2 \times 3} C}{\text{GL}(2)}\frac{1}{(12)(23)(31)} \delta(C^{\perp} \cdot \Lambda ) \delta(C \cdot \widetilde{\Lambda}) \, ,
\end{equation}
where $(ij)$ correspond to the respective $2\times 2$ minors of matrix $C$. Notice we must mod out by the action of $GL(k)$ in order for $C$ to be an element in the Grassmannian $Gr(k,n)$. As shown in \cite{Arkani-Hamed:2012zlh}, gluing these three-point amplitudes corresponds to \textit{amalgamating} the corresponding $C$ matrices. The final result is that the form for any on-shell function is then a well-defined form on the Grassmannian.    

For our purposes, it is useful to explicitly determine a matrix representative of a given diagram, and for planar diagrams there are two ways of doing so: in edge-variables and face variables. Our starting point will be a diagram with all helicities fixed. Because we are working with the three particle amplitudes above, the diagram will always be endowed with a perfect orientation. We will refer to the set of negative helicity particles as \textit{sources} and positive helicities as \textit{sinks}. In this way, the $k$ dimension of the matrix $C$ can be determined from the diagram as
\begin{equation}
	k = n_v + n_b - n_I \, , 
\end{equation}
where $n_b$ is the number of black vertices in the diagram, $n_v$ the total number of vertices and $n_I$ the number of internal lines. With this, the matrix $C$ above has in general $k(n-k)$ degrees of freedom, which are fixed by the delta-function constraints. In cases where the matrix $C$ is a generic element of $Gr(k,n)$, we say that the corresponding diagram belongs to the top-cell of $Gr(k,n)$. 

\subsubsection*{Edge variables}

In this way of determining the matrix $C$, we start by associating to every edge in the diagram a variable $\alpha_e$. At each \textbf{vertex} we have a $GL(1)$ gauge-freedom of setting one edge variable to 1, which we generically call $GL(1)_v$. For any helicity choice, let $A$ be the set of sources and $b$ the set of sinks, the entries of the C-matrix are then given by 
\begin{equation}
\label{eq:defCedge}
	C_{A,b} = - \sum_{\Gamma \in \{ A \rightsquigarrow  b\}} \prod_e \alpha_e  \, ,
\end{equation}
where the sum is over all directed paths connecting $A$ to $b$. The remaining $k \times k$ block ``connecting'' sources is set to the identity. Given this, the momentum conservation conditions of equation \eqref{eq:momconscond} thus read
\begin{equation}
	\widetilde{\lambda}_A = \sum_b \left( \sum_{\Gamma \in \{ A \rightsquigarrow  b\}} \prod_e \alpha_e \right) \widetilde{\lambda}_b \, .
\end{equation}

In pure YM, some perfect orientations will have closed helicity loops. In those cases, the elements of the C-matrix involve summing over an infinite geometric series. This can be recast in terms of the adjacency matrix defined as 
\begin{equation}
	A_{ij} = \text{weight of directed edge from vertex } i \text{ to } j \, .
\end{equation}
With this, the on-shell form for any diagram in pure-YM is 
\begin{equation}
\label{eq:OSformEdgeYM}
	\Omega = \prod_v \frac{1}{GL(1)_v} \prod_e \frac{d \alpha_e}{\alpha_e} \underbrace{\frac{1}{\det (\mathbb{1} - A )^4}}_{\mathcal{J}^{-4}} \delta[C,\Lambda] \, , 
\end{equation}
where we have defined the Jacobian factor as
\begin{equation}
	\mathcal{J} = \det (\mathbb{1} - A )\, .
\end{equation}

To show how this works in practice, let us first work these out for the simplest three-particle amplitudes. The black vertex in YM theory is
\begin{equation}
  \vcenter{\hbox{\begin{tikzpicture}[scale=0.8]
    \coordinate (v) at (0,0);
    \draw[very thick, extLarrow] (v)--(0:1.2);
    \draw[very thick, extLarrow] (v)--(-120:1.2);
    \draw[very thick, extRarrow] (v)--(120:1.2);
    \draw[fill, thick] (v) circle (0.2);
    \node at (0:1.55) {$1^-$};
    \node at (-120:1.55) {$2^-$};
    \node at (120:1.55) {$3^+$};
    \node at ($(0:0.7)+(90:0.4)$) {$\alpha_1$};
    \node at ($(-120:0.7)+(-30:0.42)$) {$\alpha_2$};
    \node at ($(120:0.7)+(210:0.42)$) {$\alpha_3$};
  \end{tikzpicture}}} = \int \frac{\dd \alpha_1 \dd \alpha_2}{\alpha_1 \alpha_2} \delta
  \left[\underbrace{\begin{pmatrix}
      1 & 0 & -\alpha_1 \alpha_3 \\
      0 & 1 & - \alpha_2 \alpha_3
  \end{pmatrix}}_{C} \cdot \widetilde{\Lambda} \right] \delta(C^{\perp} \cdot \Lambda) \,  .
  \label{eq:3pBlackExample}
\end{equation}
The momentum conservation delta functions give
\begin{equation}
    \delta[C,\Lambda] = \ab{12}  \delta \left(\alpha_1 \alpha_3 - \frac{\ab{23}}{\ab{12}}\right)\delta\left(\alpha_2 \alpha_3 + \frac{\ab{13}}{\ab{12}}\right) \delta^4( \Lambda \cdot \widetilde{\Lambda}^T) \,  ,
\end{equation}
plugging into Eq.\eqref{eq:3pBlackExample} and gauge fixing $\alpha_3 =1$, we get back the expected $\frac{\ab{12}^3}{\ab{23}\ab{31}}$. The same thing  can be done to the white vertex. Combining both of these formulae, it is clear where the formula in equation \eqref{eq:OSformEdgeYM} comes from - all YM on-shell diagrams are computed by taking products of these Grassmannian forms and integrating over the internal variables $\alpha_e$ corresponds to amalgamating the small $Gr(1,3)$ and $Gr(2,3)$ into a big $Gr(k,n)$ according to the path rule of Eq.\eqref{eq:defCedge}. This means that all we need to do for other theories is to learn how to write the correct forms in the Grassmannian for the three-particle amplitudes and the general case follows directly. This is precisely what we will do in the next section. Before doing this, let us look at a more nontrivial example at four points 
\begin{equation}
\label{eq:OSDex1}
	\vcenter{\hbox{\begin{tikzpicture}[scale=0.8]
			
        		\coordinate (p1) at (-0.6,0.6);
        		\coordinate (p2) at (0.6,0.6);
        		\coordinate (p3) at (0.6,-0.6);
        		\coordinate (p4) at (-0.6,-0.6);

        		\draw[very thick, rarrow] (p1) to (p2);
			\draw[very thick, rarrow] (p2) to (p3);
			\draw[very thick, rarrow] (p3) to (p4);
			\draw[very thick, rarrow] (p4) to (p1);
			
			\draw[very thick, rarrow] ($(p1) + (135:1)$) to (p1);
			\draw[very thick, larrow]  ($(p2) + (45:1)$) to (p2);
			\draw[very thick, rarrow] ($(p3)+(-45:1)$) to (p3);
			\draw[very thick, larrow] ($(p4) + (-135:1)$) to (p4);
			\draw[fill,thick] (p1) circle (0.2);
        		\draw[fill=white, thick] (p2) circle (0.2);
        		\draw[fill, thick] (p3) circle (0.2);
        		\draw[fill=white, thick] (p4) circle (0.2);
        		\node (p1l) at ($(p1) + (135:1.35)$) {$1^-$};
        		\node (p2l) at ($(p2) + (45:1.35)$) {$2^+$};
        		\node (p3l) at ($(p3) + (-45:1.35)$) {$3^-$};
        		\node (p4l) at ($(p4) + (-135:1.35)$) {$4^+$};
            	\node at ($(p1)!0.5!(p4) + (-0.4,0)$) {$\alpha_4$};
        		\node at ($(p1)!0.5!(p2) + (0,0.4)$) {$\alpha_1$};
        		\node at ($(p2)!0.5!(p3) + (0.4,0)$) {$\alpha_2$};
        		\node at ($(p3)!0.5!(p4) + (0,-0.4)$) {$\alpha_3$};

        
    	\end{tikzpicture}}} \qquad 
    	C = \begin{pmatrix}
    		1 & -\alpha _1 \Delta  & 0 & -\alpha _1 \alpha _2 \alpha _3\Delta \\
 			0 & -\alpha _1 \alpha _3 \alpha _4 \Delta & 1 & -\alpha _3 \Delta  \\
    	\end{pmatrix} \, , \quad  \Delta = \frac{1}{1- \alpha_1 \alpha_2\alpha_3\alpha_4} \, .
\end{equation}
 Notice in this case, due to the presence of the loop the $\Delta$ factor we factored out is exactly the contribution from the adjacency matrix $\mathcal{J}$. The on-shell form for this diagram is given by 
\begin{equation}
	\Omega = \prod_i\frac{d\alpha_i}{\alpha_i} \left(\frac{1}{1-\alpha_1 \alpha_2 \alpha_3 \alpha_4}\right)^4 \delta[C(\alpha),\Lambda] \, .
\end{equation}
and after localizing all edge variables,
\begin{equation}\label{eq:orientedsol1}
	\alpha_1 = -\frac{\ab{24}}{\ab{14}} \, , \quad
	\alpha_2 = \frac{\ab{34}}{\ab{24}} \, , \quad
	\alpha_3 = -\frac{\ab{24}}{\ab{23}} \, , \quad
	\alpha_4 = -\frac{\ab{12}}{\ab{24}}.
\end{equation}
the OSD evaluates to
\begin{equation}
\label{eq:OSDex1Eq}
	\int \Omega = \text{PT}_{13,4}\left( \frac{\ab{14}\ab{23}}{\ab{13}\ab{24}}\right)^4 \, .
\end{equation}
Notice that the presence of the helicity loop introduces this extra cross-ratio to the fourth power. This is related to the ultraviolet behavior of Yang-Mills amplitudes \cite{Brown:2022wqr}, i.e. when loop momenta goes to infinity. 
We will study the factorization properties of these poles in section \ref{sec:polesatinf}.

\subsubsection*{Face variables}

In all planar diagrams, the more natural and gauge-invariant variables are the so-called face variables. As the name suggests they are obtained by assigning a variable to each face/ bounded region of the graph. In these variables, the entries of the C-matrix are given by 
\begin{equation}
	C_{A,b} = - \sum_{\Gamma \in \{A \rightsquigarrow b\}} \prod_{i \in \hat{\Gamma}} (-f_i) \, ,
\end{equation}
where again the sum is taken over all paths connecting sources and sinks, and $\hat{\Gamma}$ is the clockwise closure of the path $\Gamma$. This closure defines a bounded region over which we take the product of all the (minus) face variables. To illustrate this, the path connecting legs 1 to 3 of the diagram below has a clockwise closure containing faces $f_3$ and $f_4$,
\begin{equation}
  \vcenter{\hbox{\begin{tikzpicture}[scale=0.7]
    \coordinate (p1) at (-0.6,-0.6);
    \coordinate (p2) at (-0.6,0.6);
    \coordinate (p3) at (0.6,0.6);
    \coordinate (p4) at (0.6,-0.6);
    \draw[thick] (0,0) circle (2.4);
    \draw[very thick, red, fill=red!15, rounded corners=5pt] (0,-0.88)--(0.88,-0.88)--(0.88,0.484)--(37.7:2.2) arc (37.7:-127.7:2.2)--(-0.484,-0.88)--cycle;
    \draw[very thick, intRarrow] (p2)--(p3);
    \draw[very thick, intRarrow] (p2)--(p1);
    \draw[very thick, intRarrow] (p1)--(p4);
    \draw[very thick, intRarrow] (p4)--(p3);
    \draw[very thick, extLarrow] (p1)--(225:2.4);
    \draw[very thick, extLarrow] (p2)--(135:2.4);
    \draw[very thick, extRarrow] (p3)--(45:2.4);
    \draw[very thick, extRarrow] (p4)--(-45:2.4);
    \draw[fill, thick] (p1) circle (0.2);
    \draw[fill=white, thick] (p2) circle (0.2);
    \draw[fill, thick] (p3) circle (0.2);
    \draw[fill=white, thick] (p4) circle (0.2);
    \node at (0,0) {$f_5$};
    \node at (-1.5,0) {$f_1$};
    \node at (0,1.5) {$f_2$};
    \node[red] at (1.55,0) {$f_3$};
    \node[red] at (0,-1.55) {$f_4$};
    \node at (225:2.75) {$1$};
    \node at (135:2.75) {$2$};
    \node at (45:2.75) {$3$};
    \node at (-45:2.75) {$4$};
  \end{tikzpicture}}}\quad  \longrightarrow \quad C_{13} = - (-f_4)(-f_3) \, .
\end{equation}
The face variables are \textit{almost} gauge-invariant, since they are constrained by the \textbf{global} condition
\begin{equation}
	\prod_{\text{faces}}( -f_i) = 1 \, .
\end{equation}
We will refer to this constraint as $GL(1)_g$, where g stands for global. Furthermore, in these variables, we can rewrite the factor $\mathcal{J}$ and find it is given by
\begin{equation}
	\mathcal{J} = 1 + \sum_{i\in \text{cycles}} f_i^{\sigma_i} + \sum_{i,j\in \text{disjoint pairs}} f_i^{\sigma_i} f_j^{\sigma_j}   + \dots \, ,
\end{equation}
where $\sigma_i$ is $1$ if the face is oriented clockwise or $-1$ if it is oriented counter-clockwise. Finally, the on-shell form for any planar on-shell diagram in pure Yang-mills is given by 
\begin{equation}
	\Omega = \frac{1}{GL(1)_g} \prod_i \frac{\dd f_i}{f_i} \frac{1}{\mathcal{J}^4} \delta[C,\Lambda] \, .
\end{equation}

Again, let us compute the box on-shell diagram from Eq.\eqref{eq:OSDex1} in face variables, 
\begin{equation}
	\vcenter{\hbox{\begin{tikzpicture}[scale=0.8]
			
        		\coordinate (p1) at (-0.6,0.6);
        		\coordinate (p2) at (0.6,0.6);
        		\coordinate (p3) at (0.6,-0.6);
        		\coordinate (p4) at (-0.6,-0.6);

        		\draw[very thick, rarrow] (p1) to (p2);
			\draw[very thick, rarrow] (p2) to (p3);
			\draw[very thick, rarrow] (p3) to (p4);
			\draw[very thick, rarrow] (p4) to (p1);
			
			\draw[very thick, rarrow] ($(p1) + (135:1)$) to (p1);
			\draw[very thick, larrow]  ($(p2) + (45:1)$) to (p2);
			\draw[very thick, rarrow] ($(p3)+(-45:1)$) to (p3);
			\draw[very thick, larrow] ($(p4) + (-135:1)$) to (p4);
			\draw[fill,thick] (p1) circle (0.2);
        		\draw[fill=white, thick] (p2) circle (0.2);
        		\draw[fill, thick] (p3) circle (0.2);
        		\draw[fill=white, thick] (p4) circle (0.2);
        		\node (p1l) at ($(p1) + (135:1.35)$) {$1^-$};
        		\node (p2l) at ($(p2) + (45:1.35)$) {$2^+$};
        		\node (p3l) at ($(p3) + (-45:1.35)$) {$3^-$};
        		\node (p4l) at ($(p4) + (-135:1.35)$) {$4^+$};

            \node at ($(p1l)!0.5!(p2l)$) {$f_1$};
            \node at ($(p2l)!0.5!(p3l)$) {$f_2$};
            \node at ($(p3l)!0.5!(p4l)$) {$f_3$};
            \node at ($(p4l)!0.5!(p1l)$) {$f_4$};
            \node at (0,0) {$f_0$};
        
    	\end{tikzpicture}}} \qquad 
    	C = \begin{pmatrix}
    		1 & -f_4 f_0 f_2 f_3 \Delta & 0 & -f_4 f_0 \Delta\\
    		0 & -f_0 f_2 \Delta & 1 & -f_1 f_2 f_4 f_0 \Delta
    	\end{pmatrix} \, , \quad  \Delta = \frac{1}{1+f_0} \, , 
\end{equation}
Then, the corresponding  on-shell form is given by 
\begin{equation}
	\Omega = \frac{1}{GL(1)_g} \prod_i \frac{\dd f_i }{f_i} \left( \frac{1}{1+f_0} \right)^4 \delta[C(f_i),\Lambda] \, .
\end{equation}
Localizing on the delta function constraints, we find
\begin{equation}
	f_1 = \frac{\ab{14}}{\ab{24}} \, , \quad
	f_2 = -\frac{\ab{24}}{\ab{34}} \, , \quad
	f_3 = \frac{\ab{23}}{\ab{24}} \, , \quad
	f_4 = \frac{\ab{24}}{\ab{12}},
\end{equation}
which evaluates the diagram to the same expression as in Eq.\eqref{eq:OSDex1Eq}.
By a similar way one can work out the diagram with the opposite helicity cycle, and their sum reproduces one of the leading singularities for the one-loop $-+-+$ amplitude. In fact, using the notation of eq.(4.7) in \cite{Carrolo:2026qpu},
\begin{equation}
R_{13,24,4}^{(1)}=\text{PT}_{13,4}\left[\left( \frac{\ab{14}\ab{23}}{\ab{13}\ab{24}}\right)^4+\left( \frac{\ab{12}\ab{34}}{\ab{13}\ab{24}}\right)^4\right],
\end{equation}
and the maximal weight part of the one-loop $(-+-+)$ amplitude in pure YM is given by
\begin{equation}
    A_4^{(1),\mathcal{N}=0}=\text{PT}_{13,4} A_4^{(1),\mathcal{N}{=}4}{+}(R_{13,24,4}^{(1)}-\text{PT}_{13,4})\left[\log^2\left(\frac st\right)+\pi^2\right].
\end{equation}
The reason why we had to sum them was because in doing unitarity cuts, we also need to sum over all internal particle's quantum numbers and not just integrate over their momenta. This decomposition of the amplitude with a cut accompanying a single unique function has proven extremely useful \cite{Bourjaily:2021ujs,Carrolo:2026qpu} to bootstrap higher-point higher-loop amplitudes in QCD.

\section{QCD leading singularities and the Grassmannian formalism}
\label{sec:QCDOSD-Grassman}

As explained in the previous section, in writing the forms in the grassmannian for pure YM, all we need to do is to work out what the basic three-point amplitudes look like in parameterized form and through amalgamation, the form of any glued diagram is trivially the product of forms. In this section, we will show how this naturally leads us to a formula for leading singularities of gluons, fermions and scalars.

\subsection{The QCD Grassmannian formula}

Let us begin by revisiting the three-point amplitudes of equations \eqref{eq:Ferm3ptamps}. On the solutions of Eq.\eqref{eq:3pBlackExample}, we can see from the black vertex amplitude 
\begin{equation}
  \vcenter{\hbox{\begin{tikzpicture}[scale=0.9]
    \coordinate (v) at (0,0);
    \draw[very thick, extLarrow] (v)--(0:1.2);
    \draw[blue, very thick, extLarrow] (v)--(-120:1.2);
    \draw[blue,very thick, extRarrow] (v)--(120:1.2);
    \draw[fill, thick] (v) circle (0.2);
    \node at (0:1.55) {$1^-$};
    \node at (-120:1.55) {$2^-$};
    \node at (120:1.55) {$3^+$};
    \node at ($(0:0.7)+(90:0.4)$) {$\alpha_1$};
    \node at ($(-120:0.7)+(-30:0.42)$) {$\alpha_2$};
    \node at ($(120:0.7)+(210:0.42)$) {$\alpha_3$};
  \end{tikzpicture}}} = \int \Omega_B(\alpha_i) \, \, \ab{12} \delta \left(\alpha_1 \alpha_3 - \frac{\ab{23}}{\ab{12}}\right)\delta\left(\alpha_2 \alpha_3 + \frac{\ab{13}}{\ab{12}}\right) \, ,
  \label{eq:3pBlackFermion}
\end{equation}
where we have already written the momentum conserving delta functions explicitly. On these solutions, it is easy to see that the form $\Omega_B$ must equal $\frac{1}{\alpha_1} = \frac{\ab{12}}{\ab{23}}$ to match \eqref{eq:Ferm3ptamps}. For the white vertex, we also surprisingly find that exactly the same form
\begin{equation}
  \vcenter{\hbox{\begin{tikzpicture}[scale=0.9]
    \coordinate (v) at (0,0);
    \draw[very thick, extRarrow] (v)--(0:1.2);
    \draw[blue, very thick, extLarrow] (v)--(-120:1.2);
    \draw[blue,very thick, extRarrow] (v)--(120:1.2);
    \draw[fill=white, thick] (v) circle (0.2);
    \node at (0:1.55) {$1^+$};
    \node at (-120:1.55) {$2^-$};
    \node at (120:1.55) {$3^+$};
    \node at ($(0:0.7)+(90:0.4)$) {$\alpha_1$};
    \node at ($(-120:0.7)+(-30:0.42)$) {$\alpha_2$};
    \node at ($(120:0.7)+(210:0.42)$) {$\alpha_3$};
  \end{tikzpicture}}} = \int \frac{\dd \alpha_i}{\alpha_1} \, \, [13] \delta \left(\alpha_1 \alpha_2 - \frac{[23]}{[13]}\right)\delta\left(\alpha_2 \alpha_3 - \frac{[12]}{[13]}\right) \, ,
  \label{eq:3pwhiteFermion}
\end{equation}
yields the correct amplitude. If we factor a global $\prod_i d \log(\alpha_i)$ on the form, we see that we have to multiply the fermion's edge variables in order to get the correct result. In hindsight, this could have been guessed just from the little group transformation properties of the edge variables!

Now, as we explained above, using these building blocks, building more complicated diagrams corresponds to multiplying the corresponding three-point forms. Since for each three particle amplitude, the rule is to just multiply the gluon form by all the fermion edge variables, we propose that the Grassmannian integral for QCD leading singularities is given by \footnote{For the sake of completeness, we also include the case for colored scalars.} 
\begin{tcolorbox}
\vspace{-2ex}
\begin{equation}	\label{eq:master-form-edges}
\mathcal{L} = \int \prod_v \frac{1}{GL(1)_v} \prod_e \frac{\dd \alpha_e}{\alpha_e^{\Delta_e}} \mathcal{J}^{-4} \delta(C^{\perp} \cdot \Lambda ) \delta(C \cdot \widetilde{\Lambda}) \, , \quad
	\Delta_e = 
	\begin{cases}
		1 \, , e \text{ is a gluon} \\
		0 \, , e \text{ is a fermion} \\
		-1 \, , e \text{ is a scalar} \\
	\end{cases} 
\end{equation}
\end{tcolorbox}
\noindent It is interesting to note that this twist, where for a spin $S$ particle, $\Delta =2S -1$ is consistent with the one found in the context of OSDs in supergravity \cite{Herrmann:2016qea}. Nonetheless, it is striking how obvious and almost inevitable this twist is and how it trivially extends to scalars. Generally, pure Yang-Mills OSDs have simple poles when $\alpha_e \rightarrow 0$. Diagrammatically, the residue on these simple poles corresponds to \textbf{removing} the respective edge. Now, instead, when we have fermions, their respective edges are no longer removable, and so the purpose in life of this exponent is to make this simple feature manifest. As for the other poles, namely where $\mathcal{J}$ vanishes, the presence of matter does make their combinatorics richer. However, as we will see in section \ref{sec:polesatinf}, they admit a simple diagrammatic interpretation in terms of derivatives of non-planar on-shell diagrams.

To see this formula in practice, let us work through some MHV examples at one and two loops. Consider the following four-point on-shell diagram for a $(1^+2^-3^-4^+)$ leading singularity,
\begin{equation}
    \vcenter{\hbox{\begin{tikzpicture}[scale=0.8]
			
        		\coordinate (p1) at (-0.6,0.6);
        		\coordinate (p2) at (0.6,0.6);
        		\coordinate (p3) at (0.6,-0.6);
        		\coordinate (p4) at (-0.6,-0.6);

        		\draw[very thick, rarrow] (p1) to (p2);
			\draw[very thick, rarrow] (p2) to (p3);
			\draw[very thick, larrow] (p3) to (p4);
			\draw[very thick, rarrow] (p4) to (p1);
			
			\draw[very thick, rarrow] ($(p1) + (135:1)$) to (p1);
			\draw[very thick, larrow]  ($(p2) + (45:1)$) to (p2);
			\draw[very thick, larrow] ($(p3)+(-45:1)$) to (p3);
			\draw[very thick, rarrow] ($(p4) + (-135:1)$) to (p4);
			\draw[fill,thick] (p1) circle (0.2);
        		\draw[fill=white, thick] (p2) circle (0.2);
        		\draw[fill, thick] (p3) circle (0.2);
        		\draw[fill=white, thick] (p4) circle (0.2);
        		\node at ($(p1) + (135:1.35)$) {$3^-$};
        		\node at ($(p2) + (45:1.35)$) {$4^+$};
        		\node at ($(p3) + (-45:1.35)$) {$1^+$};
        		\node at ($(p4) + (-135:1.35)$) {$2^-$};
                        		\node at ($(p1)!0.5!(p4) + (-0.35,0)$) {$\alpha_1$};
        		\node at ($(p1)!0.5!(p2) + (0,0.35)$) {$\alpha_2$};
        		\node at ($(p2)!0.5!(p3) + (0.35,0)$) {$\alpha_3$};
        		\node at ($(p3)!0.5!(p4) + (0,-0.35)$) {$\alpha_4$};
        
    	\end{tikzpicture}}} \, , \quad  
        C   =  \begin{pmatrix}
                    -(\alpha_4+\alpha_1\alpha_2\alpha_3) & 1 & 0 & -\alpha_1\alpha_2\\
                    -\alpha_2\alpha_3 & 0 & 1 & -\alpha_2
                \end{pmatrix}\, ,
\end{equation}
where we have written the $C$-matrix following the rule of \eqref{eq:defCedge}. In this case, as there are no helicity cycles, $\mathcal{J}=1$. Solving the equation $C^\perp\cdot\la=0$, we have
\begin{equation}
    \alpha_1=-\frac{\langle34\rangle}{\langle24\rangle},\ \  \alpha_2=\frac{\langle24\rangle}{\langle23\rangle},\ \ \alpha_3=-\frac{\langle12\rangle}{\langle24\rangle},\ \ \alpha_4=\frac{\langle14\rangle}{\langle24\rangle}
\end{equation}
and the associated on-shell function is the tree-level amplitude $\text{PT}_{23,4}$. Using this solution and our formula above, we can compute the leading singularities for $(1_q^+2_q^-3_g^-4_g^+)$,
\begin{equation}
\begin{aligned}
\vcenter{\hbox{\begin{tikzpicture}[scale=0.8]
			
        		\coordinate (p1) at (-0.6,0.6);
        		\coordinate (p2) at (0.6,0.6);
        		\coordinate (p3) at (0.6,-0.6);
        		\coordinate (p4) at (-0.6,-0.6);

        		\draw[very thick, rarrow] (p1) to (p2);
			\draw[very thick, rarrow] (p2) to (p3);
			\draw[very thick, blue,larrow] (p3) to (p4);
			\draw[very thick, rarrow] (p4) to (p1);
			
			\draw[very thick, rarrow] ($(p1) + (135:1)$) to (p1);
			\draw[very thick, larrow]  ($(p2) + (45:1)$) to (p2);
			\draw[very thick, larrow,blue] ($(p3)+(-45:1)$) to (p3);
			\draw[very thick, rarrow,blue] ($(p4) + (-135:1)$) to (p4);
			\draw[fill,thick] (p1) circle (0.2);
        		\draw[fill=white, thick] (p2) circle (0.2);
        		\draw[fill, thick] (p3) circle (0.2);
        		\draw[fill=white, thick] (p4) circle (0.2);
        		\node at ($(p1) + (135:1.35)$) {$3^-$};
        		\node at ($(p2) + (45:1.35)$) {$4^+$};
        		\node at ($(p3) + (-45:1.35)$) {$1^+_q$};
        		\node at ($(p4) + (-135:1.35)$) {$2^-_q$};
        
    	\end{tikzpicture}}} &= \text{PT}_{23,4} \alpha_4 =  \text{PT}_{23,4} \frac{\ab{14}}{\ab{24}},\\ 
    	\vcenter{\hbox{\begin{tikzpicture}[scale=0.8]
			
        		\coordinate (p1) at (-0.6,0.6);
        		\coordinate (p2) at (0.6,0.6);
        		\coordinate (p3) at (0.6,-0.6);
        		\coordinate (p4) at (-0.6,-0.6);

        		\draw[very thick, blue,rarrow] (p1) to (p2);
			\draw[very thick, blue,rarrow] (p2) to (p3);
			\draw[very thick, larrow] (p3) to (p4);
			\draw[very thick, blue,rarrow] (p4) to (p1);
			
			\draw[very thick, rarrow] ($(p1) + (135:1)$) to (p1);
			\draw[very thick, larrow]  ($(p2) + (45:1)$) to (p2);
			\draw[very thick, larrow,blue] ($(p3)+(-45:1)$) to (p3);
			\draw[very thick, rarrow,blue] ($(p4) + (-135:1)$) to (p4);
			\draw[fill,thick] (p1) circle (0.2);
        		\draw[fill=white, thick] (p2) circle (0.2);
        		\draw[fill, thick] (p3) circle (0.2);
        		\draw[fill=white, thick] (p4) circle (0.2);
        		\node at ($(p1) + (135:1.35)$) {$3^-$};
        		\node at ($(p2) + (45:1.35)$) {$4^+$};
        		\node at ($(p3) + (-45:1.35)$) {$1^+_q$};
        		\node at ($(p4) + (-135:1.35)$) {$2^-_q$};
        
    	\end{tikzpicture}}} &= \text{PT}_{23,4} \alpha_1 \alpha_2 \alpha_3 = \text{PT}_{23,4} \frac{\ab{34}\ab{12}}{\ab{23}\ab{24}}
    	\end{aligned} \, .
        \label{eq:4ptFermEx1}
\end{equation}
Notice that none of these corresponds to the tree-level amplitude! As we will see, this is a feature of fermion diagrams for which there are multiple internal routings of flavor. 

Still at one loop, we can also recycle equation \eqref{eq:OSDex1} to show that
\begin{equation}
    \vcenter{\hbox{\begin{tikzpicture}[scale=0.8]
			
        		\coordinate (p1) at (-0.6,0.6);
        		\coordinate (p2) at (0.6,0.6);
        		\coordinate (p3) at (0.6,-0.6);
        		\coordinate (p4) at (-0.6,-0.6);

        		\draw[blue,very thick, rarrow] (p1) to (p2);
			\draw[blue,very thick, rarrow] (p2) to (p3);
			\draw[blue,very thick, rarrow] (p3) to (p4);
			\draw[blue, very thick, rarrow] (p4) to (p1);
			
			\draw[very thick, rarrow] ($(p1) + (135:1)$) to (p1);
			\draw[very thick, larrow]  ($(p2) + (45:1)$) to (p2);
			\draw[very thick, rarrow] ($(p3)+(-45:1)$) to (p3);
			\draw[very thick, larrow] ($(p4) + (-135:1)$) to (p4);
			\draw[fill,thick] (p1) circle (0.2);
        		\draw[fill=white, thick] (p2) circle (0.2);
        		\draw[fill, thick] (p3) circle (0.2);
        		\draw[fill=white, thick] (p4) circle (0.2);
        		\node (p1l) at ($(p1) + (135:1.35)$) {$1^-$};
        		\node (p2l) at ($(p2) + (45:1.35)$) {$2^+$};
        		\node (p3l) at ($(p3) + (-45:1.35)$) {$3^-$};
        		\node (p4l) at ($(p4) + (-135:1.35)$) {$4^+$};
            	\node at ($(p1)!0.5!(p4) + (-0.4,0)$) {$\alpha_4$};
        		\node at ($(p1)!0.5!(p2) + (0,0.4)$) {$\alpha_1$};
        		\node at ($(p2)!0.5!(p3) + (0.4,0)$) {$\alpha_2$};
        		\node at ($(p3)!0.5!(p4) + (0,-0.4)$) {$\alpha_3$};

        
    	\end{tikzpicture}}} 
        \begin{aligned} &= \text{PT}_{13,4}\times\left(\frac{\langle14\rangle\langle23\rangle}{\langle13\rangle\langle24\rangle}\right)^4\times\alpha_1\alpha_2\alpha_3\alpha_4 \\ &=\text{PT}_{13,4}\times\frac{\langle23\rangle^3\langle14\rangle^3\langle12\rangle\langle34\rangle}{\langle13\rangle^4\langle24\rangle^4} \, .
        \end{aligned}
\end{equation}
This diagram contributes to the $N_f$-term of a one-loop four-gluon amplitude in QCD, as discussed in \cite{Carrolo:2026qpu}. To show how powerful this formalism is, let us look at a two-loop leading singularity. Consider the following penta-box on-shell diagram,
\begin{equation}
    	\vcenter{\hbox{\begin{tikzpicture}[scale=0.8]
			
			\coordinate (d45) at (45:1);
			\coordinate (dm45) at (-45:1);
			\coordinate (d135) at (135:1);
			\coordinate (dm135) at (-135:1);
			
	  		\coordinate (p1) at (180:1);
	  		\coordinate (p2) at (108:1);
	  		\coordinate (p3) at (36:1);
	  		\coordinate (p6) at (-36:1);
	  		\coordinate (p7) at (-108:1);
	  		
	  		\coordinate (p4) at ($(p3)+(1.2,0)$);
	  		\coordinate (p5) at ($(p6)+(1.2,0)$);
	  		
	  		\coordinate (p1aux1) at ($(p1)+(dm135)$);
	  		\coordinate (p1aux2) at ($(p1)+(-1,0)$);
	  		\coordinate (p1aux3) at ($(p1)+(d135)$);

	  		\coordinate (p3aux1) at ($(p3)+(60:1)$);
	  		\coordinate (p3aux2) at ($(p3)+(90:1)$);
	  		\coordinate (p3aux3) at ($(p3)+(120:1)$);

	  		\coordinate (p5aux1) at ($(p5)+(1,0)$);
	  		\coordinate (p5aux2) at ($(p5)+(dm45)$);
	  		\coordinate (p5aux3) at ($(p5)+(0,-1)$);

	  		\coordinate (p2aux1) at ($(p2)+(108:1)$);
	  		\coordinate (p4aux1) at ($(p4)+(45:1)$);
	  		\coordinate (p7aux1) at ($(p7)+(-108:1)$);

	  		\draw[very thick, rarrow] (p1) to (p2);
	  		\draw[very thick, rarrow ] (p2) to (p3);
	  		\draw[very thick, rarrow ] (p3) to (p6);
	  		\draw[very thick, rarrow] (p6) to (p7);
	  		\draw[very thick, rarrow] (p7) to (p1);
	  		\draw[very thick, larrow] (p5) to (p6);
	  		\draw[very thick, larrow] (p3) to (p4);
	  		\draw[very thick, larrow] (p4) to (p5);
            \node at ($(p7)!0.5!(p1) + (-0.35,-0.35)$) {$\alpha_2$};
            \node at ($(p1)!0.5!(p2) + (-0.35,0.35)$) {$\alpha_1$};
            \node at ($(p3)!0.5!(p6) + (-0.4,0)$) {$\alpha_6$};
            \node at ($(p3)!0.5!(p4) + (0,0.4)$) {$\alpha_5$};
            \node at ($(p5)!0.5!(p6) + (0,-0.4)$) {$\alpha_3$};
            \node at ($(p4)!0.5!(p5) + (0.4,0)$) {$\alpha_4$};
	  		
	  		\draw[very thick,rarrow ] (p1aux2) to (p1);
	  		
	  		
	  		\draw[very thick,rarrow ] (p5aux2) to (p5);
	  		
	  		\draw[very thick, larrow ] (p2aux1) to (p2);
	  		\draw[very thick, larrow] (p4aux1) to (p4);
	  		\draw[very thick, larrow] (p7aux1) to (p7);

        		\draw[fill, thick] (p1) circle (0.2);
        		\draw[fill=white,thick] (p2) circle (0.2);
            \draw[fill, thick] (p3) circle (0.2);
 		    \draw[fill=white, thick] (p6) circle (0.2);
        		\draw[fill=white, thick] (p7) circle (0.2);
        		\draw[fill, thick] (p5) circle (0.2);
        		\draw[fill=white, thick] (p4) circle (0.2);

        		\node at ($(p1aux2)+(180:0.2)$) {$1$};
%
%
        		\node at ($(p5aux2)+(-45:0.3)$) {$3$};
%
        		\node at ($(p4aux1)+(45:0.35)$) {$4$};
        		\node at ($(p2aux1)+(108:0.35)$) {$5$};
        		\node at ($(p7aux1)+(-108:0.35)$) {$2$};
        		
        
    \end{tikzpicture}}} \, ,
\end{equation}
the solutions to the edge variables are  
\begin{equation}
\begin{aligned}
    &\alpha_1=-\frac{\langle25\rangle}{\langle12\rangle},\ \ \alpha_2=\frac{\langle15\rangle}{\langle25\rangle},\ \ \alpha_3=\frac{\langle34\rangle}{\langle24\rangle},\\
    &\alpha_4=\frac{\langle24\rangle}{\langle23\rangle},\ \ \alpha_5=-\frac{\langle25\rangle}{\langle24\rangle},\ \ \alpha_6=-\frac{\langle24\rangle}{\langle45\rangle} \, ,
\end{aligned}
\end{equation}
and the pure YM theory form is  
\begin{equation}\label{eq:pbexample}
 \prod \frac{\dd \alpha_i}{\alpha_i} \left( \frac{1}{1-\alpha_1 \alpha_2 \alpha_6 - \alpha_3 \alpha_4 \alpha_5 \alpha_6} \right)^4 = \text{PT}_{13,5}\left(\frac{\langle12\rangle\langle23\rangle\langle45\rangle}{\langle13\rangle\langle24\rangle\langle25\rangle}\right)^4 \, .
\end{equation}
Now we replace the loops by fermion edges, we get two contribution to the $N_f^1$ term of the five-gluon QCD amplitude, 
\begin{center}
        	\begin{tikzpicture}[scale=0.8]
			
			\coordinate (d45) at (45:1);
			\coordinate (dm45) at (-45:1);
			\coordinate (d135) at (135:1);
			\coordinate (dm135) at (-135:1);
			
	  		\coordinate (p1) at (180:1);
	  		\coordinate (p2) at (108:1);
	  		\coordinate (p3) at (36:1);
	  		\coordinate (p6) at (-36:1);
	  		\coordinate (p7) at (-108:1);
	  		
	  		\coordinate (p4) at ($(p3)+(1.2,0)$);
	  		\coordinate (p5) at ($(p6)+(1.2,0)$);
	  		
	  		\coordinate (p1aux1) at ($(p1)+(dm135)$);
	  		\coordinate (p1aux2) at ($(p1)+(-1,0)$);
	  		\coordinate (p1aux3) at ($(p1)+(d135)$);

	  		\coordinate (p3aux1) at ($(p3)+(60:1)$);
	  		\coordinate (p3aux2) at ($(p3)+(90:1)$);
	  		\coordinate (p3aux3) at ($(p3)+(120:1)$);

	  		\coordinate (p5aux1) at ($(p5)+(1,0)$);
	  		\coordinate (p5aux2) at ($(p5)+(dm45)$);
	  		\coordinate (p5aux3) at ($(p5)+(0,-1)$);

	  		\coordinate (p2aux1) at ($(p2)+(108:1)$);
	  		\coordinate (p4aux1) at ($(p4)+(45:1)$);
	  		\coordinate (p7aux1) at ($(p7)+(-108:1)$);

	  		\draw[very thick, rarrow,blue] (p1) to (p2);
	  		\draw[very thick, rarrow,blue ] (p2) to (p3);
	  		\draw[very thick, rarrow,blue ] (p3) to (p6);
	  		\draw[very thick, rarrow,blue] (p6) to (p7);
	  		\draw[very thick, rarrow,blue] (p7) to (p1);
	  		\draw[very thick, larrow] (p5) to (p6);
	  		\draw[very thick, larrow] (p3) to (p4);
	  		\draw[very thick, larrow] (p4) to (p5);
            \node at ($(p7)!0.5!(p1) + (-0.35,-0.35)$) {$\alpha_2$};
            \node at ($(p1)!0.5!(p2) + (-0.35,0.35)$) {$\alpha_1$};
            \node at ($(p3)!0.5!(p6) + (-0.4,0)$) {$\alpha_6$};
            \node at ($(p3)!0.5!(p4) + (0,0.4)$) {$\alpha_5$};
            \node at ($(p5)!0.5!(p6) + (0,-0.4)$) {$\alpha_3$};
            \node at ($(p4)!0.5!(p5) + (0.4,0)$) {$\alpha_4$};
	  		
	  		\draw[very thick,rarrow ] (p1aux2) to (p1);
	  		
	  		
	  		\draw[very thick,rarrow ] (p5aux2) to (p5);
	  		
	  		\draw[very thick, larrow ] (p2aux1) to (p2);
	  		\draw[very thick, larrow] (p4aux1) to (p4);
	  		\draw[very thick, larrow] (p7aux1) to (p7);

        		\draw[fill, thick] (p1) circle (0.2);
        		\draw[fill=white,thick] (p2) circle (0.2);
            \draw[fill, thick] (p3) circle (0.2);
 		    \draw[fill=white, thick] (p6) circle (0.2);
        		\draw[fill=white, thick] (p7) circle (0.2);
        		\draw[fill, thick] (p5) circle (0.2);
        		\draw[fill=white, thick] (p4) circle (0.2);

        		\node at ($(p1aux2)+(180:0.2)$) {$1$};
%
%
        		\node at ($(p5aux2)+(-45:0.3)$) {$3$};
%
        		\node at ($(p4aux1)+(45:0.35)$) {$4$};
        		\node at ($(p2aux1)+(108:0.35)$) {$5$};
        		\node at ($(p7aux1)+(-108:0.35)$) {$2$};
        		
        
    \end{tikzpicture}\quad\quad
        	\begin{tikzpicture}[scale=0.8]
			
			\coordinate (d45) at (45:1);
			\coordinate (dm45) at (-45:1);
			\coordinate (d135) at (135:1);
			\coordinate (dm135) at (-135:1);
			
	  		\coordinate (p1) at (180:1);
	  		\coordinate (p2) at (108:1);
	  		\coordinate (p3) at (36:1);
	  		\coordinate (p6) at (-36:1);
	  		\coordinate (p7) at (-108:1);
	  		
	  		\coordinate (p4) at ($(p3)+(1.2,0)$);
	  		\coordinate (p5) at ($(p6)+(1.2,0)$);
	  		
	  		\coordinate (p1aux1) at ($(p1)+(dm135)$);
	  		\coordinate (p1aux2) at ($(p1)+(-1,0)$);
	  		\coordinate (p1aux3) at ($(p1)+(d135)$);

	  		\coordinate (p3aux1) at ($(p3)+(60:1)$);
	  		\coordinate (p3aux2) at ($(p3)+(90:1)$);
	  		\coordinate (p3aux3) at ($(p3)+(120:1)$);

	  		\coordinate (p5aux1) at ($(p5)+(1,0)$);
	  		\coordinate (p5aux2) at ($(p5)+(dm45)$);
	  		\coordinate (p5aux3) at ($(p5)+(0,-1)$);

	  		\coordinate (p2aux1) at ($(p2)+(108:1)$);
	  		\coordinate (p4aux1) at ($(p4)+(45:1)$);
	  		\coordinate (p7aux1) at ($(p7)+(-108:1)$);

	  		\draw[very thick, rarrow] (p1) to (p2);
	  		\draw[very thick, rarrow ] (p2) to (p3);
	  		\draw[very thick, rarrow,blue ] (p3) to (p6);
	  		\draw[very thick, rarrow] (p6) to (p7);
	  		\draw[very thick, rarrow] (p7) to (p1);
	  		\draw[very thick, larrow,blue] (p5) to (p6);
	  		\draw[very thick, larrow,blue] (p3) to (p4);
	  		\draw[very thick, larrow,blue] (p4) to (p5);
            \node at ($(p7)!0.5!(p1) + (-0.35,-0.35)$) {$\alpha_2$};
            \node at ($(p1)!0.5!(p2) + (-0.35,0.35)$) {$\alpha_1$};
            \node at ($(p3)!0.5!(p6) + (-0.4,0)$) {$\alpha_6$};
            \node at ($(p3)!0.5!(p4) + (0,0.4)$) {$\alpha_5$};
            \node at ($(p5)!0.5!(p6) + (0,-0.4)$) {$\alpha_3$};
            \node at ($(p4)!0.5!(p5) + (0.4,0)$) {$\alpha_4$};
	  		
	  		\draw[very thick,rarrow ] (p1aux2) to (p1);
	  		
	  		
	  		\draw[very thick,rarrow ] (p5aux2) to (p5);
	  		
	  		\draw[very thick, larrow ] (p2aux1) to (p2);
	  		\draw[very thick, larrow] (p4aux1) to (p4);
	  		\draw[very thick, larrow] (p7aux1) to (p7);

        		\draw[fill, thick] (p1) circle (0.2);
        		\draw[fill=white,thick] (p2) circle (0.2);
            \draw[fill, thick] (p3) circle (0.2);
 		    \draw[fill=white, thick] (p6) circle (0.2);
        		\draw[fill=white, thick] (p7) circle (0.2);
        		\draw[fill, thick] (p5) circle (0.2);
        		\draw[fill=white, thick] (p4) circle (0.2);

        		\node at ($(p1aux2)+(180:0.2)$) {$1$};
%
%
        		\node at ($(p5aux2)+(-45:0.3)$) {$3$};
%
        		\node at ($(p4aux1)+(45:0.35)$) {$4$};
        		\node at ($(p2aux1)+(108:0.35)$) {$5$};
        		\node at ($(p7aux1)+(-108:0.35)$) {$2$};
        		
        
    \end{tikzpicture}
\end{center}
The first diagram reads
\begin{equation}
    \text{PT}_{13,5}\left(\frac{\langle12\rangle\langle23\rangle\langle45\rangle}{\langle13\rangle\langle24\rangle\langle25\rangle}\right)^4\times\alpha_{1}\alpha_2\alpha_6=\text{PT}_{13,5}\times\frac{\langle15\rangle\langle12\rangle^3\langle23\rangle^4\langle45\rangle^3}{\langle13\rangle^4\langle24\rangle^3\langle25\rangle^4}
\end{equation}
while the second one yields
\begin{equation}
\text{PT}_{13,5}\left(\frac{\langle12\rangle\langle23\rangle\langle45\rangle}{\langle13\rangle\langle24\rangle\langle25\rangle}\right)^4\times\alpha_{3}\alpha_4\alpha_5\alpha_6=\text{PT}_{13,5}\times\frac{\langle34\rangle\langle12\rangle^4\langle23\rangle^3\langle45\rangle^3}{\langle13\rangle^4\langle24\rangle^4\langle25\rangle^3}.
\end{equation}

\subsection{Face variable formulation}

In the case of QCD (no scalars), the formula for leading singularities is particularly simple. Diagrammatically, this is because fermion lines cut through the diagram, and thus they define a natural oriented path. Given a diagram with fermion paths $\Gamma$, QCD Grassmannian integral in face variables is given by
\begin{tcolorbox}
\begin{equation}
\label{eq:master-form-faces}	
	\mathcal{L} = \int  \frac{1}{GL(1)_g}\prod_i \frac{d f_i}{f_i} \left( \prod_\Gamma \prod_{k \in \hat{\Gamma}} f_k\right)  \mathcal{J}^{-4} \delta[C,\Lambda] \, ,
\end{equation}
\end{tcolorbox}
\noindent where $\hat{\Gamma}$ is the clockwise closure of the paths $\Gamma$. For planar diagrams, fermion lines naturally divide the surface into two so, regardless of the internal details of the diagram, we can directly write the fermion's contribution as the product of all the face variables they bound, which is independent of the internal decorations. For example, for two fermion lines, one possible configuration is
\begin{equation}
\vcenter{\hbox{\begin{tikzpicture}[scale=0.6,
  line width=1.2pt,line cap=round,line join=round,
  midarrow/.style={postaction={decorate},decoration={markings,
    mark=at position #1 with {\arrow{Triangle[length=7pt,width=6pt]}}}}
]
\filldraw[fill=black!10,draw=black] (0,0) circle[radius=3];
\draw[draw=blue,midarrow=.53] (167:3)
  .. controls (-1.3,.84) and (1.2,.78) .. (36:3);
\draw[draw=blue,midarrow=.49] (-13:3)
  .. controls (1.35,-.79) and (-1.25,-1.28) .. (220:3);
\node[font=\Large] at (-.1,2.02) {$F_1$};
\node[font=\Large] at (.15,-.1) {$F_2$};
\node[font=\Large] at (.55,-2.05) {$F_3$};
\end{tikzpicture}}} = \int \prod_{i=1}^{n}\frac{df_i}{f_i}[F_2] \delta(C(f)\Lambda) \, ,
\end{equation}
where $F_2$ is the product of all the face variables in between the two fermion lines.

When considering the planar limit, if we also take the number of flavors $N_f$ to infinity while keeping $N_c/N_f$ fixed, it is not hard to see that the diagrams that survive in the planar limit are those for which fermion lines run along \textbf{boundaries} of the graph\footnote{For a more detailed discussion using 't Hoofts double line notation, we refer to \cite{Carrolo:2026qpu}}. For such cases, it turns out to be extremely simple to directly write down the top-cell form  of $Gr(2,n)$, without having to work out a particular parameterization of the matrix $C$. 

Starting from the negative helicity quark $i$, go along its path until the first black vertex, this vertex is connected to a white, which in turn is connected to another external leg $k$, graphically this is given by
\begin{equation}
  \vcenter{\hbox{\begin{tikzpicture}[scale=0.55]
    \coordinate (c1) at (0,3);
    \coordinate (c2) at (0,0.8);

    \coordinate (p1) at (0,1.2);
    \coordinate (p2) at (0,-1);

    \coordinate (bi) at ($(c1)+(197.5:1.8)$);
    \coordinate (bj) at ($(c1)+(342.5:1.8)$);
    \coordinate (bK) at (-90:3);

    \draw[very thick] (0,0) circle (3);

    \draw[very thick, blue, extLarrow] ($(c1)+(215:1.8)$) arc[start angle=215, end angle=197.5, radius=1.8];
    \draw[very thick, blue, intRarrow] ($(c1)+(237:1.8)$) arc[start angle=237, end angle=270, radius=1.8];
    \draw[very thick, blue, intRarrow] (p1) arc[start angle=270, end angle=303, radius=1.8];
    \draw[very thick, blue, extRarrow] ($(c1)+(325:1.8)$) arc[start angle=325, end angle=342.5, radius=1.8];

    \draw[very thick] (p1) to (p2);
    \draw[very thick] (p2) to (bK);

    \foreach \a in {220.5,226,231.5} {
      \fill ($(c1)+(\a:1.8)$) circle (0.05);
      \fill ($(c1)+(180-\a:1.8)$) circle (0.05);
    }
    \foreach \a in {254,246,238} {
      \fill ($(c2)+(\a:1.8)$) circle (0.05);
      \fill ($(c2)+(180-\a:1.8)$) circle (0.05);
    }

    \draw[fill, thick] (p1) circle (0.2);
    \draw[fill=white, thick] (p2) circle (0.2);

    \node[blue] at ($(bi)+(125:0.35)$) {$i$};
    \node[blue] at ($(bj)+(55:0.5)$) {$i{+}1$};
    \node at ($(bK)+(-90:0.35)$) {$k$};
  \end{tikzpicture}}} = \frac{d^{2\times n}C}{\prod (i,i+1)}\frac{(i+1,k)}{(i, k)} \mathcal{J}^{-4} \delta[C,\Lambda] \, .\label{eq:RuleFermionPlanar}
\end{equation}
Note that in this rule, no reference to $k$'s helicity has been made. In fact, if $k$ has positive helicity, the respective form will not be the tree-level amplitude, exactly as we saw for equation \eqref{eq:4ptFermEx1} above. This rule also works for leading singularities with more quark pairs as this is just a property of the solution of the face variables for each cut configuration. For example, in the four point case above, we can compute the two quark-pair leading singularity
\begin{equation}
    \vcenter{\hbox{\begin{tikzpicture}[scale=0.8]
			
        		\coordinate (p1) at (-0.6,0.6);
        		\coordinate (p2) at (0.6,0.6);
        		\coordinate (p3) at (0.6,-0.6);
        		\coordinate (p4) at (-0.6,-0.6);

        		\draw[very thick, rarrow,blue] (p1) to (p2);
			\draw[very thick, larrow] (p2) to (p3);
			\draw[very thick, larrow,blue] (p3) to (p4);
			\draw[very thick, larrow] (p4) to (p1);
			
			\draw[very thick, rarrow,blue] ($(p1) + (135:1)$) to (p1);
			\draw[very thick, larrow,blue]  ($(p2) + (45:1)$) to (p2);
			\draw[very thick, larrow,blue] ($(p3)+(-45:1)$) to (p3); 
			\draw[very thick, rarrow,blue] ($(p4) + (-135:1)$) to (p4);
			\draw[fill=white,thick] (p1) circle (0.2);
        		\draw[fill, thick] (p2) circle (0.2);
        		\draw[fill=white, thick] (p3) circle (0.2);
        		\draw[fill, thick] (p4) circle (0.2);
        		\node (p1l) at ($(p1) + (135:1.35)$) {$1$};
        		\node (p2l) at ($(p2) + (45:1.35)$) {$2$};
        		\node (p3l) at ($(p3) + (-45:1.35)$) {$3$};
        		\node (p4l) at ($(p4) + (-135:1.35)$) {$4$};

        
    	\end{tikzpicture}}} = \frac{\ab{14}^3}{\ab{12}\ab{23}\ab{34}} \frac{\ab{23}}{\ab{13}}\frac{\ab{13}}{\ab{14}} = \frac{\ab{14}^2}{\ab{12}\ab{34}}  \, ,
\end{equation}
which is equal to the tree-level amplitude for \textbf{two quark flavors} $\mathcal{A}(\bar{\psi}\psi \bar{\phi}\phi)$.

\subsection{More higher-loop examples}

At five points, let us consider another decoration of the penta-box above,
\begin{equation}
	\vcenter{\hbox{\begin{tikzpicture}[scale=0.8]
			
			\coordinate (d45) at (45:1);
			\coordinate (dm45) at (-45:1);
			\coordinate (d135) at (135:1);
			\coordinate (dm135) at (-135:1);
			
	  		\coordinate (p1) at (180:1);
	  		\coordinate (p2) at (108:1);
	  		\coordinate (p3) at (36:1);
	  		\coordinate (p6) at (-36:1);
	  		\coordinate (p7) at (-108:1);
	  		
	  		\coordinate (p4) at ($(p3)+(1.2,0)$);
	  		\coordinate (p5) at ($(p6)+(1.2,0)$);
	  		
	  		\coordinate (p1aux1) at ($(p1)+(dm135)$);
	  		\coordinate (p1aux2) at ($(p1)+(-1,0)$);
	  		\coordinate (p1aux3) at ($(p1)+(d135)$);

	  		\coordinate (p3aux1) at ($(p3)+(60:1)$);
	  		\coordinate (p3aux2) at ($(p3)+(90:1)$);
	  		\coordinate (p3aux3) at ($(p3)+(120:1)$);

	  		\coordinate (p5aux1) at ($(p5)+(1,0)$);
	  		\coordinate (p5aux2) at ($(p5)+(dm45)$);
	  		\coordinate (p5aux3) at ($(p5)+(0,-1)$);

	  		\coordinate (p2aux1) at ($(p2)+(108:1)$);
	  		\coordinate (p4aux1) at ($(p4)+(45:1)$);
	  		\coordinate (p7aux1) at ($(p7)+(-108:1)$);

	  		\draw[very thick, larrow] (p1) to (p2);
	  		\draw[very thick, rarrow ] (p2) to (p3);
	  		\draw[very thick, rarrow ] (p3) to (p6);
	  		\draw[very thick, larrow] (p6) to (p7);
	  		\draw[very thick, larrow] (p7) to (p1);
	  		\draw[very thick, larrow] (p5) to (p6);
	  		\draw[very thick, rarrow] (p3) to (p4);
	  		\draw[very thick, larrow] (p4) to (p5);
	  		
	  		\draw[very thick,rarrow ] (p1aux2) to (p1);
	  		
	  		
	  		\draw[very thick,larrow ] (p5aux2) to (p5);
	  		
	  		\draw[very thick, rarrow ] (p2aux1) to (p2);
	  		\draw[very thick, larrow] (p4aux1) to (p4);
	  		\draw[very thick, larrow] (p7aux1) to (p7);

        		\draw[fill, thick] (p1) circle (0.2);
        		\draw[fill=white,thick] (p2) circle (0.2);
            \draw[fill=white, thick] (p3) circle (0.2);
 		    \draw[fill, thick] (p6) circle (0.2);
        		\draw[fill=white, thick] (p7) circle (0.2);
        		\draw[fill=white, thick] (p5) circle (0.2);
        		\draw[fill, thick] (p4) circle (0.2);

        		\node (p1l) at ($(p1aux2)+(180:0.2)$) {$1$};
%
%
        		\node (p4l) at ($(p5aux2)+(-45:0.3)$) {$4$};
%
        		\node (p3l) at ($(p4aux1)+(45:0.35)$) {$3$};
        		\node (p2l) at ($(p2aux1)+(108:0.35)$) {$2$};
        		\node (p5l) at ($(p7aux1)+(-108:0.35)$) {$5$};
        		
        		\node at ($(p1l)!0.5!(p2l)$) {$f_1$};
        		\node at ($(p2l)!0.5!(p3l)+(240:0.2)$) {$f_2$};
        		\node at ($(p3l)!0.5!(p4l)$) {$f_3$};
        		\node at ($(p4l)!0.5!(p5l)+(120:0.2)$) {$f_4$};
        		\node at ($(p5l)!0.5!(p1l)$) {$f_5$};
        		\node at (0,0) {$f_6$}; 
        		\node at ($(p3)!0.5!(p5)$) {$f_7$}; 

        
    \end{tikzpicture}}} \, .
\end{equation}
here, the solution of the momentum conservation conditions is 
\begin{equation}
\begin{aligned}
	f_1 &= \frac{\ab{15}}{\ab{25}} \, , \quad	
	f_2 = \frac{\ab{24}}{\ab{34}}\, , \quad
	f_3 = -\frac{\ab{23}}{\ab{24}}\, , \quad
	f_4 = -\frac{\ab{24}}{\ab{25}}\, , \quad \\
	f_5 &= -\frac{\ab{25}}{\ab{12}}\, , \quad
	f_6 = -\frac{\ab{12}\ab{45}}{\ab{15}\ab{24}}\, , \quad
	f_7 = -\frac{\ab{25}\ab{34}}{\ab{23}\ab{45}}\, . \quad
\end{aligned}
\end{equation}
Now let us consider only cuts that dominate in the planar limit. For these, we can use the rule from equation \eqref{eq:RuleFermionPlanar}. Starting with one fermion pair, 
\begin{equation}
\vcenter{\hbox{\begin{tikzpicture}[scale=0.8]
			
			\coordinate (d45) at (45:1);
			\coordinate (dm45) at (-45:1);
			\coordinate (d135) at (135:1);
			\coordinate (dm135) at (-135:1);
			
	  		\coordinate (p1) at (180:1);
	  		\coordinate (p2) at (108:1);
	  		\coordinate (p3) at (36:1);
	  		\coordinate (p6) at (-36:1);
	  		\coordinate (p7) at (-108:1);
	  		
	  		\coordinate (p4) at ($(p3)+(1.2,0)$);
	  		\coordinate (p5) at ($(p6)+(1.2,0)$);
	  		
	  		\coordinate (p1aux1) at ($(p1)+(dm135)$);
	  		\coordinate (p1aux2) at ($(p1)+(-1,0)$);
	  		\coordinate (p1aux3) at ($(p1)+(d135)$);

	  		\coordinate (p3aux1) at ($(p3)+(60:1)$);
	  		\coordinate (p3aux2) at ($(p3)+(90:1)$);
	  		\coordinate (p3aux3) at ($(p3)+(120:1)$);

	  		\coordinate (p5aux1) at ($(p5)+(1,0)$);
	  		\coordinate (p5aux2) at ($(p5)+(dm45)$);
	  		\coordinate (p5aux3) at ($(p5)+(0,-1)$);

	  		\coordinate (p2aux1) at ($(p2)+(108:1)$);
	  		\coordinate (p4aux1) at ($(p4)+(45:1)$);
	  		\coordinate (p7aux1) at ($(p7)+(-108:1)$);

	  		\draw[very thick, rarrow,blue] (p1) to (p2);
	  		\draw[very thick, rarrow] (p2) to (p3);
	  		\draw[very thick, rarrow] (p3) to (p6);
	  		\draw[very thick, rarrow] (p6) to (p7);
	  		\draw[very thick, rarrow] (p7) to (p1);
	  		\draw[very thick, rarrow] (p5) to (p6);
	  		\draw[very thick, rarrow] (p3) to (p4);
	  		\draw[very thick, rarrow] (p4) to (p5);
	  		
	  		\draw[very thick, rarrow,blue] (p1aux2) to (p1);
	  		
	  		
	  		\draw[very thick, larrow] (p5aux2) to (p5);
	  		
	  		\draw[very thick, larrow,blue] (p2aux1) to (p2);
	  		\draw[very thick, rarrow] (p4aux1) to (p4);
	  		\draw[very thick, larrow] (p7aux1) to (p7);

        		\draw[fill, thick] (p1) circle (0.2);
        		\draw[fill=white,thick] (p2) circle (0.2);
            \draw[fill=white, thick] (p3) circle (0.2);
 		    \draw[fill, thick] (p6) circle (0.2);
        		\draw[fill=white, thick] (p7) circle (0.2);
        		\draw[fill=white, thick] (p5) circle (0.2);
        		\draw[fill, thick] (p4) circle (0.2);

        		\node (p1l) at ($(p1aux2)+(180:0.2)$) {$1$};
%
%
        		\node (p4l) at ($(p5aux2)+(-45:0.3)$) {$4$};
%
        		\node (p3l) at ($(p4aux1)+(45:0.35)$) {$3$};
        		\node (p2l) at ($(p2aux1)+(108:0.35)$) {$2$};
        		\node (p5l) at ($(p7aux1)+(-108:0.35)$) {$5$};
        	   
    \end{tikzpicture}}} 
\begin{aligned}
    &= \text{PT}_{13}\frac{\ab{25}}{\ab{15}}\left(\frac{\ab{15}\ab{23}}{\ab{13}\ab{25}}\right)^4 \\
    &= \frac{\ab{15}^2\ab{23}^3}{\ab{12}\ab{25}^3\ab{34}\ab{45}} \, ,
\end{aligned}
\end{equation}
which is a two-loop prefactor in the corresponding amplitude that accompanies this penta-box prescriptive master-integral, this appears exactly in the two-loop computation of \cite{Abreu:2019odu,DeLaurentis:2023izi,DeLaurentis:2023nss}. Similarly, for two quark flavors, one possible pre-factor is
\begin{equation}
\vcenter{\hbox{\begin{tikzpicture}[scale=0.8]
			
			\coordinate (d45) at (45:1);
			\coordinate (dm45) at (-45:1);
			\coordinate (d135) at (135:1);
			\coordinate (dm135) at (-135:1);
			
	  		\coordinate (p1) at (180:1);
	  		\coordinate (p2) at (108:1);
	  		\coordinate (p3) at (36:1);
	  		\coordinate (p6) at (-36:1);
	  		\coordinate (p7) at (-108:1);
	  		
	  		\coordinate (p4) at ($(p3)+(1.2,0)$);
	  		\coordinate (p5) at ($(p6)+(1.2,0)$);
	  		
	  		\coordinate (p1aux1) at ($(p1)+(dm135)$);
	  		\coordinate (p1aux2) at ($(p1)+(-1,0)$);
	  		\coordinate (p1aux3) at ($(p1)+(d135)$);

	  		\coordinate (p3aux1) at ($(p3)+(60:1)$);
	  		\coordinate (p3aux2) at ($(p3)+(90:1)$);
	  		\coordinate (p3aux3) at ($(p3)+(120:1)$);

	  		\coordinate (p5aux1) at ($(p5)+(1,0)$);
	  		\coordinate (p5aux2) at ($(p5)+(dm45)$);
	  		\coordinate (p5aux3) at ($(p5)+(0,-1)$);

	  		\coordinate (p2aux1) at ($(p2)+(108:1)$);
	  		\coordinate (p4aux1) at ($(p4)+(45:1)$);
	  		\coordinate (p7aux1) at ($(p7)+(-108:1)$);

	  		\draw[very thick, rarrow,blue] (p1) to (p2);
	  		\draw[very thick, rarrow] (p2) to (p3);
	  		\draw[very thick, rarrow] (p3) to (p6);
	  		\draw[very thick, rarrow] (p6) to (p7);
	  		\draw[very thick, rarrow] (p7) to (p1);
	  		\draw[very thick, rarrow] (p5) to (p6);
	  		\draw[very thick, rarrow] (p3) to (p4);
	  		\draw[very thick, rarrow,blue] (p4) to (p5);
	  		
	  		\draw[very thick, rarrow,blue] (p1aux2) to (p1);
	  		
	  		
	  		\draw[very thick, larrow,blue] (p5aux2) to (p5);
	  		
	  		\draw[very thick, larrow,blue] (p2aux1) to (p2);
	  		\draw[very thick, rarrow,blue] (p4aux1) to (p4);
	  		\draw[very thick, larrow] (p7aux1) to (p7);

        		\draw[fill, thick] (p1) circle (0.2);
        		\draw[fill=white,thick] (p2) circle (0.2);
            \draw[fill=white, thick] (p3) circle (0.2);
 		    \draw[fill, thick] (p6) circle (0.2);
        		\draw[fill=white, thick] (p7) circle (0.2);
        		\draw[fill=white, thick] (p5) circle (0.2);
        		\draw[fill, thick] (p4) circle (0.2);

        		\node (p1l) at ($(p1aux2)+(180:0.2)$) {$1$};
%
%
        		\node (p4l) at ($(p5aux2)+(-45:0.3)$) {$4$};
%
        		\node (p3l) at ($(p4aux1)+(45:0.35)$) {$3$};
        		\node (p2l) at ($(p2aux1)+(108:0.35)$) {$2$};
        		\node (p5l) at ($(p7aux1)+(-108:0.35)$) {$5$};
        	   
    \end{tikzpicture}}} 
\begin{aligned}
    &= \text{PT}_{13}\frac{\ab{25}}{\ab{15}} \frac{\ab{24}}{\ab{23}}\left(\frac{\ab{15}\ab{23}}{\ab{13}\ab{25}}\right)^4 \\
    &= \frac{\ab{15}^2\ab{23}^2\ab{24}}{\ab{12}\ab{25}^3\ab{34}\ab{45}} \, ,
\end{aligned}
\end{equation}
which also contributes as a new two-loop cut.

The same logic goes through beyond MHV. At six points and $k=3$ the simplest leading singularities are supported on co-dimension one cells of $Gr(3,6)$. Consider the $(234)=0$ cell, with negative-helicity legs $1,3,5$,
\begin{equation}
\vcenter{\hbox{\begin{tikzpicture}[scale=0.8]
    \coordinate (a)  at (120:1.2);
    \coordinate (b)  at (60:1.2);
    \coordinate (c1) at (0:1.2);
    \coordinate (c2) at (-60:1.2);
    \coordinate (d1) at (-120:1.2);
    \coordinate (d2) at (180:1.2);
    \coordinate (C1) at ($(c1)+(-30:1.2)$);
    \coordinate (C2) at ($(c2)+(-30:1.2)$);
    \coordinate (D1) at ($(d1)+(-150:1.2)$);
    \coordinate (D2) at ($(d2)+(-150:1.2)$);

    \coordinate (x1) at ($(a)+(120:1)$);
    \coordinate (x2) at ($(b)+(60:1)$);
    \coordinate (x3) at ($(C1)+(15:1)$);
    \coordinate (x4) at ($(C2)+(-75:1)$);
    \coordinate (x5) at ($(D1)+(-105:1)$);
    \coordinate (x6) at ($(D2)+(165:1)$);

    \draw[very thick, intRarrow] (a)--(b);
    \draw[very thick, intRarrow] (b)--(c1);
    \draw[very thick, intRarrow] (C1)--(c1);
    \draw[very thick, intRarrow] (C1)--(C2);
    \draw[very thick, intRarrow] (c2)--(C2);
    \draw[very thick, intRarrow] (c2)--(d1);
    \draw[very thick, intRarrow] (D1)--(d1);
    \draw[very thick, intRarrow] (D1)--(D2);
    \draw[very thick, intRarrow] (d2)--(D2);
    \draw[very thick, intRarrow] (d2)--(a);
    \draw[very thick, intRarrow] (c1)--(c2);
    \draw[very thick, intRarrow] (d1)--(d2);

    \draw[very thick, extLarrow] (a)--(x1);
    \draw[very thick, extRarrow] (b)--(x2);
    \draw[very thick, extLarrow] (C1)--(x3);
    \draw[very thick, extRarrow] (C2)--(x4);
    \draw[very thick, extLarrow] (D1)--(x5);
    \draw[very thick, extRarrow] (D2)--(x6);

    \foreach \v in {a,c1,d1,C2,D2} \draw[fill, thick] (\v) circle (0.2);
    \foreach \v in {b,c2,d2,C1,D1} \draw[fill=white, thick] (\v) circle (0.2);

    \node at ($(x1)+(120:0.35)$) {$1$};
    \node at ($(x2)+(60:0.35)$) {$2$};
    \node at ($(x3)+(15:0.35)$) {$3$};
    \node at ($(x4)+(-75:0.35)$) {$4$};
    \node at ($(x5)+(-105:0.35)$) {$5$};
    \node at ($(x6)+(165:0.35)$) {$6$};

    \node at (90:1.9) {$f_1$};
    \node at (30:1.9) {$f_2$};
    \node at ($(C1)!0.5!(C2)+(-30:0.75)$) {$f_3$};
    \node at (0,-1.9) {$f_4$};
    \node at ($(D1)!0.5!(D2)+(-150:0.75)$) {$f_5$};
    \node at (150:1.9) {$f_6$};
    \node at (0,0) {$f_7$};
    \node at ($(c1)!0.5!(C2)$) {$f_8$};
    \node at ($(d1)!0.5!(D2)$) {$f_9$};
  \end{tikzpicture}}} \, . \label{eq:hexbox}
\end{equation}
Here the solution in face variables is
\begin{equation}
\begin{aligned}
	f_1 &= -\frac{s_{156}}{\langle 2|5{+}6|1]} \, , \quad
	f_2 = -\frac{\langle 2|5{+}6|1]}{\langle 3|5{+}6|1]} \, , \quad
	f_3 = \frac{\langle 3|5{+}6|1]}{\langle 4|5{+}6|1]} \, , \\
	f_4 &= -\frac{\ab{34}\Sb{56}\,\langle 2|5{+}6|1]}{\langle 2|1{+}5|6]\,\langle 3|5{+}6|1]} \, , \quad
	f_5 = -\frac{\langle 2|1{+}5|6]}{\langle 2|1{+}6|5]} \, , \quad
	f_6 = \frac{\langle 2|5{+}6|1]}{\langle 2|1{+}5|6]} \, , \\
	f_7 &= -\frac{\langle 2|1{+}5|6]\,\langle 3|5{+}6|1]}{s_{156}\,\ab{23}\Sb{61}} \, , \quad
	f_8 = -\frac{\ab{23}\,\langle 4|5{+}6|1]}{\ab{34}\,\langle 2|5{+}6|1]} \, , \quad
	f_9 = -\frac{\Sb{61}\,\langle 2|1{+}6|5]}{\Sb{56}\,\langle 2|5{+}6|1]} \, ,
\end{aligned} \label{eq:hexboxfaces}
\end{equation}
where we have shortened $\langle i|a{+}b|j] = \ab{ia}[aj]+\ab{ib}[bj]$. With these helicities, the graph admits two orientations, whose only closed cycle is in the hexagon, the two orientations correspond to the two $\mathcal{J}$-factors 
\begin{equation}
	\mathcal{J}_{\circlearrowright} = 1 + f_7 = -\frac{\langle 3|1{+}5|6]\,\langle 2|5{+}6|1]}{s_{156}\,\ab{23}\Sb{61}} \, , \qquad
	\mathcal{J}_{\circlearrowleft} = 1 + \frac{1}{f_7} = \frac{\langle 3|1{+}5|6]\,\langle 2|5{+}6|1]}{\langle 2|1{+}5|6]\,\langle 3|5{+}6|1]} \, .
\end{equation}
Before writing the quark contributions, let us compute the pure-gluon form without cycles (with $\mathcal{J}=1$),
\begin{equation}
	\Omega_0 = \frac{\langle 3|1{+}5|6]^4}{\ab{23}\ab{34}\Sb{56}\Sb{61}\,s_{156}\,\langle 4|5{+}6|1]\,\langle 2|1{+}6|5]} \, .
\end{equation}
Now, adding the two possible cycles yields
\begin{equation}
\begin{aligned}
	\frac{\Omega_0}{\mathcal{J}_{\circlearrowright}^4} &= \frac{s_{156}^3\,\ab{23}^3\Sb{61}^3}{\ab{34}\Sb{56}\,\langle 2|5{+}6|1]^4\,\langle 4|5{+}6|1]\,\langle 2|1{+}6|5]} \, , \\
	\frac{\Omega_0}{\mathcal{J}_{\circlearrowleft}^4} &= \frac{\langle 2|1{+}5|6]^4\,\langle 3|5{+}6|1]^4}{\ab{23}\ab{34}\Sb{56}\Sb{61}\,s_{156}\,\langle 2|5{+}6|1]^4\,\langle 4|5{+}6|1]\,\langle 2|1{+}6|5]} \, .
\end{aligned}
\end{equation}
Given this, we can trivially use our formula to now compute the diagrams with different quark distributions. For instance, a single pair on legs $1,2$ gives
\begin{equation}
	\frac{\Omega_0}{\mathcal{J}_{\circlearrowright}^4}\,\frac{1}{f_1} = \frac{s_{156}^2\,\ab{23}^3\Sb{61}^3}{\ab{34}\Sb{56}\,\langle 2|5{+}6|1]^3\,\langle 4|5{+}6|1]\,\langle 2|1{+}6|5]} \, .
\end{equation}
For three-flavor quark pairs we find, for the two orientations,
\begin{equation}
\vcenter{\hbox{\begin{tikzpicture}[scale=0.8]
    \coordinate (a)  at (120:1.2);
    \coordinate (b)  at (60:1.2);
    \coordinate (c1) at (0:1.2);
    \coordinate (c2) at (-60:1.2);
    \coordinate (d1) at (-120:1.2);
    \coordinate (d2) at (180:1.2);
    \coordinate (C1) at ($(c1)+(-30:1.2)$);
    \coordinate (C2) at ($(c2)+(-30:1.2)$);
    \coordinate (D1) at ($(d1)+(-150:1.2)$);
    \coordinate (D2) at ($(d2)+(-150:1.2)$);

    \coordinate (x1) at ($(a)+(120:1)$);
    \coordinate (x2) at ($(b)+(60:1)$);
    \coordinate (x3) at ($(C1)+(15:1)$);
    \coordinate (x4) at ($(C2)+(-75:1)$);
    \coordinate (x5) at ($(D1)+(-105:1)$);
    \coordinate (x6) at ($(D2)+(165:1)$);

    \draw[very thick, blue, intRarrow] (a)--(b);
    \draw[very thick, intRarrow] (b)--(c1);
    \draw[very thick, intRarrow] (C1)--(c1);
    \draw[very thick, blue, intRarrow] (C1)--(C2);
    \draw[very thick, intRarrow] (c2)--(C2);
    \draw[very thick, intRarrow] (c2)--(d1);
    \draw[very thick, intRarrow] (D1)--(d1);
    \draw[very thick, blue, intRarrow] (D1)--(D2);
    \draw[very thick, intRarrow] (d2)--(D2);
    \draw[very thick, intRarrow] (d2)--(a);
    \draw[very thick, intRarrow] (c1)--(c2);
    \draw[very thick, intRarrow] (d1)--(d2);

    \draw[very thick, blue, extLarrow] (a)--(x1);
    \draw[very thick, blue, extRarrow] (b)--(x2);
    \draw[very thick, blue, extLarrow] (C1)--(x3);
    \draw[very thick, blue, extRarrow] (C2)--(x4);
    \draw[very thick, blue, extLarrow] (D1)--(x5);
    \draw[very thick, blue, extRarrow] (D2)--(x6);

    \foreach \v in {a,c1,d1,C2,D2} \draw[fill, thick] (\v) circle (0.2);
    \foreach \v in {b,c2,d2,C1,D1} \draw[fill=white, thick] (\v) circle (0.2);

    \node at ($(x1)+(120:0.35)$) {$1$};
    \node at ($(x2)+(60:0.35)$) {$2$};
    \node at ($(x3)+(15:0.35)$) {$3$};
    \node at ($(x4)+(-75:0.35)$) {$4$};
    \node at ($(x5)+(-105:0.35)$) {$5$};
    \node at ($(x6)+(165:0.35)$) {$6$};
  \end{tikzpicture}}}
\begin{aligned}
	&= \frac{\Omega_0}{\mathcal{J}_{\circlearrowright}^4}\,\frac{1}{f_1 f_3 f_5} \\
	&= \frac{s_{156}^2\,\ab{23}^3\Sb{61}^3}{\ab{34}\Sb{56}\,\langle 2|5{+}6|1]^3\,\langle 3|5{+}6|1]\,\langle 2|1{+}5|6]} \, ,
\end{aligned}
\end{equation}
\begin{equation}
\vcenter{\hbox{\begin{tikzpicture}[scale=0.8]
    \coordinate (a)  at (120:1.2);
    \coordinate (b)  at (60:1.2);
    \coordinate (c1) at (0:1.2);
    \coordinate (c2) at (-60:1.2);
    \coordinate (d1) at (-120:1.2);
    \coordinate (d2) at (180:1.2);
    \coordinate (C1) at ($(c1)+(-30:1.2)$);
    \coordinate (C2) at ($(c2)+(-30:1.2)$);
    \coordinate (D1) at ($(d1)+(-150:1.2)$);
    \coordinate (D2) at ($(d2)+(-150:1.2)$);

    \coordinate (x1) at ($(a)+(120:1)$);
    \coordinate (x2) at ($(b)+(60:1)$);
    \coordinate (x3) at ($(C1)+(15:1)$);
    \coordinate (x4) at ($(C2)+(-75:1)$);
    \coordinate (x5) at ($(D1)+(-105:1)$);
    \coordinate (x6) at ($(D2)+(165:1)$);

    \draw[very thick, intRarrow] (b)--(a);
    \draw[very thick, blue, intRarrow] (c1)--(b);
    \draw[very thick, blue, intRarrow] (C1)--(c1);
    \draw[very thick, intRarrow] (C1)--(C2);
    \draw[very thick, blue, intRarrow] (c2)--(C2);
    \draw[very thick, blue, intRarrow] (d1)--(c2);
    \draw[very thick, blue, intRarrow] (D1)--(d1);
    \draw[very thick, intRarrow] (D1)--(D2);
    \draw[very thick, blue, intRarrow] (d2)--(D2);
    \draw[very thick, blue, intRarrow] (a)--(d2);
    \draw[very thick, intRarrow] (c2)--(c1);
    \draw[very thick, intRarrow] (d2)--(d1);

    \draw[very thick, blue, extLarrow] (a)--(x1);
    \draw[very thick, blue, extRarrow] (b)--(x2);
    \draw[very thick, blue, extLarrow] (C1)--(x3);
    \draw[very thick, blue, extRarrow] (C2)--(x4);
    \draw[very thick, blue, extLarrow] (D1)--(x5);
    \draw[very thick, blue, extRarrow] (D2)--(x6);

    \foreach \v in {a,c1,d1,C2,D2} \draw[fill, thick] (\v) circle (0.2);
    \foreach \v in {b,c2,d2,C1,D1} \draw[fill=white, thick] (\v) circle (0.2);

    \node at ($(x1)+(120:0.35)$) {$1$};
    \node at ($(x2)+(60:0.35)$) {$2$};
    \node at ($(x3)+(15:0.35)$) {$3$};
    \node at ($(x4)+(-75:0.35)$) {$4$};
    \node at ($(x5)+(-105:0.35)$) {$5$};
    \node at ($(x6)+(165:0.35)$) {$6$};
  \end{tikzpicture}}}
\begin{aligned}
	&= \frac{\Omega_0}{\mathcal{J}_{\circlearrowleft}^4}\, f_2 f_4 f_6 \\
	&= \frac{\langle 2|1{+}5|6]^2\,\langle 3|5{+}6|1]^2}{\ab{23}\Sb{61}\,s_{156}\,\langle 2|5{+}6|1]\,\langle 4|5{+}6|1]\,\langle 2|1{+}6|5]} \, .
\end{aligned}
\end{equation}
As it will become clear, these diagrams contribute to two-mass hard cuts of the corresponding NMHV one-loop amplitude. 

\subsection{BCFW bridges and inverse soft factors}
\label{subsec:bridges}

On-shell diagrams can be built recursively from two local operations: attaching a BCFW bridge, which increases the number of loops by one, and an inverse soft factor which increases the number of external legs by one, \cite{Arkani-Hamed:2012zlh}. In the Grassmannian, both operations can be seen as an elementary column operation on the matrix $C$, and the corresponding on-shell form can be read off from our formula \eqref{eq:master-form-edges}. In this subsection we derive it for all internal matter assignments.

\paragraph{BCFW bridges} Let us begin by looking at the BCFW bridges. There are only two types of bridges we can consider: a helicity-conserving and a helicity-changing bridge. The first corresponds to the following diagram
\begin{equation}
  \begin{tikzpicture}[scale=0.8]
    \coordinate (W) at (0,0.6);
    \coordinate (B) at (0,-0.6);
    \coordinate (F) at (-2.1,0);
    \coordinate (Fa) at (-1.6,0.6);
    \coordinate (Fb) at (-1.6,-0.6);
    \coordinate (Wa) at ($(W)+(30:1)$);
    \coordinate (Bb) at ($(B)+(-30:1)$);
    \coordinate (F1) at ($(F)+(150:1.7)$);
    \coordinate (F2) at ($(F)+(-150:1.7)$);

    \draw[very thick, intRarrow] (W)--(B);
    \draw[very thick, extRarrow] (W)--(Fa);
    \draw[very thick, extRarrow] (B)--(Fb);

    \draw[very thick, extLarrow] (W)--(Wa);
    \draw[very thick, extLarrow] (B)--(Bb);
    \draw[very thick] (F)--(F1);
    \draw[very thick] (F)--(F2);

    \draw[very thick, fill=white] (F) ellipse (0.75 and 1.2);
    \draw[fill=white, thick] (W) circle (0.2);
    \draw[fill, thick] (B) circle (0.2);

    \node at (F) {$\mathcal{F}$};
    \node at ($(F)+(-1.25,0.08)$) {$\vdots$};
    \node at ($(Wa)+(30:0.3)$) {$a$};
    \node at ($(Bb)+(-30:0.3)$) {$b$};
    \node at ($(W)!0.5!(Fa)+(-0.1,0.4)$) {$\hat{a}$};
    \node at ($(B)!0.5!(Fb)+(-0.1,-0.4)$) {$\hat{b}$};
    \node at ($(W)!0.5!(B)+(0.4,0)$) {$\alpha$};
  \end{tikzpicture}
\end{equation}
In this picture it is then clear why it is called ``helicity-preserving'' - the helicity flow of particles $\hat{a}$ and $\hat{b}$ is preserved to the external legs. The form corresponding to the full diagram above can be separated into
\begin{equation}
	\Omega = \frac{\dd \alpha}{\alpha^{\Delta_I}} \left( \frac{\mathcal{J}}{\mathcal{J}_{\mathcal{F}}}\right)^{-4} \Omega_{\mathcal{F}} \delta[C,\Lambda] \, ,
\end{equation}
where $\Omega_{\mathcal{F}}$ and $\mathcal{J}_{\mathcal{F}}$ are the form, stripped of its delta functions, and the Jacobian factor associated with the lower-loop on-shell diagram $\mathcal{F}$. It is easy to see that now all the paths that start from $a$ either go through $\hat{a}$ or through $\hat{b}$, whereas the ones from $b$ are unchanged from $\hat{b}$. In terms of the $C$-matrix entries, we write this as
\begin{equation}
	\begin{cases}
		C_{ak} = (C_{\mathcal{F}})_{\hat{a}k} + \alpha ( (C_{\mathcal{F}})_{\hat{b}k} - \delta_{bk}) \\
		C_{bk} = (C_{\mathcal{F}})_{\hat{b}k}
	\end{cases} \, ,
\end{equation}
which allows us to read the on-shell conditions
\begin{equation}
\begin{cases}
	\tl_{a} =  C_{ak} \tl_k = [(C_{\mathcal{F}})_{\hat{a}k} + \alpha (C_{\mathcal{F}})_{\hat{b}k}]\tl_k \\
	\tl_{b} = C_{bk} \tl_k = (C_{\mathcal{F}})_{\hat{b}k} \tl_k
\end{cases} \, ,
\end{equation}
thus, this diagram trivially corresponds to a BCFW-shift with a parameter $z = \alpha$,
\begin{equation}
	\tl_{\hat{a}} = \tl_a - \alpha \tl_b \, .
\end{equation}
Since no new cycles are created with this bridge, the form for this operation is simply given by
\begin{equation}
	\Omega = \frac{\dd \alpha}{\alpha^{\Delta_I}} \Omega_\mathcal{F}(\alpha) \delta[C_{\mathcal{F}},\hat{\Lambda}] \,,
\end{equation}
and the form $\Omega_{\mathcal{F}}$ is evaluated on the shifted kinematics above. Notice how this form holds for any particle in the bridge, provided $\Delta_I$ is chosen appropriately.

When the bridge is helicity-changing, we need to be more careful with the way the $C$-matrix elements transform. The corresponding diagram is
\begin{equation}
  \begin{tikzpicture}[scale=0.8]
    \coordinate (W) at (0,0.6);
    \coordinate (B) at (0,-0.6);
    \coordinate (F) at (-2.1,0);
    \coordinate (Fa) at (-1.6,0.6);
    \coordinate (Fb) at (-1.6,-0.6);
    \coordinate (Wa) at ($(W)+(30:1)$);
    \coordinate (Bb) at ($(B)+(-30:1)$);
    \coordinate (F1) at ($(F)+(150:1.7)$);
    \coordinate (F2) at ($(F)+(-150:1.7)$);

    \draw[very thick, intRarrow] (B)--(W);        
    \draw[very thick, extRarrow] (W)--(Fa);
    \draw[very thick, extLarrow] (B)--(Fb);       

    \draw[very thick, extRarrow] (W)--(Wa);       
    \draw[very thick, extLarrow] (B)--(Bb);
    \draw[very thick] (F)--(F1);
    \draw[very thick] (F)--(F2);

    \draw[very thick, fill=white] (F) ellipse (0.75 and 1.2);
    \draw[fill=white, thick] (W) circle (0.2);
    \draw[fill, thick] (B) circle (0.2);

    \node at (F) {$\mathcal{F}$};
    \node at ($(F)+(-1.25,0.08)$) {$\vdots$};
    \node at ($(Wa)+(30:0.3)$) {$a$};
    \node at ($(Bb)+(-30:0.3)$) {$b$};
    \node at ($(W)!0.5!(Fa)+(-0.1,0.4)$) {$\hat{a}$};
    \node at ($(B)!0.5!(Fb)+(-0.1,-0.4)$) {$\hat{b}$};
    \node at ($(W)!0.5!(B)+(0.4,0)$) {$\alpha$};
  \end{tikzpicture}
\end{equation}
As before, we want to write the entries of $C$ in terms of the entries of $C_{\mathcal{F}}$ and the bridge parameter $\alpha$. It is not hard to check that the changes in the entries are
\begin{equation}
  C_{bk}=\alpha\,(C_{\mathcal F})_{\hat ak}\sum_{n=0}^\infty (\alpha p)^n=\frac{\alpha\,(C_{\mathcal F})_{\hat ak}}{1-\alpha\,p}\,,\qquad
  C_{ba}= \frac{\alpha}{1-\alpha\,p}\,.
\end{equation}
where we defined $p = (C_{\mathcal F})_{\hat{a}\hat{b}}$, and as usual, we summed the geometric series $\sum_n(\alpha p)^n=1/(1- \alpha p)$, which is precisely $\mathcal{J}_{\mathcal{F}}/ \mathcal{J}$. Kinematically, we can read from the diagram that
\begin{equation}
  \tl_b=\alpha\,\big(\tl_a+\tl_{\hat a}\big)\qquad\Longrightarrow\qquad \tl_{\hat a}=-\Big(\tl_a-\frac1\alpha\,\tl_b\Big)\,,
  \label{eq:hcbridge-Kin}
\end{equation}
which is a BCFW shift with parameter $z=1/\alpha$. Finally, to understand the change in the form, let us write the transformation in $C$ as $C = g \cdot C_{\mathcal{F}}\cdot M$, with $M=\mathbf 1+\frac{1}{\alpha}E_{\hat a\hat b}$ the matrix that implements the shift \eqref{eq:hcbridge-Kin}. In this, $g$ differs from the identity only in the column of the source $b$, where it is given by
\begin{equation}
  g=\begin{pmatrix}\mathbf 1 & -\dfrac{\alpha\,(C_{\mathcal F})_{A\hat b}}{1-\alpha\,p}\\[10pt] 0 & \dfrac{\alpha}{1-\alpha\,p}\end{pmatrix}
  \qquad\Longrightarrow\qquad \det g=\frac{\alpha}{1-\alpha\,p}\,,
\end{equation}
where $A$ labels the remaining sources. With this, the form can be rewritten as
\begin{equation}
  \Big(\frac{\mathcal J}{\mathcal J_{\mathcal F}}\Big)^{-4}\delta[C,\Lambda]
  =\Big(\frac{\mathcal J}{\mathcal J_{\mathcal F}}\,\det g\Big)^{-4}\delta[C_{\mathcal F},\hat\Lambda]
  =\left(\frac{1}{\alpha}\right)^4\,\delta[C_{\mathcal F},\hat\Lambda]=z^4\,\delta[C_{\mathcal F},\hat\Lambda]\,,
\end{equation}
for any species of $I$. Together with $\dd\alpha\,\alpha^{-\Delta_I}=-\dd z\,z^{\Delta_I-2}$ this gives, up to a sign,
\begin{equation}
  \Omega=\dd z\, z^{2+\Delta_I} \Omega_{\mathcal F}(z)\,\delta[C_{\mathcal F},\hat\Lambda]\,.
  \label{eq:bridge-any}
\end{equation}
Note that for gluons we obtain the familiar case of a helicity changing bridge
\begin{equation}
	\Omega = \dd z \, z^3 \Omega_{\mathcal{F}}(z) \delta[C_{\mathcal{F}},\hat{\Lambda}] \, .
\end{equation}
For the cases with fermions, it is useful to represent them graphically for the sake of clarity
\begin{equation}
    \begin{aligned}
	\vcenter{\hbox{\begin{tikzpicture}[scale=0.65,rotate=-90,decoration={,markings,mark=at position 0.7 with {\arrow{latex}}}]
    		\coordinate (shiftv) at (0.8,0);
 
        		\coordinate (p1) at ($({cos(0)},{sin(0)})$);
       		\coordinate (p2) at ($({cos(120)},{sin(120)})$);
        		\coordinate (p3) at ($({cos(-120)},{sin(-120)})$);
        		\coordinate (p1a) at ($0.2*({cos(0)},{sin(0)})$);
        		\coordinate (p2a) at ($0.2*({cos(120)},{sin(120)})$);
        		\coordinate (p3a) at ($0.2*({cos(-120)},{sin(-120)})$);

        		\draw[ thick] (shiftv) circle (0.2);
        		
        		\draw[very thick,postaction={decorate}] ($(-0.2,0)+(shiftv)$) to ($(0.2,0)-(shiftv)$);

        		\draw[blue, very thick] ($(60:0.2)+(shiftv)$) to ($(60:1)+(shiftv)$);
        		\draw[blue, very thick] ($(-90:0.2)+(shiftv)$) to ($(-90:1)+(shiftv)$);

        		\draw[fill,thick] ($-1*(shiftv)$) circle (0.2);
        		
        		\draw[blue,very thick] ($(120:1)- (shiftv)$) to ($(120:0.2) - (shiftv)$);
        		
        		\draw[blue,very thick] ($(-90:1)-(shiftv)$) to ($(-90:0.2)-(shiftv)$);
        		
        		\node (p1t) at ($(120:0.5)-(shiftv)-(0.3,0)$){$a$};
        		\node (p2t) at ($(-90:0.6)-(shiftv)-(0.3,0)$){$\hat{a}$};
        		\node (p3t) at ($(60:0.5)+(shiftv)+(0.3,0)$){$b$};
        		\node (p4t) at ($(-90:0.6)+(shiftv)+(0.3,0)$){$\hat{b}$};
        		\node (p4t) at ($(0,0.3)$){$I$};
		\draw[very thick] (0,-1.6) ellipse (1.5 and 0.7);
		\node at (0,-1.65) {\textbf{$\mathcal{F}$}};
		\draw[very thick] ($(-145:1)+ (0,-1.65)$) to ($(-145:1)+ (0,-1.65) + (-120:0.8)$);
		\draw[very thick] ($(-35:1)+ (0,-1.65)$) to ($(-35:1)+ (0,-1.65) + (-60:0.8)$);
		\node[rotate=90] at (0,-2.65) {$\dots$};
    \end{tikzpicture}}} &=
    \vcenter{\hbox{\begin{tikzpicture}[scale=0.65,rotate=-90,decoration={,markings,mark=at position 0.7 with {\arrow{latex}}}]
    		\coordinate (shiftv) at (0.8,0);
 
        		\coordinate (p1) at ($({cos(0)},{sin(0)})$);
       		\coordinate (p2) at ($({cos(120)},{sin(120)})$);
        		\coordinate (p3) at ($({cos(-120)},{sin(-120)})$);
        		\coordinate (p1a) at ($0.2*({cos(0)},{sin(0)})$);
        		\coordinate (p2a) at ($0.2*({cos(120)},{sin(120)})$);
        		\coordinate (p3a) at ($0.2*({cos(-120)},{sin(-120)})$);

        		\draw[ thick] (shiftv) circle (0.2);
        		
        		\draw[very thick,postaction={decorate}] ($(-0.2,0)+(shiftv)$) to ($(0.2,0)-(shiftv)$);

        		\draw[very thick] ($(60:0.2)+(shiftv)$) to ($(60:1)+(shiftv)$);
        		\draw[very thick] ($(-90:0.2)+(shiftv)$) to ($(-90:1)+(shiftv)$);

        		\draw[fill,thick] ($-1*(shiftv)$) circle (0.2);
        		
        		\draw[blue,very thick] ($(120:1)- (shiftv)$) to ($(120:0.2) - (shiftv)$);
        		
        		\draw[blue,very thick] ($(-90:1)-(shiftv)$) to ($(-90:0.2)-(shiftv)$);
        		
        		\node (p1t) at ($(120:0.5)-(shiftv)-(0.3,0)$){$a$};
        		\node (p2t) at ($(-90:0.6)-(shiftv)-(0.3,0)$){$\hat{a}$};
        		\node (p3t) at ($(60:0.5)+(shiftv)+(0.3,0)$){$b$};
        		\node (p4t) at ($(-90:0.6)+(shiftv)+(0.3,0)$){$\hat{b}$};
        		\node (p4t) at ($(0,0.3)$){$I$};		\draw[very thick] (0,-1.6) ellipse (1.5 and 0.7);
		\node at (0,-1.65) {\textbf{$\mathcal{F}$}};
		\draw[very thick] ($(-145:1)+ (0,-1.65)$) to ($(-145:1)+ (0,-1.65) + (-120:0.8)$);
		\draw[very thick] ($(-35:1)+ (0,-1.65)$) to ($(-35:1)+ (0,-1.65) + (-60:0.8)$);
		\node[rotate=90] at (0,-2.65) {$\dots$};
    \end{tikzpicture}}} = \delta^{4}(\text{P}_{tot}) \int \frac{dz}{z} \mathcal{F}(z) \, , \\
    \vcenter{\hbox{\begin{tikzpicture}[scale=0.65,rotate=-90,decoration={,markings,mark=at position 0.7 with {\arrow{latex}}}]
    		\coordinate (shiftv) at (0.8,0);
 
        		\coordinate (p1) at ($({cos(0)},{sin(0)})$);
       		\coordinate (p2) at ($({cos(120)},{sin(120)})$);
        		\coordinate (p3) at ($({cos(-120)},{sin(-120)})$);
        		\coordinate (p1a) at ($0.2*({cos(0)},{sin(0)})$);
        		\coordinate (p2a) at ($0.2*({cos(120)},{sin(120)})$);
        		\coordinate (p3a) at ($0.2*({cos(-120)},{sin(-120)})$);

        		\draw[ thick] (shiftv) circle (0.2);
        		
        		\draw[blue, very thick,postaction={decorate}] ($(-0.2,0)+(shiftv)$) to ($(0.2,0)-(shiftv)$);

        		\draw[very thick,postaction={decorate}] ($(60:0.2)+(shiftv)$) to ($(60:1)+(shiftv)$);
        		\draw[blue,very thick,postaction={decorate}]  ($(-90:1)+(shiftv)$) to ($(-90:0.2)+(shiftv)$);

        		\draw[fill,thick] ($-1*(shiftv)$) circle (0.2);
        		
        		\draw[very thick,postaction={decorate}] ($(120:1)- (shiftv)$) to ($(120:0.2) - (shiftv)$);
        		
        		\draw[blue,very thick,postaction={decorate}] ($(-90:0.2)-(shiftv)$) to ($(-90:1)-(shiftv)$);
        		
        		\node (p1t) at ($(120:0.5)-(shiftv)-(0.3,0)$){$a$};
        		\node (p2t) at ($(-90:0.6)-(shiftv)-(0.3,0)$){$\hat{a}$};
        		\node (p3t) at ($(60:0.5)+(shiftv)+(0.3,0)$){$b$};
        		\node (p4t) at ($(-90:0.6)+(shiftv)+(0.3,0)$){$\hat{b}$};
        		\node (p4t) at ($(0,0.3)$){$I$};		\draw[very thick] (0,-1.6) ellipse (1.5 and 0.7);
		\node at (0,-1.65) {\textbf{$\mathcal{F}$}};
		\draw[very thick] ($(-145:1)+ (0,-1.65)$) to ($(-145:1)+ (0,-1.65) + (-120:0.8)$);
		\draw[very thick] ($(-35:1)+ (0,-1.65)$) to ($(-35:1)+ (0,-1.65) + (-60:0.8)$);
		\node[rotate=90] at (0,-2.65) {$\dots$};
    \end{tikzpicture}}} &=
    \vcenter{\hbox{\begin{tikzpicture}[scale=0.65,rotate=-90,decoration={,markings,mark=at position 0.7 with {\arrow{latex}}}]
    		\coordinate (shiftv) at (0.8,0);
 
        		\coordinate (p1) at ($({cos(0)},{sin(0)})$);
       		\coordinate (p2) at ($({cos(120)},{sin(120)})$);
        		\coordinate (p3) at ($({cos(-120)},{sin(-120)})$);
        		\coordinate (p1a) at ($0.2*({cos(0)},{sin(0)})$);
        		\coordinate (p2a) at ($0.2*({cos(120)},{sin(120)})$);
        		\coordinate (p3a) at ($0.2*({cos(-120)},{sin(-120)})$);

        		\draw[ thick] (shiftv) circle (0.2);
        		
        		\draw[blue, very thick,postaction={decorate}] ($(-0.2,0)+(shiftv)$) to ($(0.2,0)-(shiftv)$);

        		\draw[blue,very thick,postaction={decorate}]  ($(60:1)+(shiftv)$) to ($(60:0.2)+(shiftv)$);
        		\draw[very thick,postaction={decorate}]  ($(-90:0.2)+(shiftv)$) to ($(-90:1)+(shiftv)$);

        		\draw[fill,thick] ($-1*(shiftv)$) circle (0.2);
        		
        		\draw[very thick,postaction={decorate}] ($(120:1)- (shiftv)$) to ($(120:0.2) - (shiftv)$);
        		
        		\draw[blue,very thick,postaction={decorate}] ($(-90:0.2)-(shiftv)$) to ($(-90:1)-(shiftv)$);
        		
        		\node (p1t) at ($(120:0.5)-(shiftv)-(0.3,0)$){$a$};
        		\node (p2t) at ($(-90:0.6)-(shiftv)-(0.3,0)$){$\hat{a}$};
        		\node (p3t) at ($(60:0.5)+(shiftv)+(0.3,0)$){$b$};
        		\node (p4t) at ($(-90:0.6)+(shiftv)+(0.3,0)$){$\hat{b}$};
        		\node (p4t) at ($(0,0.3)$){$I$};		\draw[very thick] (0,-1.6) ellipse (1.5 and 0.7);
		\node at (0,-1.65) {\textbf{$\mathcal{F}$}};
		\draw[very thick] ($(-145:1)+ (0,-1.65)$) to ($(-145:1)+ (0,-1.65) + (-120:0.8)$);
		\draw[very thick] ($(-35:1)+ (0,-1.65)$) to ($(-35:1)+ (0,-1.65) + (-60:0.8)$);
		\node[rotate=90] at (0,-2.65) {$\dots$};
    \end{tikzpicture}}} = 
    \vcenter{\hbox{\begin{tikzpicture}[scale=0.65,rotate=-90,decoration={,markings,mark=at position 0.7 with {\arrow{latex}}}]
    		\coordinate (shiftv) at (0.8,0);
 
        		\coordinate (p1) at ($({cos(0)},{sin(0)})$);
       		\coordinate (p2) at ($({cos(120)},{sin(120)})$);
        		\coordinate (p3) at ($({cos(-120)},{sin(-120)})$);
        		\coordinate (p1a) at ($0.2*({cos(0)},{sin(0)})$);
        		\coordinate (p2a) at ($0.2*({cos(120)},{sin(120)})$);
        		\coordinate (p3a) at ($0.2*({cos(-120)},{sin(-120)})$);

        		\draw[ thick] (shiftv) circle (0.2);
        		
        		\draw[blue, very thick,postaction={decorate}] ($(-0.2,0)+(shiftv)$) to ($(0.2,0)-(shiftv)$);

        		\draw[blue,very thick,postaction={decorate}] ($(60:1)+(shiftv)$) to ($(60:0.2)+(shiftv)$);
        		\draw[very thick,postaction={decorate}] ($(-90:0.2)+(shiftv)$) to ($(-90:1)+(shiftv)$);

        		\draw[fill,thick] ($-1*(shiftv)$) circle (0.2);
        		
        		\draw[blue,very thick,postaction={decorate}] ($(120:0.2) - (shiftv)$) to ($(120:1)- (shiftv)$);
        		
        		\draw[very thick,postaction={decorate}] ($(-90:1)-(shiftv)$) to ($(-90:0.2)-(shiftv)$);
        		
        		\node (p1t) at ($(120:0.5)-(shiftv)-(0.3,0)$){$a$};
        		\node (p2t) at ($(-90:0.6)-(shiftv)-(0.3,0)$){$\hat{a}$};
        		\node (p3t) at ($(60:0.5)+(shiftv)+(0.3,0)$){$b$};
        		\node (p4t) at ($(-90:0.6)+(shiftv)+(0.3,0)$){$\hat{b}$};
        		\node (p4t) at ($(0,0.3)$){$I$};		\draw[very thick] (0,-1.6) ellipse (1.5 and 0.7);
		\node at (0,-1.65) {\textbf{$\mathcal{F}$}};
		\draw[very thick] ($(-145:1)+ (0,-1.65)$) to ($(-145:1)+ (0,-1.65) + (-120:0.8)$);
		\draw[very thick] ($(-35:1)+ (0,-1.65)$) to ($(-35:1)+ (0,-1.65) + (-60:0.8)$);
		\node[rotate=90] at (0,-2.65) {$\dots$};
    \end{tikzpicture}}} 
     &= \delta^{4}(\text{P}_{tot}) \int dz \mathcal{F}(z) \, , \\
    \vcenter{\hbox{\begin{tikzpicture}[scale=0.7,rotate=-90,decoration={,markings,mark=at position 0.7 with {\arrow{latex}}}]
    		\coordinate (shiftv) at (0.8,0);
 
        		\coordinate (p1) at ($({cos(0)},{sin(0)})$);
       		\coordinate (p2) at ($({cos(120)},{sin(120)})$);
        		\coordinate (p3) at ($({cos(-120)},{sin(-120)})$);
        		\coordinate (p1a) at ($0.2*({cos(0)},{sin(0)})$);
        		\coordinate (p2a) at ($0.2*({cos(120)},{sin(120)})$);
        		\coordinate (p3a) at ($0.2*({cos(-120)},{sin(-120)})$);

        		\draw[ thick] (shiftv) circle (0.2);
        		
        		\draw[blue, very thick,postaction={decorate}]  ($(0.2,0)-(shiftv)$) to ($(-0.2,0)+(shiftv)$);

        		\draw[very thick,postaction={decorate}] ($(60:0.2)+(shiftv)$) to ($(60:1)+(shiftv)$);
        		\draw[blue,very thick,postaction={decorate}]  ($(-90:0.2)+(shiftv)$) to ($(-90:1)+(shiftv)$) ;

        		\draw[fill,thick] ($-1*(shiftv)$) circle (0.2);
        		
        		\draw[very thick,postaction={decorate}] ($(120:1)- (shiftv)$) to ($(120:0.2) - (shiftv)$);
        		
        		\draw[blue,very thick,postaction={decorate}] ($(-90:1)-(shiftv)$) to ($(-90:0.2)-(shiftv)$);
        		
        		\node (p1t) at ($(120:0.5)-(shiftv)-(0.3,0)$){$a$};
        		\node (p2t) at ($(-90:0.6)-(shiftv)-(0.3,0)$){$\hat{a}$};
        		\node (p3t) at ($(60:0.5)+(shiftv)+(0.3,0)$){$b$};
        		\node (p4t) at ($(-90:0.6)+(shiftv)+(0.3,0)$){$\hat{b}$};
        		\node (p4t) at ($(0,0.3)$){$I$};		\draw[very thick] (0,-1.6) ellipse (1.5 and 0.7);
		\node at (0,-1.65) {\textbf{$\mathcal{F}$}};
		\draw[very thick] ($(-145:1)+ (0,-1.65)$) to ($(-145:1)+ (0,-1.65) + (-120:0.8)$);
		\draw[very thick] ($(-35:1)+ (0,-1.65)$) to ($(-35:1)+ (0,-1.65) + (-60:0.8)$);
		\node[rotate=90] at (0,-2.65) {$\dots$};
    \end{tikzpicture}}} &=
    \vcenter{\hbox{\begin{tikzpicture}[scale=0.7,rotate=-90,decoration={,markings,mark=at position 0.7 with {\arrow{latex}}}]
    		\coordinate (shiftv) at (0.8,0);
 
        		\coordinate (p1) at ($({cos(0)},{sin(0)})$);
       		\coordinate (p2) at ($({cos(120)},{sin(120)})$);
        		\coordinate (p3) at ($({cos(-120)},{sin(-120)})$);
        		\coordinate (p1a) at ($0.2*({cos(0)},{sin(0)})$);
        		\coordinate (p2a) at ($0.2*({cos(120)},{sin(120)})$);
        		\coordinate (p3a) at ($0.2*({cos(-120)},{sin(-120)})$);

        		\draw[ thick] (shiftv) circle (0.2);
        		
        		\draw[blue, very thick,postaction={decorate}] ($(0.2,0)-(shiftv)$) to ($(-0.2,0)+(shiftv)$);

        		\draw[blue,very thick,postaction={decorate}]  ($(60:0.2)+(shiftv)$) to ($(60:1)+(shiftv)$);
        		\draw[very thick,postaction={decorate}]  ($(-90:0.2)+(shiftv)$) to ($(-90:1)+(shiftv)$);

        		\draw[fill,thick] ($-1*(shiftv)$) circle (0.2);
        		
        		\draw[very thick,postaction={decorate}] ($(120:1)- (shiftv)$) to ($(120:0.2) - (shiftv)$);
        		
        		\draw[blue,very thick,postaction={decorate}]  ($(-90:1)-(shiftv)$) to ($(-90:0.2)-(shiftv)$);
        		
        		\node (p1t) at ($(120:0.5)-(shiftv)-(0.3,0)$){$a$};
        		\node (p2t) at ($(-90:0.6)-(shiftv)-(0.3,0)$){$\hat{a}$};
        		\node (p3t) at ($(60:0.5)+(shiftv)+(0.3,0)$){$b$};
        		\node (p4t) at ($(-90:0.6)+(shiftv)+(0.3,0)$){$\hat{b}$};
        		\node (p4t) at ($(0,0.3)$){$I$};		\draw[very thick] (0,-1.6) ellipse (1.5 and 0.7);
		\node at (0,-1.65) {\textbf{$\mathcal{F}$}};
		\draw[very thick] ($(-145:1)+ (0,-1.65)$) to ($(-145:1)+ (0,-1.65) + (-120:0.8)$);
		\draw[very thick] ($(-35:1)+ (0,-1.65)$) to ($(-35:1)+ (0,-1.65) + (-60:0.8)$);
		\node[rotate=90] at (0,-2.65) {$\dots$};
    \end{tikzpicture}}} = 
    \vcenter{\hbox{\begin{tikzpicture}[scale=0.7,rotate=-90,decoration={,markings,mark=at position 0.7 with {\arrow{latex}}}]
    		\coordinate (shiftv) at (0.8,0);
 
        		\coordinate (p1) at ($({cos(0)},{sin(0)})$);
       		\coordinate (p2) at ($({cos(120)},{sin(120)})$);
        		\coordinate (p3) at ($({cos(-120)},{sin(-120)})$);
        		\coordinate (p1a) at ($0.2*({cos(0)},{sin(0)})$);
        		\coordinate (p2a) at ($0.2*({cos(120)},{sin(120)})$);
        		\coordinate (p3a) at ($0.2*({cos(-120)},{sin(-120)})$);

        		\draw[ thick] (shiftv) circle (0.2);
        		
        		\draw[blue, very thick,postaction={decorate}] ($(0.2,0)-(shiftv)$) to ($(-0.2,0)+(shiftv)$);

        		\draw[blue,very thick,postaction={decorate}] ($(60:0.2)+(shiftv)$) to ($(60:1)+(shiftv)$) ;
        		\draw[very thick,postaction={decorate}] ($(-90:0.2)+(shiftv)$) to ($(-90:1)+(shiftv)$);

        		\draw[fill,thick] ($-1*(shiftv)$) circle (0.2);
        		
        		\draw[blue,very thick,postaction={decorate}] ($(120:1)- (shiftv)$) to ($(120:0.2) - (shiftv)$);
        		
        		\draw[very thick,postaction={decorate}] ($(-90:1)-(shiftv)$) to ($(-90:0.2)-(shiftv)$);
        		
        		\node (p1t) at ($(120:0.5)-(shiftv)-(0.3,0)$){$a$};
        		\node (p2t) at ($(-90:0.6)-(shiftv)-(0.3,0)$){$\hat{a}$};
        		\node (p3t) at ($(60:0.5)+(shiftv)+(0.3,0)$){$b$};
        		\node (p4t) at ($(-90:0.6)+(shiftv)+(0.3,0)$){$\hat{b}$};
        		\node (p4t) at ($(0,0.3)$){$I$};		\draw[very thick] (0,-1.6) ellipse (1.5 and 0.7);
		\node at (0,-1.65) {\textbf{$\mathcal{F}$}};
		\draw[very thick] ($(-145:1)+ (0,-1.65)$) to ($(-145:1)+ (0,-1.65) + (-120:0.8)$);
		\draw[very thick] ($(-35:1)+ (0,-1.65)$) to ($(-35:1)+ (0,-1.65) + (-60:0.8)$);
		\node[rotate=90] at (0,-2.65) {$\dots$};
    \end{tikzpicture}}} 
     &= \delta^{4}(\text{P}_{tot}) \int z^2  dz \mathcal{F}(z) \, .
	\end{aligned}
    \label{eq:fermionbcfw}
\end{equation}

As an example of the application of these bridges, let us compute the tree level MHV $\psi \bar{\psi}gg$ amplitude
\begin{equation}
	\vcenter{\hbox{\begin{tikzpicture}[scale=0.8]
			
        		\draw[thick] (0.6,0.6) circle (0.2);
        		\draw[fill, thick] (-0.6,0.6) circle (0.2);
        		\draw[fill, thick] (0.6,-0.6) circle (0.2);
        		\draw[ thick] (-0.6,-0.6) circle (0.2);
        		
        		\draw[blue,very thick, intRarrow] (0.4,0.6) to (-0.4,0.6);
			\draw[very thick, intLarrow] (0.6,-0.4) to (0.6,0.4);
			\draw[very thick, intRarrow] (-0.4,-0.6) to (0.4,-0.6);
			\draw[very thick, intRarrow]  (-0.6,-0.4) to (-0.6,0.4);
			
			\draw[blue,very thick, extRarrow]  ($(135:0.2)+(-0.6,0.6)$) to ($(135:1)+(-0.6,0.6)$);
			\draw[blue,very thick, extRarrow]  ($(45:1)+(0.6,0.6)$) to ($(45:0.2)+(0.6,0.6)$);
			\draw[very thick, extRarrow] ($(-45:0.2)+(0.6,-0.6)$) to ($(-45:1)+(0.6,-0.6)$);
			\draw[very thick, extRarrow] ($(-135:1)+(-0.6,-0.6)$) to ($(-135:0.2)+(-0.6,-0.6)$);

        		\node at ($(135:0.5)+(-1,0.6)$) {$1$};
        		\node at ($(45:0.5)+(1,0.6)$) {$2$};
        		\node at ($(-45:0.5)+(1,-0.6)$) {$3$};
        		\node at ($(-135:0.5)+(-1,-0.6)$) {$4$};
        
    \end{tikzpicture}}} 
    	\begin{aligned}
        &= \delta^4(\text{P}_{\text{tot}}) \int dz \left(\frac{\ab{24}^4 }{\ab{12}\ab{23}\ab{34}} \delta(\ab{\hat{1}4}) \right) \\
    &= \frac{\ab{24}^3}{\ab{12}\ab{23}\ab{34}} \, ,
    \label{eq:4ptFermionMHV}
\end{aligned}
\end{equation}
which matches the correct tree-level amplitude. 

Before concluding, let us show how this can be used for more complicated diagrams. As an example, we will consider the top-cell of $Gr(3,6)$, which is relevant for the three-mass triangle cuts of the NMHV amplitude\cite{Dunbar:2009uk}. As seen in \cite{Arkani-Hamed:2012zlh}, this corresponds to attaching a BCFW bridge on legs $1$ and $2$ to the OSD of Eq.\eqref{eq:hexbox},
\begin{equation}
\vcenter{\hbox{\begin{tikzpicture}[scale=0.8]
    \coordinate (a)  at (120:1.2);
    \coordinate (b)  at (60:1.2);
    \coordinate (c1) at (0:1.2);
    \coordinate (c2) at (-60:1.2);
    \coordinate (d1) at (-120:1.2);
    \coordinate (d2) at (180:1.2);
    \coordinate (A1) at ($(a)+(90:1.2)$);
    \coordinate (A2) at ($(b)+(90:1.2)$);
    \coordinate (C1) at ($(c1)+(-30:1.2)$);
    \coordinate (C2) at ($(c2)+(-30:1.2)$);
    \coordinate (D1) at ($(d1)+(-150:1.2)$);
    \coordinate (D2) at ($(d2)+(-150:1.2)$);

    \coordinate (x1) at ($(A1)+(135:1)$);
    \coordinate (x2) at ($(A2)+(45:1)$);
    \coordinate (x3) at ($(C1)+(15:1)$);
    \coordinate (x4) at ($(C2)+(-75:1)$);
    \coordinate (x5) at ($(D1)+(-105:1)$);
    \coordinate (x6) at ($(D2)+(165:1)$);

    \draw[very thick, intRarrow] (A1)--(A2);
    \draw[very thick, intRarrow] (b)--(A2);
    \draw[very thick, intRarrow] (b)--(c1);
    \draw[very thick, intRarrow] (C1)--(c1);
    \draw[very thick, intRarrow] (C1)--(C2);
    \draw[very thick, intRarrow] (c2)--(C2);
    \draw[very thick, intRarrow] (c2)--(d1);
    \draw[very thick, intRarrow] (D1)--(d1);
    \draw[very thick, intRarrow] (D1)--(D2);
    \draw[very thick, intRarrow] (d2)--(D2);
    \draw[very thick, intRarrow] (d2)--(a);
    \draw[very thick, intRarrow] (A1)--(a);
    \draw[very thick, intRarrow] (a)--(b);
    \draw[very thick, intRarrow] (c1)--(c2);
    \draw[very thick, intRarrow] (d1)--(d2);

    \draw[very thick, extLarrow] (A1)--(x1);
    \draw[very thick, extRarrow] (A2)--(x2);
    \draw[very thick, extLarrow] (C1)--(x3);
    \draw[very thick, extRarrow] (C2)--(x4);
    \draw[very thick, extLarrow] (D1)--(x5);
    \draw[very thick, extRarrow] (D2)--(x6);

    \foreach \v in {a,c1,d1,A2,C2,D2} \draw[fill, thick] (\v) circle (0.2);
    \foreach \v in {b,c2,d2,A1,C1,D1} \draw[fill=white, thick] (\v) circle (0.2);

    \node at ($(x1)+(135:0.35)$) {$1$};
    \node at ($(x2)+(45:0.35)$) {$2$};
    \node at ($(x3)+(15:0.35)$) {$3$};
    \node at ($(x4)+(-75:0.35)$) {$4$};
    \node at ($(x5)+(-105:0.35)$) {$5$};
    \node at ($(x6)+(165:0.35)$) {$6$};

    \node at ($(A1)!0.5!(A2)+(90:0.75)$) {$f_1$};
    \node at (30:1.9) {$f_2$};
    \node at ($(C1)!0.5!(C2)+(-30:0.75)$) {$f_3$};
    \node at (-90:1.9) {$f_4$};
    \node at ($(D1)!0.5!(D2)+(-150:0.75)$) {$f_5$};
    \node at (150:1.9) {$f_6$};
    \node at (0,0) {$f_7$};
    \node at ($(c1)!0.5!(C2)$) {$f_8$};
    \node at ($(d1)!0.5!(D2)$) {$f_9$};
    \node at ($(a)!0.5!(A2)$) {$f_0$};
  \end{tikzpicture}}} \, , \label{eq:3mtriangle}
\end{equation}
Using the operation above, the solution is then obtained from \eqref{eq:hexboxfaces} by the BCFW shift
\begin{equation}
	\tilde\lambda_{\hat 1} = \tilde\lambda_1 + z \,\tilde\lambda_2 \, , \qquad \lambda_{\hat 2} = \lambda_2 -z\,\lambda_1 \, ,
\end{equation}
namely
\begin{equation}
	f_i(z) = f_i\big|_{1\to\hat 1,\,2\to\hat 2} \quad (i=2,\dots,9) \, , \qquad
	f_1 = \frac{1}{z} \, , \qquad
	f_0 = \frac{z \, s_{\hat 1 56}}{\langle \hat 2|5{+}6|\hat 1]} \, , \label{eq:3mfaces}
\end{equation}
where $f_0$ is the new face variable. For this diagram, it is easy to see that 
\begin{equation}
	\mathcal{J} = 1 + f_7 = -\frac{\langle 3|\hat 1{+}5|6]\,\langle \hat 2|5{+}6|\hat 1]}{s_{\hat 1 56}\,\ab{\hat 2 3}\Sb{6 \hat 1}} \, ,
\end{equation} 
and the diagram above evaluates to 
\begin{equation}
	\Omega = \frac{\dd z}{z}\,\frac{s_{\hat 1 56}^3\,\ab{\hat 2 3}^3\Sb{6\hat 1}^3}{\ab{34}\Sb{56}\,\langle \hat 2|5{+}6|\hat 1]^4\,\langle 4|5{+}6|\hat 1]\,\langle \hat 2|\hat 1{+}6|5]} \, . \label{eq:3mform}
\end{equation}
For $z=0$, the residue corresponds to removing the bridge and gives back Eq.\eqref{eq:hexbox}. The new feature is the fourth-order pole given by the vanishing of $\mathcal{J}$. Unlike for MHV, this is now a quadratic condition in $z$,
\begin{equation}
	\langle \hat 2|5{+}6|\hat 1] = \langle 2|5{+}6|1] + z \left(\langle 2|5{+}6|2]-\langle 1|5{+}6|1]\right) - z^2\,\langle 1|5{+}6|2] \, ,
\end{equation}
with discriminant
\begin{equation} 
	\Delta = s_{12}^2+s_{34}^2+s_{56}^2-2s_{12}s_{34}-2s_{34}s_{56}-2s_{12}s_{56} \, ,
\end{equation}
which, in turn, corresponds to the Gram determinant of the three-mass triangle. The two poles sit at $z_\pm = \big(\langle 2|5{+}6|2]-\langle 1|5{+}6|1] \pm\sqrt{\Delta}\,\big)/\big(2\langle 1|5{+}6|2]\big)$ and their residues are \textbf{algebraic} functions of the external kinematics. These are precisely the three-mass triangle cuts.

\paragraph{Inverse Soft factors} The second operation we want to use is the inverse soft-factor, which attaches a three-point vertex to an external leg as
\begin{equation}
  \begin{tikzpicture}[scale=0.8]
    \coordinate (W) at (1.2,0);
    \coordinate (Wn) at ($(W)+(60:1)$);
    \coordinate (Wm) at ($(W)+(-60:1)$);
    \draw[very thick] (0,0)--(W);
    \draw[very thick] (W)--(Wn);
    \draw[very thick] (W)--(Wm);
    \draw[very thick, fill=white] (-1,0) ellipse (1 and 0.7);
    \draw[fill=white, thick] (W) circle (0.2);
    \node at (-1,0) {$\mathcal F$};
    \node at (0.55,0.3) {$\bar n$};
    \node at ($(Wn)+(60:0.3)$) {$n$};
    \node at ($(Wm)+(-60:0.3)$) {$n+1$};
    \node at ($(W)!0.5!(Wm)+(30:0.38)$) {$\alpha$};
  \end{tikzpicture}
\end{equation}
We used the $GL(1)_v$ of the new vertex to set the edge variable of leg $n$ to one, so that the only new variable is the one of leg $n+1$, which we call $\alpha$. Since no new cycles are created, the form of the full diagram is simply
\begin{equation}
  \Omega=\frac{\dd\alpha}{\alpha^{\Delta_{n+1}}}\;\Omega_{\mathcal F}\;\delta[C,\Lambda]\,.
\end{equation}
Let us first take $n+1$ to be outgoing. Every path that ends on $n+1$ is a path that ends on $n$ times $\alpha$, so the $n$-th column of $C_{\mathcal F}$ is replaced by 
\begin{equation}
  c_n=c_{\bar n}\,,\qquad c_{n+1}=\alpha\,c_{\bar n}\,.
\end{equation}
The on-shell conditions then read
\begin{equation}
  \tl_{\bar n}=\tl_n+\alpha\,\tl_{n+1}\,,\qquad \lambda_{n+1}=\alpha\,\lambda_n\,.
  \label{eq:isf-kin}
\end{equation}
The second condition fixes $\alpha$ and leaves a collinear constraint on the external legs,
\begin{equation}
  \alpha= \frac{\ab{r\,n{+}1}}{\ab{r\,n}}\,,\qquad \int\dd\alpha\;\delta^2\big(\lambda_{n+1}-\alpha\,\lambda_n\big)=\delta\big(\ab{n\,n{+}1}\big)\,,
\end{equation}
for any reference spinor $\lambda_r$. The inverse soft factor is therefore
\begin{equation}
  \mathcal F_{\rm ins}=\alpha^{-\Delta_{n+1}}\;\bar{\mathcal F}\;\delta\big(\ab{n\,n{+}1}\big)\,,
  \label{eq:isf-out}
\end{equation}
where $\bar{\mathcal F}$ is $\mathcal F$ evaluated on \eqref{eq:isf-kin}: a factor of $1/\alpha$ if $n+1$ is a gluon, and no factor at all if it is a quark.
If instead $n+1$ is incoming, the story is the same as for the helicity-changing bridge. Now $\alpha$ multiplies the whole row of the source $n+1$, so that it enters the on-shell conditions through its inverse,
\begin{equation}
  \tl_{\bar n}=\tl_n+\frac{1}{\alpha}\,\tl_{n+1}\,,\qquad \lambda_{n+1}=\frac{1}{\alpha}\,\lambda_n\,,\qquad \alpha=\frac{\ab{r\,n}}{\ab{r\,n{+}1}}\,,
  \label{eq:isf-kin-in}
\end{equation}
and rescaling this row gives $\det g=\alpha$, hence a factor of $\alpha^{-4}$ from $\delta[C,\Lambda]$. The integral over $\alpha$ now comes with a Jacobian,
\begin{equation}
  \int\dd\alpha\;\delta^2\Big(\lambda_{n+1}-\frac{1}{\alpha}\,\lambda_n\Big)=\alpha^2\,\delta\big(\ab{n\,n{+}1}\big)\,,
\end{equation}
and altogether we find
\begin{equation}
  \mathcal F_{\rm ins}=\left(\frac{1}{\alpha}\right)^{2+\Delta_{n+1}}\;\bar{\mathcal F}\;\delta\big(\ab{n\,n{+}1}\big)\,,
  \label{eq:isf-in}
\end{equation}
which is $1/\alpha^3$ for a gluon and $1/\alpha^2$ for a quark. In both cases the factor depends only on leg $n+1$. Diagrammatically, the inverse soft factors involving quarks are
\begin{equation}
	\begin{aligned}
		\vcenter{\hbox{\begin{tikzpicture}[scale=0.8,decoration={,markings,mark=at position 0.7 with {\arrow{latex}}}]
    		\coordinate (shiftv) at (1,0);
 
        		\coordinate (p1) at ($({cos(0)},{sin(0)})$);
       		\coordinate (p2) at ($({cos(120)},{sin(120)})$);
        		\coordinate (p3) at ($({cos(-120)},{sin(-120)})$);
        		\coordinate (p1a) at ($0.2*({cos(0)},{sin(0)})$);
        		\coordinate (p2a) at ($0.2*({cos(120)},{sin(120)})$);
        		\coordinate (p3a) at ($0.2*({cos(-120)},{sin(-120)})$);

        		\draw[ thick] (shiftv) circle (0.2);
        		
        		\draw[blue,very thick]  ($(0,0)$) to ($(-0.2,0)+(shiftv)$) ;
        		\draw[blue,very thick]   ($(60:0.2)+(shiftv)$) to ($(60:1)+(shiftv)$);
        		\draw[very thick,postaction={decorate}] ($(-60:0.2)+(shiftv)$) to ($(-60:1)+(shiftv)$);

        		\node (p3t) at ($(60:0.5)+(shiftv)+(0.3,0)$){$n$};
        		\node (p4t) at ($(-60:0.6)+(shiftv)+(0.75,0)$){$n+1$};
        		\node (p4t) at ($(0.5,0.3)$){$\bar{n}$};		
        		\draw[very thick] (-1,0) ellipse (1 and 0.7);
		\node at (-1,0) {\textbf{$\mathcal{F}$}};


    \end{tikzpicture}}} &= \frac{\ab{rn}}{\ab{rn+1}}\bar{\mathcal{F}}\delta(\ab{n,n+1}) \, ,\\
    \vcenter{\hbox{\begin{tikzpicture}[scale=0.8,decoration={,markings,mark=at position 0.7 with {\arrow{latex}}}]
    		\coordinate (shiftv) at (1,0);
 
        		\coordinate (p1) at ($({cos(0)},{sin(0)})$);
       		\coordinate (p2) at ($({cos(120)},{sin(120)})$);
        		\coordinate (p3) at ($({cos(-120)},{sin(-120)})$);
        		\coordinate (p1a) at ($0.2*({cos(0)},{sin(0)})$);
        		\coordinate (p2a) at ($0.2*({cos(120)},{sin(120)})$);
        		\coordinate (p3a) at ($0.2*({cos(-120)},{sin(-120)})$);

        		\draw[ thick] (shiftv) circle (0.2);
        		
        		\draw[blue,very thick,postaction={decorate}]  ($(0,0)$) to ($(-0.2,0)+(shiftv)$) ;
        		\draw[very thick,postaction={decorate}]   ($(60:0.2)+(shiftv)$) to ($(60:1)+(shiftv)$);
        		\draw[blue,very thick,postaction={decorate}] ($(-60:0.2)+(shiftv)$) to($(-60:1)+(shiftv)$) ;

        		\node (p3t) at ($(60:0.5)+(shiftv)+(0.3,0)$){$n$};
        		\node (p4t) at ($(-60:0.6)+(shiftv)+(0.75,0)$){$n+1$};
        		\node (p4t) at ($(0.5,0.3)$){$\bar{n}$};		
        		\draw[very thick] (-1,0) ellipse (1 and 0.7);
		\node at (-1,0) {\textbf{$\mathcal{F}$}};


    \end{tikzpicture}}} &= 
    \vcenter{\hbox{\begin{tikzpicture}[scale=0.8,decoration={,markings,mark=at position 0.7 with {\arrow{latex}}}]
    		\coordinate (shiftv) at (1,0);
 
        		\coordinate (p1) at ($({cos(0)},{sin(0)})$);
       		\coordinate (p2) at ($({cos(120)},{sin(120)})$);
        		\coordinate (p3) at ($({cos(-120)},{sin(-120)})$);
        		\coordinate (p1a) at ($0.2*({cos(0)},{sin(0)})$);
        		\coordinate (p2a) at ($0.2*({cos(120)},{sin(120)})$);
        		\coordinate (p3a) at ($0.2*({cos(-120)},{sin(-120)})$);

        		\draw[ thick] (shiftv) circle (0.2);
        		
        		\draw[very thick,postaction={decorate}]  ($(-0.2,0)+(shiftv)$) to($(0,0)$) ;
        		\draw[blue,very thick,postaction={decorate}]  ($(60:1)+(shiftv)$) to ($(60:0.2)+(shiftv)$);
        		\draw[blue,very thick,postaction={decorate}] ($(-60:0.2)+(shiftv)$) to ($(-60:1)+(shiftv)$) ;

        		\node (p3t) at ($(60:0.5)+(shiftv)+(0.3,0)$){$n$};
        		\node (p4t) at ($(-60:0.6)+(shiftv)+(0.75,0)$){$n+1$};
        		\node (p4t) at ($(0.5,0.3)$){$\bar{n}$};		
        		\draw[very thick] (-1,0) ellipse (1 and 0.7);
		\node at (-1,0) {\textbf{$\mathcal{F}$}};


    \end{tikzpicture}}} = \bar{\mathcal{F}}\delta(\ab{n,n+1}) \, ,\\
    \vcenter{\hbox{\begin{tikzpicture}[scale=0.8,decoration={,markings,mark=at position 0.7 with {\arrow{latex}}}]
    		\coordinate (shiftv) at (1,0);
 
        		\coordinate (p1) at ($({cos(0)},{sin(0)})$);
       		\coordinate (p2) at ($({cos(120)},{sin(120)})$);
        		\coordinate (p3) at ($({cos(-120)},{sin(-120)})$);
        		\coordinate (p1a) at ($0.2*({cos(0)},{sin(0)})$);
        		\coordinate (p2a) at ($0.2*({cos(120)},{sin(120)})$);
        		\coordinate (p3a) at ($0.2*({cos(-120)},{sin(-120)})$);

        		\draw[ thick] (shiftv) circle (0.2);
        		
        		\draw[blue,very thick,postaction={decorate}]  ($(-0.2,0)+(shiftv)$) to($(0,0)$) ;
        		\draw[very thick,postaction={decorate}] ($(60:0.2)+(shiftv)$) to ($(60:1)+(shiftv)$);
        		\draw[blue,very thick,postaction={decorate}] ($(-60:1)+(shiftv)$) to($(-60:0.2)+(shiftv)$) ;

        		\node (p3t) at ($(60:0.5)+(shiftv)+(0.3,0)$){$n$};
        		\node (p4t) at ($(-60:0.6)+(shiftv)+(0.75,0)$){$n+1$};
        		\node (p4t) at ($(0.5,0.3)$){$\bar{n}$};		
        		\draw[very thick] (-1,0) ellipse (1 and 0.7);
		\node at (-1,0) {\textbf{$\mathcal{F}$}};


    \end{tikzpicture}}} &= 
    \vcenter{\hbox{\begin{tikzpicture}[scale=0.8,decoration={,markings,mark=at position 0.7 with {\arrow{latex}}}]
    		\coordinate (shiftv) at (1,0);
 
        		\coordinate (p1) at ($({cos(0)},{sin(0)})$);
       		\coordinate (p2) at ($({cos(120)},{sin(120)})$);
        		\coordinate (p3) at ($({cos(-120)},{sin(-120)})$);
        		\coordinate (p1a) at ($0.2*({cos(0)},{sin(0)})$);
        		\coordinate (p2a) at ($0.2*({cos(120)},{sin(120)})$);
        		\coordinate (p3a) at ($0.2*({cos(-120)},{sin(-120)})$);

        		\draw[ thick] (shiftv) circle (0.2);
        		
        		\draw[very thick,postaction={decorate}]  ($(-0.2,0)+(shiftv)$) to($(0,0)$) ;
        		\draw[blue,very thick,postaction={decorate}] ($(60:0.2)+(shiftv)$) to ($(60:1)+(shiftv)$);
        		\draw[blue,very thick,postaction={decorate}] ($(-60:1)+(shiftv)$) to($(-60:0.2)+(shiftv)$) ;

        		\node (p3t) at ($(60:0.5)+(shiftv)+(0.3,0)$){$n$};
        		\node (p4t) at ($(-60:0.6)+(shiftv)+(0.75,0)$){$n+1$};
        		\node (p4t) at ($(0.5,0.3)$){$\bar{n}$};		
        		\draw[very thick] (-1,0) ellipse (1 and 0.7);
		\node at (-1,0) {\textbf{$\mathcal{F}$}};


    \end{tikzpicture}}} = \left(\frac{\ab{r,n+1}}{\ab{r,n}}\right)^2\bar{\mathcal{F}}\delta(\ab{n,n+1}) \, ,\\
	\end{aligned}
\end{equation}
where we have omitted the external legs of $\mathcal{F}$ for the sake of clarity. Attaching a black vertex instead gives the parity conjugate of these results, with the collinear constraint $\delta([n\,n{+}1])$.

Equipped with these tools, building on-shell diagrams amounts to successive applications of inverse soft-factors and BCFW bridges in such a way as to match certain LS topologies. This will prove to be especially useful in studying the all-loop structure of QCD leading singularities later in section \ref{sec:allloop}.

\subsection{(Lack of) Equivalence moves}

Not all on-shell diagrams correspond to different forms. Some are related by equivalence moves. On-shell diagrams can enjoy two kinds of equivalence moves -  merge-unmerge and the square move. In pure YM, the merge-unmerge move is 
\begin{equation}
  \vcenter{\hbox{\begin{tikzpicture}[scale=0.8]
    \coordinate (p1) at (-0.6,0);
    \coordinate (p2) at ( 0.6,0);
    \draw[very thick] (p1)--(p2);
    \draw[very thick] (p1)--($(p1)+(135:1)$);
    \draw[very thick] (p1)--($(p1)+(-135:1)$);
    \draw[very thick] (p2)--($(p2)+(45:1)$);
    \draw[very thick] (p2)--($(p2)+(-45:1)$);
    \draw[fill, thick] (p1) circle (0.2);
    \draw[fill, thick] (p2) circle (0.2);
  \end{tikzpicture}}}
  \;=\;
  \vcenter{\hbox{\begin{tikzpicture}[scale=0.8]
    \coordinate (p1) at (0,0);
    \draw[very thick] (p1)--($(p1)+(135:1)$);
    \draw[very thick] (p1)--($(p1)+(-135:1)$);
    \draw[very thick] (p1)--($(p1)+(45:1)$);
    \draw[very thick] (p1)--($(p1)+(-45:1)$);
    \draw[fill, thick] (p1) circle (0.2);
  \end{tikzpicture}}}
  \;=\;
  \vcenter{\hbox{\begin{tikzpicture}[scale=0.8]
    \coordinate (p1) at (0, 0.6);
    \coordinate (p2) at (0,-0.6);
    \draw[very thick] (p1)--(p2);
    \draw[very thick] (p1)--($(p1)+(135:1)$);
    \draw[very thick] (p1)--($(p1)+(45:1)$);
    \draw[very thick] (p2)--($(p2)+(-135:1)$);
    \draw[very thick] (p2)--($(p2)+(-45:1)$);
    \draw[fill, thick] (p1) circle (0.2);
    \draw[fill, thick] (p2) circle (0.2);
  \end{tikzpicture}}}
\end{equation}
This will obviously hold true for any diagram with fermions since this is a purely kinematic statement, 
\begin{equation}
  \vcenter{\hbox{\begin{tikzpicture}[scale=0.8]
    \coordinate (p1) at (-0.6,0);
    \coordinate (p2) at ( 0.6,0);
    \draw[very thick, blue, intRarrow] (p1)--(p2);
    \draw[very thick, extLarrow] (p1)--($(p1)+(135:1)$);
    \draw[very thick, blue, extLarrow] (p1)--($(p1)+(-135:1)$);
    \draw[very thick, extLarrow] (p2)--($(p2)+(45:1)$);
    \draw[very thick, blue, extRarrow] (p2)--($(p2)+(-45:1)$);
    \draw[fill, thick] (p1) circle (0.2);
    \draw[fill, thick] (p2) circle (0.2);
  \end{tikzpicture}}}
  \;=\;
  \vcenter{\hbox{\begin{tikzpicture}[scale=0.8]
    \coordinate (p1) at (0,0);
    \draw[very thick, extLarrow] (p1)--($(p1)+(135:1)$);
    \draw[very thick, blue, extLarrow] (p1)--($(p1)+(-135:1)$);
    \draw[very thick, extLarrow] (p1)--($(p1)+(45:1)$);
    \draw[very thick, blue, extRarrow] (p1)--($(p1)+(-45:1)$);
    \draw[fill, thick] (p1) circle (0.2);
  \end{tikzpicture}}}
  \;=\;
  \vcenter{\hbox{\begin{tikzpicture}[scale=0.8]
    \coordinate (p1) at (0, 0.6);
    \coordinate (p2) at (0,-0.6);
    \draw[very thick, intRarrow] (p1)--(p2);
    \draw[very thick, extLarrow] (p1)--($(p1)+(135:1)$);
    \draw[very thick, extLarrow] (p1)--($(p1)+(45:1)$);
    \draw[very thick, blue, extLarrow] (p2)--($(p2)+(-135:1)$);
    \draw[very thick, blue, extRarrow] (p2)--($(p2)+(-45:1)$);
    \draw[fill, thick] (p1) circle (0.2);
    \draw[fill, thick] (p2) circle (0.2);
  \end{tikzpicture}}} \, .
\end{equation}
Notice that the same move also applies to white vertices. The non-trivial move that, in general, we lose in non-supersymmetric theories is the square move. This corresponds to a coordinate change that leaves the point in the Grassmannian unchanged but that maps the dlog forms into each other, \textit{cf.} \cite{Arkani-Hamed:2012zlh}. 
Similarly, in our case, the square move only holds for the dlog parts of a form, and thus only holds for a subdiagram whose contribution to $\mathcal{J}$ is one. This can ultimately be traced to the square move of the acyclic box which is the simplest dlog form in the top-cell of $G(2,4)$,
\begin{equation}
  \vcenter{\hbox{\begin{tikzpicture}[scale=0.8]
    \coordinate (p1) at (-0.6, 0.6);
    \coordinate (p2) at ( 0.6, 0.6);
    \coordinate (p3) at ( 0.6,-0.6);
    \coordinate (p4) at (-0.6,-0.6);
    \coordinate (p1aux) at ($(p1)+(135:1)$);
    \coordinate (p2aux) at ($(p2)+(45:1)$);
    \coordinate (p3aux) at ($(p3)+(-45:1)$);
    \coordinate (p4aux) at ($(p4)+(-135:1)$);
    \draw[very thick, intRarrow] (p1)--(p2);
    \draw[very thick, intRarrow] (p2)--(p3);
    \draw[very thick, intRarrow] (p3)--(p4);
    \draw[very thick, intRarrow] (p1)--(p4);
    \draw[very thick, extLarrow] (p1)--(p1aux);
    \draw[very thick, extLarrow] (p2)--(p2aux);
    \draw[very thick, extRarrow] (p3)--(p3aux);
    \draw[very thick, extRarrow] (p4)--(p4aux);
    \draw[fill=white, thick] (p1) circle (0.2);
    \draw[fill, thick]       (p2) circle (0.2);
    \draw[fill=white, thick] (p3) circle (0.2);
    \draw[fill, thick]       (p4) circle (0.2);
  \end{tikzpicture}}}
  \;=\;
  \vcenter{\hbox{\begin{tikzpicture}[scale=0.8]
    \coordinate (p1) at (-0.6, 0.6);
    \coordinate (p2) at ( 0.6, 0.6);
    \coordinate (p3) at ( 0.6,-0.6);
    \coordinate (p4) at (-0.6,-0.6);
    \coordinate (p1aux) at ($(p1)+(135:1)$);
    \coordinate (p2aux) at ($(p2)+(45:1)$);
    \coordinate (p3aux) at ($(p3)+(-45:1)$);
    \coordinate (p4aux) at ($(p4)+(-135:1)$);
    \draw[very thick, intRarrow] (p2)--(p1);
    \draw[very thick, intRarrow] (p2)--(p3);
    \draw[very thick, intRarrow] (p4)--(p3);
    \draw[very thick, intRarrow] (p1)--(p4);
    \draw[very thick, extLarrow] (p1)--(p1aux);
    \draw[very thick, extLarrow] (p2)--(p2aux);
    \draw[very thick, extRarrow] (p3)--(p3aux);
    \draw[very thick, extRarrow] (p4)--(p4aux);
    \draw[fill, thick]       (p1) circle (0.2);
    \draw[fill=white, thick] (p2) circle (0.2);
    \draw[fill, thick]       (p3) circle (0.2);
    \draw[fill=white, thick] (p4) circle (0.2);
  \end{tikzpicture}}} \, .
\end{equation}
For diagrams with cycles, instead $\mathcal{J}\neq 1$ and different colorings yield inequivalent expressions. The same can be said for diagrams with fermions. For different colorings, our rule \eqref{eq:RuleFermionPlanar} tells us that the forms will in general be different, for example for one fermion pair we get 
\begin{equation}
  \vcenter{\hbox{\begin{tikzpicture}[scale=0.8]
    \coordinate (p1) at (-0.6, 0.6);
    \coordinate (p2) at ( 0.6, 0.6);
    \coordinate (p3) at ( 0.6,-0.6);
    \coordinate (p4) at (-0.6,-0.6);
    \coordinate (p1aux) at ($(p1)+(135:1)$);
    \coordinate (p2aux) at ($(p2)+(45:1)$);
    \coordinate (p3aux) at ($(p3)+(-45:1)$);
    \coordinate (p4aux) at ($(p4)+(-135:1)$);
    \draw[very thick, intRarrow] (p1)--(p2);
    \draw[very thick, intRarrow] (p2)--(p3);
    \draw[very thick, intRarrow] (p3)--(p4);
    \draw[very thick, blue, intRarrow] (p1)--(p4);
    \draw[very thick, blue, extLarrow] (p1)--(p1aux);
    \draw[very thick, extLarrow] (p2)--(p2aux);
    \draw[very thick, extRarrow] (p3)--(p3aux);
    \draw[very thick, blue, extRarrow] (p4)--(p4aux);
    \draw[fill=white, thick] (p1) circle (0.2);
    \draw[fill, thick]       (p2) circle (0.2);
    \draw[fill=white, thick] (p3) circle (0.2);
    \draw[fill, thick]       (p4) circle (0.2);
  \end{tikzpicture}}}
  \;\neq\;
  \vcenter{\hbox{\begin{tikzpicture}[scale=0.8]
    \coordinate (p1) at (-0.6, 0.6);
    \coordinate (p2) at ( 0.6, 0.6);
    \coordinate (p3) at ( 0.6,-0.6);
    \coordinate (p4) at (-0.6,-0.6);
    \coordinate (p1aux) at ($(p1)+(135:1)$);
    \coordinate (p2aux) at ($(p2)+(45:1)$);
    \coordinate (p3aux) at ($(p3)+(-45:1)$);
    \coordinate (p4aux) at ($(p4)+(-135:1)$);
    \draw[very thick, intRarrow] (p2)--(p1);
    \draw[very thick, intRarrow] (p2)--(p3);
    \draw[very thick, intRarrow] (p4)--(p3);
    \draw[very thick, blue, intRarrow] (p1)--(p4);
    \draw[very thick, blue, extLarrow] (p1)--(p1aux);
    \draw[very thick, extLarrow] (p2)--(p2aux);
    \draw[very thick, extRarrow] (p3)--(p3aux);
    \draw[very thick, blue, extRarrow] (p4)--(p4aux);
    \draw[fill, thick]       (p1) circle (0.2);
    \draw[fill=white, thick] (p2) circle (0.2);
    \draw[fill, thick]       (p3) circle (0.2);
    \draw[fill=white, thick] (p4) circle (0.2);
  \end{tikzpicture}}}\, .
\end{equation}
This crucial difference plays a major role in the complexity of higher-loop leading singularities as there exists no trivial relation to lower loop ones  via equivalence moves as was the case in $\mathcal{N}=4$ sYM. Nevertheless, the remainining equivalence moves still help reduce the complexity of diagrams. For example, we can reduce the following two-loop diagram into a much simpler factorized form,
\begin{equation}
  \vcenter{\hbox{\begin{tikzpicture}[scale=0.8]
    \coordinate (p1) at (-1.2, 0.6);
    \coordinate (p2) at ( 0.0, 0.6);
    \coordinate (p3) at ( 1.2, 0.6);
    \coordinate (p4) at (-1.2,-0.6);
    \coordinate (p5) at ( 0.0,-0.6);
    \coordinate (p6) at ( 1.2,-0.6);
    \coordinate (p1aux) at ($(p1)+(135:1)$);
    \coordinate (p3aux) at ($(p3)+(45:1)$);
    \coordinate (p6aux) at ($(p6)+(-45:1)$);
    \coordinate (p4aux) at ($(p4)+(-135:1)$);
    \draw[very thick, intLarrow] (p1) to (p2);
    \draw[very thick, intRarrow] (p2) to (p3);
    \draw[very thick, intRarrow] (p4) to (p5);
    \draw[very thick, intLarrow] (p5) to (p6);
    \draw[very thick, intRarrow] (p1) to (p4);
    \draw[very thick, intLarrow] (p2) to (p5);
    \draw[very thick, intLarrow] (p3) to (p6);
    \draw[very thick, extLarrow] (p1) to (p1aux);
    \draw[very thick, extRarrow] (p3) to (p3aux);
    \draw[very thick, extLarrow] (p6) to (p6aux);
    \draw[very thick, extRarrow] (p4) to (p4aux);
    \draw[fill, thick] (p1) circle (0.2);
    \draw[fill=white, thick] (p2) circle (0.2);
    \draw[fill, thick] (p3) circle (0.2);
    \draw[fill=white, thick] (p4) circle (0.2);
    \draw[fill, thick] (p5) circle (0.2);
    \draw[fill=white, thick] (p6) circle (0.2);
    \node at ($(p1aux)+(135:0.3)$) {$1$};
    \node at ($(p3aux)+(45:0.3)$) {$2$};
    \node at ($(p6aux)+(-45:0.3)$) {$3$};
    \node at ($(p4aux)+(-135:0.3)$) {$4$};
  \end{tikzpicture}}}
  \;=\;
  \vcenter{\hbox{\begin{tikzpicture}[scale=0.8]
    \coordinate (p1) at (-1.2, 0.6);
    \coordinate (p2) at ( 0.0, 0.6);
    \coordinate (p3) at ( 1.2, 0.6);
    \coordinate (p4) at (-1.2,-0.6);
    \coordinate (p5) at ( 0.0,-0.6);
    \coordinate (p6) at ( 1.2,-0.6);
    \coordinate (p1aux) at ($(p1)+(135:1)$);
    \coordinate (p3aux) at ($(p3)+(45:1)$);
    \coordinate (p6aux) at ($(p6)+(-45:1)$);
    \coordinate (p4aux) at ($(p4)+(-135:1)$);
    \draw[very thick, intLarrow] (p1) to (p2);
    \draw[very thick, intLarrow] (p2) to (p3);
    \draw[very thick, intRarrow] (p4) to (p5);
    \draw[very thick, intRarrow] (p5) to (p6);
    \draw[very thick, intRarrow] (p1) to (p4);
    \draw[very thick, intLarrow] (p2) to (p5);
    \draw[very thick, intLarrow] (p3) to (p6);
    \draw[very thick, extLarrow] (p1) to (p1aux);
    \draw[very thick, extRarrow] (p3) to (p3aux);
    \draw[very thick, extLarrow] (p6) to (p6aux);
    \draw[very thick, extRarrow] (p4) to (p4aux);
    \draw[fill, thick] (p1) circle (0.2);
    \draw[fill, thick] (p2) circle (0.2);
    \draw[fill=white, thick] (p3) circle (0.2);
    \draw[fill=white, thick] (p4) circle (0.2);
    \draw[fill=white, thick] (p5) circle (0.2);
    \draw[fill, thick] (p6) circle (0.2);
    \node at ($(p1aux)+(135:0.3)$) {$1$};
    \node at ($(p3aux)+(45:0.3)$) {$2$};
    \node at ($(p6aux)+(-45:0.3)$) {$3$};
    \node at ($(p4aux)+(-135:0.3)$) {$4$};
  \end{tikzpicture}}}
  \;=\;
  \vcenter{\hbox{\begin{tikzpicture}[scale=0.8]
    \coordinate (p1) at (-0.6, 0.6);
    \coordinate (p2) at ( 0.6, 0.6);
    \coordinate (p3) at ( 0.6,-0.6);
    \coordinate (p4) at (-0.6,-0.6);
    \coordinate (p1aux) at ($(p1)+(135:1)$);
    \coordinate (p2aux) at ($(p2)+(45:1)$);
    \coordinate (p3aux) at ($(p3)+(-45:1)$);
    \coordinate (p4aux) at ($(p4)+(-135:1)$);
    \draw[very thick, intLarrow] (p1) to (p2);
    \draw[very thick, intLarrow] (p2) to (p3);
    \draw[very thick, intLarrow] (p3) to (p4);
    \draw[very thick, decoration={markings,mark=at position 0.5 with {\arrow[xshift=3.5pt]{latex}}},postaction={decorate}] (p1) .. controls (-1.2,0.2) and (-1.2,-0.2) .. (p4);
    \draw[very thick, decoration={markings,mark=at position 0.5 with {\arrow[xshift=3.5pt]{latex}}},postaction={decorate}] (p4) .. controls (0,-0.2) and (0,0.2) .. (p1);
    \draw[very thick, extLarrow] (p1) to (p1aux);
    \draw[very thick, extRarrow] (p2) to (p2aux);
    \draw[very thick, extLarrow] (p3) to (p3aux);
    \draw[very thick, extRarrow] (p4) to (p4aux);
    \draw[fill, thick] (p1) circle (0.2);
    \draw[fill=white, thick] (p2) circle (0.2);
    \draw[fill, thick] (p3) circle (0.2);
    \draw[fill=white, thick] (p4) circle (0.2);
    \node at (-0.6,0) {$f_0$};
    \node at ($(p1aux)+(135:0.3)$) {$1$};
    \node at ($(p2aux)+(45:0.3)$) {$2$};
    \node at ($(p3aux)+(-45:0.3)$) {$3$};
    \node at ($(p4aux)+(-135:0.3)$) {$4$};
  \end{tikzpicture}}} \, .
\end{equation}
The form for the last diagram is simply 
\begin{equation}
	\frac{\dd f_0}{f_0(1 + 1/f_0)^4} \frac{\ab{12}^3\ab{34}^3}{\ab{23}\ab{41}\ab{24}^4} \, ,
\end{equation}
and so any operation on this two-loop diagram will be equivalent to a one-loop diagram with a cycle. The fact that the remaining form associated with the loop $f_0$ does not depend on kinematics and thus is removable is called ``bubble deletion''. It is worth noting that, even though these moves are orientation-dependent, they are still very useful in classifying higher-loop leading singularities. This will be the basis of our analysis in section \ref{sec:allloop}. 

For fermions however, the obstruction is not only the presence of helicity cycles, but also the existence of more than one path they can ``run through''. These new paths introduce new poles of different orders which we will explore in more detail in section \ref{sec:polesatinf}.

\subsection{On-shell diagrams vs Unitarity cuts}

Even though on-shell diagrams compute maximal cuts of the loop integrand, it is important to distinguish and connect the language of unitarity cuts with that of on-shell diagrams. At its core, the difference between the two is fundamentally from the needed boundary data: on-shell diagrams take only the three-point amplitudes, whereas unitarity cuts need the full tree-level amplitudes. Ultimately we know the two are related from recursion relations. To see this, let us start by considering the following two-mass-easy (2me) cut,
\begin{equation}
  \begin{tikzpicture}[scale=0.8]
    \coordinate (p1) at (-0.9, 0.9);
    \coordinate (P)  at ( 0.9, 0.9);
    \coordinate (p4) at ( 0.9,-0.9);
    \coordinate (Q)  at (-0.9,-0.9);
    \coordinate (p1aux) at ($(p1)+(135:1)$);
    \coordinate (p2aux) at ($(P)+(75:1.1)$);
    \coordinate (p3aux) at ($(P)+(15:1.1)$);
    \coordinate (p4aux) at ($(p4)+(-45:1)$);
    \coordinate (p5aux) at ($(Q)+(-105:1.1)$);
    \coordinate (p6aux) at ($(Q)+(-165:1.1)$);
    \draw[very thick] (p1)--(P);
    \draw[very thick] (P)--(p4);
    \draw[very thick] (p4)--(Q);
    \draw[very thick] (Q)--(p1);
    \draw[thick, dash pattern=on 2.5pt off 2pt] (0,0.45)--(0,1.35);
    \draw[thick, dash pattern=on 2.5pt off 2pt] (0.45,0)--(1.35,0);
    \draw[thick, dash pattern=on 2.5pt off 2pt] (0,-0.45)--(0,-1.35);
    \draw[thick, dash pattern=on 2.5pt off 2pt] (-0.45,0)--(-1.35,0);
    \draw[very thick] (p1)--(p1aux);
    \draw[very thick] (P)--(p2aux);
    \draw[very thick] (P)--(p3aux);
    \draw[very thick] (p4)--(p4aux);
    \draw[very thick] (Q)--(p5aux);
    \draw[very thick] (Q)--(p6aux);
    \draw[fill=white, thick] (p1) circle (0.2);
    \draw[fill=white, thick] (p4) circle (0.2);
    \draw[fill=gray!35, thick] (P) circle (0.3);
    \draw[fill=gray!35, thick] (Q) circle (0.3);
    \node at ($(p1aux)+(135:0.4)$) {$1^+$};
    \node at ($(p2aux)+(75:0.4)$) {$2^-$};
    \node at ($(p3aux)+(15:0.4)$) {$3^-$};
    \node at ($(p4aux)+(-45:0.4)$) {$4^+$};
    \node at ($(p5aux)+(-105:0.4)$) {$5^+$};
    \node at ($(p6aux)+(-165:0.4)$) {$6^+$};
  \end{tikzpicture}
\end{equation}
where the gray corners correspond to tree-level four-gluon amplitudes. As highlighted in the beginning of section \ref{sec:QCDOSD-Grassman}, we know that the box with an acyclic internal helicity orientation is equal to the tree-level amplitude, so we can ``blow-up'' the four point amplitudes in the corner in order to turn the unitarity cut into a full-fledged on-shell diagram! For the 2me cut above, the blown-up on-shell diagram is
\begin{equation}
  \begin{tikzpicture}[scale=0.8]
    \coordinate (h1) at (90:1.2);
    \coordinate (h2) at (30:1.2);
    \coordinate (h3) at (-30:1.2);
    \coordinate (h4) at (-90:1.2);
    \coordinate (h5) at (-150:1.2);
    \coordinate (h6) at (150:1.2);
    \coordinate (R1) at ($(h2)+(1.2,0)$);
    \coordinate (R2) at ($(h3)+(1.2,0)$);
    \coordinate (L1) at ($(h6)+(-1.2,0)$);
    \coordinate (L2) at ($(h5)+(-1.2,0)$);
    \coordinate (p1aux) at ($(L1)+(135:1)$);
    \coordinate (p2aux) at ($(h1)+(90:1)$);
    \coordinate (p3aux) at ($(R1)+(45:1)$);
    \coordinate (p4aux) at ($(R2)+(-45:1)$);
    \coordinate (p5aux) at ($(h4)+(-90:1)$);
    \coordinate (p6aux) at ($(L2)+(-135:1)$);
    \fill[gray!35] (L1)--(h6)--(h5)--(L2)--cycle;
    \fill[gray!35] (h2)--(R1)--(R2)--(h3)--cycle;
    \draw[very thick, intRarrow] (h2)--(h1);
    \draw[very thick, intRarrow] (h2)--(h3);
    \draw[very thick, intRarrow] (h3)--(h4);
    \draw[very thick, intRarrow] (h4)--(h5);
    \draw[very thick, intRarrow] (h6)--(h5);
    \draw[very thick, intRarrow] (h1)--(h6);
    \draw[very thick, intRarrow] (R1)--(h2);
    \draw[very thick, intRarrow] (R2)--(R1);
    \draw[very thick, intRarrow] (R2)--(h3);
    \draw[very thick, intRarrow] (h6)--(L1);
    \draw[very thick, intRarrow] (L2)--(L1);
    \draw[very thick, intRarrow] (h5)--(L2);
    \draw[very thick,extRarrow] (L1)--(p1aux);
    \draw[very thick,extRarrow] (h1)--(p2aux);
    \draw[very thick,extLarrow] (R1)--(p3aux);
    \draw[very thick,extLarrow] (R2)--(p4aux);
    \draw[very thick,extRarrow] (h4)--(p5aux);
    \draw[very thick,extRarrow] (L2)--(p6aux);
    \draw[fill=white, thick] (h1) circle (0.2);
    \draw[fill=white, thick] (h2) circle (0.2);
    \draw[fill, thick] (h3) circle (0.2);
    \draw[fill=white, thick] (h4) circle (0.2);
    \draw[fill, thick] (h5) circle (0.2);
    \draw[fill=white, thick] (h6) circle (0.2);
    \draw[fill, thick] (R1) circle (0.2);
    \draw[fill=white, thick] (R2) circle (0.2);
    \draw[fill, thick] (L1) circle (0.2);
    \draw[fill=white, thick] (L2) circle (0.2);
    \node at (0,0) {$f_0$};
    \node at ($(p1aux)+(135:0.35)$) {$6$};
    \node at ($(p2aux)+(90:0.35)$) {$1$};
    \node at ($(p3aux)+(45:0.35)$) {$2$};
    \node at ($(p4aux)+(-45:0.35)$) {$3$};
    \node at ($(p5aux)+(-90:0.35)$) {$4$};
    \node at ($(p6aux)+(-135:0.35)$) {$5$};
  \end{tikzpicture}
\end{equation}
where we labeled the gray faces corresponding to the blobs we blew up. Moreover, notice that, in accordance with our analysis in \cite{Carrolo:2026qpu} and our discussion above, this cut is exactly the tree-level amplitude as it contains no helicity cycles. For an example with helicity cycles, consider
\begin{equation}
  \vcenter{\hbox{\begin{tikzpicture}[scale=0.8]
    \coordinate (p1) at (-0.9, 0.9);
    \coordinate (P)  at ( 0.9, 0.9);
    \coordinate (p4) at ( 0.9,-0.9);
    \coordinate (Q)  at (-0.9,-0.9);
    \coordinate (p1aux) at ($(p1)+(135:1)$);
    \coordinate (p2aux) at ($(P)+(75:1.1)$);
    \coordinate (p3aux) at ($(P)+(15:1.1)$);
    \coordinate (p4aux) at ($(p4)+(-45:1)$);
    \coordinate (p5aux) at ($(Q)+(-105:1.1)$);
    \coordinate (p6aux) at ($(Q)+(-165:1.1)$);
    \draw[very thick] (p1)--(P);
    \draw[very thick] (P)--(p4);
    \draw[very thick] (p4)--(Q);
    \draw[very thick] (Q)--(p1);
    \draw[thick, dash pattern=on 2.5pt off 2pt] (0,0.45)--(0,1.35);
    \draw[thick, dash pattern=on 2.5pt off 2pt] (0.45,0)--(1.35,0);
    \draw[thick, dash pattern=on 2.5pt off 2pt] (0,-0.45)--(0,-1.35);
    \draw[thick, dash pattern=on 2.5pt off 2pt] (-0.45,0)--(-1.35,0);
    \draw[very thick] (p1)--(p1aux);
    \draw[very thick] (P)--(p2aux);
    \draw[very thick] (P)--(p3aux);
    \draw[very thick] (p4)--(p4aux);
    \draw[very thick] (Q)--(p5aux);
    \draw[very thick] (Q)--(p6aux);
    \draw[fill=white, thick] (p1) circle (0.2);
    \draw[fill=white, thick] (p4) circle (0.2);
    \draw[fill=gray!35, thick] (P) circle (0.3);
    \draw[fill=gray!35, thick] (Q) circle (0.3);
    \node at ($(p1aux)+(135:0.4)$) {$1^+$};
    \node at ($(p2aux)+(75:0.4)$) {$2^-$};
    \node at ($(p3aux)+(15:0.4)$) {$3^+$};
    \node at ($(p4aux)+(-45:0.4)$) {$4^+$};
    \node at ($(p5aux)+(-105:0.4)$) {$5^-$};
    \node at ($(p6aux)+(-165:0.4)$) {$6^+$};
  \end{tikzpicture}}} \rightarrow \vcenter{\hbox{
  \begin{tikzpicture}[scale=0.8]
    \coordinate (h1) at (90:1.2);
    \coordinate (h2) at (30:1.2);
    \coordinate (h3) at (-30:1.2);
    \coordinate (h4) at (-90:1.2);
    \coordinate (h5) at (-150:1.2);
    \coordinate (h6) at (150:1.2);
    \coordinate (R1) at ($(h2)+(1.2,0)$);
    \coordinate (R2) at ($(h3)+(1.2,0)$);
    \coordinate (L1) at ($(h6)+(-1.2,0)$);
    \coordinate (L2) at ($(h5)+(-1.2,0)$);
    \coordinate (p1aux) at ($(L1)+(135:1)$);
    \coordinate (p2aux) at ($(h1)+(90:1)$);
    \coordinate (p3aux) at ($(R1)+(45:1)$);
    \coordinate (p4aux) at ($(R2)+(-45:1)$);
    \coordinate (p5aux) at ($(h4)+(-90:1)$);
    \coordinate (p6aux) at ($(L2)+(-135:1)$);
    \fill[gray!35] (L1)--(h6)--(h5)--(L2)--cycle;
    \fill[gray!35] (h2)--(R1)--(R2)--(h3)--cycle;
    \draw[very thick, intRarrow] (h1)--(h2);
    \draw[very thick, intRarrow] (h2)--(h3);
    \draw[very thick, intRarrow] (h3)--(h4);
    \draw[very thick, intRarrow] (h4)--(h5);
    \draw[very thick, intRarrow] (h5)--(h6);
    \draw[very thick, intRarrow] (h6)--(h1);
    \draw[very thick, intRarrow] (R1)--(h2);
    \draw[very thick, intRarrow] (R1)--(R2);
    \draw[very thick, intRarrow] (h3)--(R2);
    \draw[very thick, intRarrow] (h6)--(L1);
    \draw[very thick, intRarrow] (L2)--(L1);
    \draw[very thick, intRarrow] (L2)--(h5);
    \draw[very thick,extRarrow] (L1)--(p1aux);
    \draw[very thick,extRarrow] (h1)--(p2aux);
    \draw[very thick,extLarrow] (R1)--(p3aux);
    \draw[very thick,extRarrow] (R2)--(p4aux);
    \draw[very thick,extRarrow] (h4)--(p5aux);
    \draw[very thick,extLarrow] (L2)--(p6aux);
    \draw[fill=white, thick] (h1) circle (0.2);
    \draw[fill, thick] (h2) circle (0.2);
    \draw[fill=white, thick] (h3) circle (0.2);
    \draw[fill=white, thick] (h4) circle (0.2);
    \draw[fill, thick] (h5) circle (0.2);
    \draw[fill=white, thick] (h6) circle (0.2);
    \draw[fill=white, thick] (R1) circle (0.2);
    \draw[fill, thick] (R2) circle (0.2);
    \draw[fill, thick] (L1) circle (0.2);
    \draw[fill=white, thick] (L2) circle (0.2);
    \node at (0,0) {$f_0$};
    \node at ($(L1)!0.5!(h5)$) {$f_1$};
    \node at ($(R1)!0.5!(h3)$) {$f_2$};
    \node at ($(p1aux)!0.5!(p2aux)$) {$f_3$};
    \node at ($(p2aux)!0.5!(p3aux)$) {$f_4$};
    \node at ($(p3aux)!0.5!(p4aux)$) {$f_5$};
    \node at ($(p4aux)!0.5!(p5aux)$) {$f_6$};
    \node at ($(p5aux)!0.5!(p6aux)$) {$f_7$};
    \node at ($(p6aux)!0.5!(p1aux)$) {$f_8$};
    \node at ($(p1aux)+(135:0.35)$) {$6$};
    \node at ($(p2aux)+(90:0.35)$) {$1$};
    \node at ($(p3aux)+(45:0.4)$) {$2^-$};
    \node at ($(p4aux)+(-45:0.35)$) {$3$};
    \node at ($(p5aux)+(-90:0.35)$) {$4$};
    \node at ($(p6aux)+(-135:0.4)$) {$5^-$};
  \end{tikzpicture}
}}
\end{equation}
which is equal to one of the one-loop prefactors of the six-point amplitude,
\begin{equation}
	\mathcal{R}_{2,6}^{(1)} = \text{PT}_{26} \left( \frac{\ab{12}\ab{45}}{\ab{25}\ab{14}} \right)^4 \, .
\end{equation}
At two loops, for example, if we consider the penta-box leading singularity, 
\begin{equation}
  \begin{tikzpicture}[scale=0.8]
    \coordinate (v1) at (180:1);
    \coordinate (v2) at (108:1);
    \coordinate (v3) at (36:1);
    \coordinate (v4) at (-36:1);
    \coordinate (v5) at (-108:1);
    \coordinate (t1) at ($(v3)+(1.2,0)$);
    \coordinate (b1) at ($(v4)+(1.2,0)$);
    \coordinate (v1aux) at ($(v1)+(150:1)$);
    \coordinate (v6aux) at ($(v1)+(-150:1)$);
    \coordinate (v2aux) at ($(v2)+(108:1)$);
    \coordinate (v5aux) at ($(v5)+(-108:1)$);
    \coordinate (t1aux) at ($(t1)+(45:1)$);
    \coordinate (b1aux) at ($(b1)+(-45:1)$);
    \draw[very thick, intRarrow] (v1)--(v5);
    \draw[very thick, intRarrow] (v5)--(v4);
    \draw[very thick, intRarrow] (v4)--(v3);
    \draw[very thick, intRarrow] (v3)--(v2);
    \draw[very thick, intRarrow] (v2)--(v1);
    \draw[very thick, intRarrow] (v3)--(t1);
    \draw[very thick, intRarrow] (b1)--(v4);
    \draw[very thick, intRarrow] (t1)--(b1);
    \draw[very thick, extLarrow] (v1)--(v1aux);
    \draw[very thick] (v1)--(v6aux);
    \draw[very thick, extRarrow] (v2)--(v2aux);
    \draw[very thick, extLarrow] (t1)--(t1aux);
    \draw[very thick, extRarrow] (b1)--(b1aux);
    \draw[very thick, extRarrow] (v5)--(v5aux);
    \draw[fill=gray!35, thick] (v1) circle (0.3);
    \draw[fill=white, thick] (v2) circle (0.2);
    \draw[fill=white, thick] (v3) circle (0.2);
    \draw[fill, thick] (v4) circle (0.2);
    \draw[fill=white, thick] (v5) circle (0.2);
    \draw[fill, thick] (t1) circle (0.2);
    \draw[fill=white, thick] (b1) circle (0.2);
    \node at (0,0) {$f_0$};
    \node at ($(v3)!0.5!(b1)$) {$f_1$};
    \node at ($(v1aux)+(150:0.35)$) {$6$};
    \node at ($(v2aux)+(108:0.35)$) {$1$};
    \node at ($(t1aux)+(45:0.35)$) {$2$};
    \node at ($(b1aux)+(-45:0.35)$) {$3$};
    \node at ($(v5aux)+(-108:0.35)$) {$4$};
    \node at ($(v6aux)+(-150:0.35)$) {$5$};
  \end{tikzpicture}
\end{equation}
we can perform exactly the same operation to obtain again a top-cell in $G(2,6)$ with two adjacent cycles,
\begin{equation}
  \vcenter{\hbox{\begin{tikzpicture}[scale=0.8]
    \coordinate (h1) at (90:1.2);
    \coordinate (h2) at (30:1.2);
    \coordinate (h3) at (-30:1.2);
    \coordinate (h4) at (-90:1.2);
    \coordinate (h5) at (-150:1.2);
    \coordinate (h6) at (150:1.2);
    \coordinate (R1) at ($(h2)+(1.2,0)$);
    \coordinate (R2) at ($(h3)+(1.2,0)$);
    \coordinate (L1) at ($(h6)+(-1.2,0)$);
    \coordinate (L2) at ($(h5)+(-1.2,0)$);
    \coordinate (p1aux) at ($(L1)+(135:1)$);
    \coordinate (p2aux) at ($(h1)+(90:1)$);
    \coordinate (p3aux) at ($(R1)+(45:1)$);
    \coordinate (p4aux) at ($(R2)+(-45:1)$);
    \coordinate (p5aux) at ($(h4)+(-90:1)$);
    \coordinate (p6aux) at ($(L2)+(-135:1)$);
    \fill[gray!35] (L1)--(h6)--(h5)--(L2)--cycle;
    \draw[very thick, intRarrow] (h2)--(h1);
    \draw[very thick, intRarrow] (h3)--(h2);
    \draw[very thick, intRarrow] (h4)--(h3);
    \draw[very thick, intRarrow] (h1)--(h6);
    \draw[very thick, intRarrow] (h5)--(h4);
    \draw[very thick, intRarrow] (h2)--(R1);
    \draw[very thick, intRarrow] (R1)--(R2);
    \draw[very thick, intRarrow] (R2)--(h3);
    \draw[very thick, intRarrow] (h6)--(h5);
    \draw[very thick, intRarrow] (h6)--(L1);
    \draw[very thick, intRarrow] (L1)--(L2);
    \draw[very thick, intRarrow] (L2)--(h5);
    \draw[very thick,extLarrow] (L1)--(p1aux);
    \draw[very thick,extRarrow] (h1)--(p2aux);
    \draw[very thick,extLarrow] (R1)--(p3aux);
    \draw[very thick,extRarrow] (R2)--(p4aux);
    \draw[very thick,extRarrow] (h4)--(p5aux);
    \draw[very thick,extRarrow] (L2)--(p6aux);
    \draw[fill=white, thick] (h1) circle (0.2);
    \draw[fill=white, thick] (h2) circle (0.2);
    \draw[fill, thick] (h3) circle (0.2);
    \draw[fill=white, thick] (h4) circle (0.2);
    \draw[fill, thick] (h5) circle (0.2);
    \draw[fill=white, thick] (h6) circle (0.2);
    \draw[fill, thick] (R1) circle (0.2);
    \draw[fill=white, thick] (R2) circle (0.2);
    \draw[fill, thick] (L1) circle (0.2);
    \draw[fill=white, thick] (L2) circle (0.2);
    \node at (0,0) {$f_0$};
    \node at ($(p1aux)+(135:0.35)$) {$6$};
    \node at ($(p2aux)+(90:0.35)$) {$1$};
    \node at ($(p3aux)+(45:0.35)$) {$2$};
    \node at ($(p4aux)+(-45:0.35)$) {$3$};
    \node at ($(p5aux)+(-90:0.35)$) {$4$};
    \node at ($(p6aux)+(-135:0.35)$) {$5$};
  \end{tikzpicture}}} = \text{PT}_{26} \left( \frac{\ab{12}\ab{16}\ab{34}}{\ab{13}\ab{14}\ab{26}}\right)^4
\end{equation}
Given this, we can easily include fermions using the rule of equation \eqref{eq:RuleFermionPlanar}. For example, for the cut with quarks in the (5,6) corner, following the rule of Eq.\eqref{eq:RuleFermionPlanar} we find
\begin{equation}
  \vcenter{\hbox{\begin{tikzpicture}[scale=0.8]
    \coordinate (h1) at (90:1.2);
    \coordinate (h2) at (30:1.2);
    \coordinate (h3) at (-30:1.2);
    \coordinate (h4) at (-90:1.2);
    \coordinate (h5) at (-150:1.2);
    \coordinate (h6) at (150:1.2);
    \coordinate (R1) at ($(h2)+(1.2,0)$);
    \coordinate (R2) at ($(h3)+(1.2,0)$);
    \coordinate (L1) at ($(h6)+(-1.2,0)$);
    \coordinate (L2) at ($(h5)+(-1.2,0)$);
    \coordinate (p1aux) at ($(L1)+(135:1)$);
    \coordinate (p2aux) at ($(h1)+(90:1)$);
    \coordinate (p3aux) at ($(R1)+(45:1)$);
    \coordinate (p4aux) at ($(R2)+(-45:1)$);
    \coordinate (p5aux) at ($(h4)+(-90:1)$);
    \coordinate (p6aux) at ($(L2)+(-135:1)$);
    \fill[gray!35] (L1)--(h6)--(h5)--(L2)--cycle;
    \draw[very thick, intRarrow] (h2)--(h1);
    \draw[very thick, intRarrow] (h3)--(h2);
    \draw[very thick, intRarrow] (h4)--(h3);
    \draw[very thick, intRarrow] (h1)--(h6);
    \draw[very thick, intRarrow] (h5)--(h4);
    \draw[very thick, intRarrow] (h2)--(R1);
    \draw[very thick, intRarrow] (R1)--(R2);
    \draw[very thick, intRarrow] (R2)--(h3);
    \draw[very thick, intRarrow] (h6)--(h5);
    \draw[very thick, intRarrow] (h6)--(L1);
    \draw[very thick, intRarrow,blue] (L1)--(L2);
    \draw[very thick, intRarrow] (L2)--(h5);
    \draw[very thick,extLarrow,blue] (L1)--(p1aux);
    \draw[very thick,extRarrow] (h1)--(p2aux);
    \draw[very thick,extLarrow] (R1)--(p3aux);
    \draw[very thick,extRarrow] (R2)--(p4aux);
    \draw[very thick,extRarrow] (h4)--(p5aux);
    \draw[very thick,extRarrow,blue] (L2)--(p6aux);
    \draw[fill=white, thick] (h1) circle (0.2);
    \draw[fill=white, thick] (h2) circle (0.2);
    \draw[fill, thick] (h3) circle (0.2);
    \draw[fill=white, thick] (h4) circle (0.2);
    \draw[fill, thick] (h5) circle (0.2);
    \draw[fill=white, thick] (h6) circle (0.2);
    \draw[fill, thick] (R1) circle (0.2);
    \draw[fill=white, thick] (R2) circle (0.2);
    \draw[fill, thick] (L1) circle (0.2);
    \draw[fill=white, thick] (L2) circle (0.2);
    \node at (0,0) {$f_0$};
    \node at ($(p1aux)+(135:0.35)$) {$6$};
    \node at ($(p2aux)+(90:0.35)$) {$1$};
    \node at ($(p3aux)+(45:0.35)$) {$2$};
    \node at ($(p4aux)+(-45:0.35)$) {$3$};
    \node at ($(p5aux)+(-90:0.35)$) {$4$};
    \node at ($(p6aux)+(-135:0.35)$) {$5$};
  \end{tikzpicture}}} = \text{PT}_{26} \frac{\ab{15}}{\ab{16}} \left( \frac{\ab{12}\ab{16}\ab{34}}{\ab{13}\ab{14}\ab{26}}\right)^4 \, . 
\end{equation}
This constitutes a new leading singularity contribution to the 6-point amplitude in QCD at two loops. 

Note that in this mapping between unitarity cuts and on-shell diagrams, it is critical that, each tree-level amplitude corresponds to a single diagram. As is well-known by now, this is not the case for N$^k$MHV amplitudes. Starting with 6-point NMHV, the tree-level amplitude can only be ambiguously determined as a \textbf{sum} of diagrams, corresponding to different sums of residues on the top-cell of $G(3,6)$ \cite{Arkani-Hamed:2009ljj,Arkani-Hamed:2012zlh}. Defining the R-invariant $(i) \sim [i{+}1,i{+}2,i{+}3,i{+}4,i{+}5]$ \cite{Drummond:2009fd}, this decomposition is given schematically by
\begin{equation}
    \mathcal{A}_6^{\text{NMHV, tree}} \sim  (1) + (3) + (5) = (2) + (4) + (6) \, .
\end{equation}
In the equality above, each R-invariant corresponds to a residue of the top cell of Eq.\eqref{eq:3mtriangle} and thus to \textbf{distinct} on-shell diagrams. If then we were to perform an equivalent blow-up operation of the tree-level amplitudes, we would be forced to add ``by-hand'' the three residues of $G(3,6)$ glued in the corners of the corresponding cut. This is perhaps the simplest difference between unitarity cuts and on-shell diagrams - the former are usually given by a sum of the latter.

 Interestingly, though, the distinction at the OSD level suggests that the most natural way of generating cuts is to instead blow-up the NMHV corners into the more natural Yangian invariants. Indeed, at one loop, the Yangian invariants are split as prefactors of genuinely different functions, which supports this OSD-centric perspective of organizing loop-unitarity. 
 As an illustration of this phenomenon, we note that the representation of \cite{Bern:1994cg} naturally separates the one loop NMHV amplitude in $\mathcal{N}=4$ sYM as
\begin{equation}
  \mathcal A_6^{\text{NMHV},\,1\text{-loop}}
  \sim \,\mathcal A_6^{\rm MHV,\,tree}\,\Big[
      \big((2)+(5)\big)\,W_6^{(1)}
     +\big((3)+(6)\big)\,W_6^{(2)}
     +\big((1)+(4)\big)\,W_6^{(3)}\Big]\,,
  \label{eq:BDK-NMHV}
\end{equation}
where $W^{(i)}$ correspond to different weight two functions accompanying each distinct R-invariant. Note that, even though this is in $\mathcal{N}=4$ sYM, from one loop supersymmetric decomposition, this contributes directly to the respective amplitude in pure YM. From a prescriptive unitarity point-of-view, these are exactly the prescriptive unitarity integrals associated with the respective cuts.

\section{Poles at infinity and UV residues in QCD}
\label{sec:polesatinf}

In the study of recursion relations, it is well-known by now that there are certain BCFW-shifts of tree-level amplitudes that diverge when the shift-parameter $z$ is taken to infinity. To obtain well-defined recursion relations without boundary contributions, one therefore chooses shifts for which the amplitude vanishes in this limit. 

At loop-level, however, poles at infinity are generally unavoidable, except in theories with many symmetries, such as $\mathcal{N}=4$ sYM \cite{Bourjaily:2018omh}. These poles are especially interesting since they probe the behavior of the loop integrand at large loop momentum and are thus closely connected to the ultraviolet (UV) structure of the theory. In this section, we study this behavior for both pure YM and QCD following the approach from \cite{Brown:2022wqr} using on-shell diagrams.

As discussed in \cite{Brown:2022wqr}, two main types of UV information about the theories are encoded in their on-shell functions. The first is called ``poles at infinity'' of the on-shell function. This corresponds to the case where, on a specific maximal cut, the solutions for the loop momenta become infinitely large. Physically, this is associated with the spurious poles in the kinematic prefactors of the QCD amplitudes, {\it e.g.}, the non-adjacent collinear poles $\langle ij\rangle=0$ in the denominators of the kinematic prefactors, which should be canceled between the prefactors and the accompanying transcendental functions. The second kind of information is called ``UV residues'' in this work. These come from the cuts when considering the $\ell\to\infty$ residues of the (higher-loop) integrands. In general these are important as they complete the needed information for cuts in QCD amplitudes. An example are the double-box kinematic prefactors in MHV two-loop parton scattering amplitudes in QCD, \cite{Carrolo:2025agz}. There, it was crucial as these extra residues provided us with the complete information needed to compute all kinematic prefactors in the channel $--+\cdots+$ for pure YM amplitudes.

In this section, we revisit this question from the perspective of QCD on-shell diagrams. We begin by examining poles at infinity in QCD on-shell diagrams at both one and two loops, showing that the corresponding residues can always be expressed in terms of distributions associated with non-planar, lower-loop on-shell diagrams. Afterwards, we study the consequences of these relations when taking UV residues at higher loops, which naturally correspond to next-to-maximal cuts of the integrand. These cuts are recursively computed by attaching BCFW bridges and we illustrate it with an example at four points. Ultimately, this shows that the residue around these poles does not always realize the naive expectation that 
\begin{equation}
    \text{Res (L-loop diagram)} \sim  \text{(L-1)-loop diagram} \, .
\end{equation}
Instead, following the analysis of \cite{Brown:2022wqr}, we will see that on the UV residue this relation has to be supplemented with a non-planar twist and a differential operator action on the lower loop diagram. We will derive a simpler representation for this differential operator that allows us to extend the analysis to any diagram in QCD and show how the pole order affects the order of the differential operator directly. As a consequence of the new BCFW bridges in QCD there will be a variety of pole orders corresponding to the different particle types running in the loop that will give rise to UV residues with differential operators ranging from zeroth to third order, thus mimicking the behavior found at one loop.

\subsection{Poles at infinity in YM and QCD}

For pure YM on-shell diagrams, the on-shell function has poles at infinity if and only if the decorated diagram contains a cyclic distribution of the helicity. As an illustration, let us look at the two diagrams in the top cell of $G(2,4)$ in the $-+-+$ sector,
\begin{equation}
\begin{aligned}
	\vcenter{\hbox{\begin{tikzpicture}[scale=0.8]
  \coordinate (p1) at (-0.6, 0.6);
  \coordinate (p2) at ( 0.6, 0.6);
  \coordinate (p3) at ( 0.6,-0.6);
  \coordinate (p4) at (-0.6,-0.6);

  \coordinate (p1aux) at ($(p1)+(135:1)$);
  \coordinate (p2aux) at ($(p2)+(45:1)$);
  \coordinate (p3aux) at ($(p3)+(-45:1)$);
  \coordinate (p4aux) at ($(p4)+(-135:1)$);

  \draw[very thick, intLarrow] (p1)--(p2);
  \draw[very thick, intLarrow] (p2)--(p3);
  \draw[very thick, intLarrow] (p3)--(p4);
  \draw[very thick, intLarrow] (p4)--(p1);

  \draw[very thick, extLarrow] (p1)--(p1aux);
  \draw[very thick, extRarrow] (p2)--(p2aux);
  \draw[very thick, extLarrow] (p3)--(p3aux);
  \draw[very thick, extRarrow] (p4)--(p4aux);

  \draw[fill, thick]       (p1) circle (0.2);
  \draw[fill=white, thick] (p2) circle (0.2);
  \draw[fill, thick]       (p3) circle (0.2);
  \draw[fill=white, thick] (p4) circle (0.2);


  \node at ($(p1aux)+(135:0.35)$) {$1$};
  \node at ($(p2aux)+(45:0.35)$) {$2$};
  \node at ($(p3aux)+(-45:0.35)$) {$3$};
  \node at ($(p4aux)+(-135:0.35)$) {$4$};
\end{tikzpicture}}} 
	&= \frac{\ab{13}^4}{\ab{12}\ab{23}\ab{34}\ab{41}} \left(\frac{\ab{12}\ab{34}}{\ab{13}\ab{24}} \right)^4 = \frac{\ab{12}^3\ab{34}^3}{\ab{23}\ab{14}\ab{24}^4} \, , \\
\vcenter{\hbox{\begin{tikzpicture}[scale=0.8]
  \coordinate (p1) at (-0.6, 0.6);
  \coordinate (p2) at ( 0.6, 0.6);
  \coordinate (p3) at ( 0.6,-0.6);
  \coordinate (p4) at (-0.6,-0.6);

  \coordinate (p1aux) at ($(p1)+(135:1)$);
  \coordinate (p2aux) at ($(p2)+(45:1)$);
  \coordinate (p3aux) at ($(p3)+(-45:1)$);
  \coordinate (p4aux) at ($(p4)+(-135:1)$);

  \draw[very thick, intRarrow] (p1)--(p2);
  \draw[very thick, intRarrow] (p2)--(p3);
  \draw[very thick, intRarrow] (p3)--(p4);
  \draw[very thick, intRarrow] (p4)--(p1);

  \draw[very thick, extLarrow] (p1)--(p1aux);
  \draw[very thick, extRarrow] (p2)--(p2aux);
  \draw[very thick, extLarrow] (p3)--(p3aux);
  \draw[very thick, extRarrow] (p4)--(p4aux);

  \draw[fill, thick]       (p1) circle (0.2);
  \draw[fill=white, thick] (p2) circle (0.2);
  \draw[fill, thick]       (p3) circle (0.2);
  \draw[fill=white, thick] (p4) circle (0.2);


  \node at ($(p1)!0.5!(p2)+(0,0.4)$) {$\ell$};

  \node at ($(p1aux)+(135:0.35)$) {$1$};
  \node at ($(p2aux)+(45:0.35)$) {$2$};
  \node at ($(p3aux)+(-45:0.35)$) {$3$};
  \node at ($(p4aux)+(-135:0.35)$) {$4$};
\end{tikzpicture}}}
  &= \frac{\ab{13}^4}{\ab{12}\ab{23}\ab{34}\ab{41}} \left(\frac{\ab{14}\ab{23}}{\ab{13}\ab{24}} \right)^4 = \frac{\ab{14}^3\ab{23}^3}{\ab{12}\ab{34}\ab{24}^4} \, .
\end{aligned}
\end{equation}
Both of these expressions have poles in a non-adjacent collinear configuration - $\ab{24} \rightarrow 0$. As we highlighted above, this pole comes from the solution of the maximal cut. For the diagram above, we can directly read the solution for $\ell$,
\begin{equation}
    \ell=\frac{\langle14\rangle}{\langle24\rangle}\lambda_2\tilde{\lambda}_1 \, .
\end{equation}
Thus, we can directly see that taking $\ab{24} \rightarrow 0$ corresponds exactly to taking the loop momentum to infinity. To see what happens near this pole, we can parameterize $G(2,4)$ top-cell and take this limit in a covariant way. We find that the residue of both diagrams on this pole is (up to a sign)
\begin{equation}
\begin{aligned}
	\frac{\ab{13}^3}{\ab{12}\ab{34}} \delta(\ab{24}) \, =\vcenter{\hbox{\begin{tikzpicture}[decoration={,markings,mark=at position 0.7 with {\arrow{latex}}}]
    		\coordinate (shiftv) at (0.6,0);
 
        		\coordinate (p1) at ($({cos(0)},{sin(0)})$);
       		\coordinate (p2) at ($({cos(120)},{sin(120)})$);
        		\coordinate (p3) at ($({cos(-120)},{sin(-120)})$);
        		\coordinate (p1a) at ($0.2*({cos(0)},{sin(0)})$);
        		\coordinate (p2a) at ($0.2*({cos(120)},{sin(120)})$);
        		\coordinate (p3a) at ($0.2*({cos(-120)},{sin(-120)})$);

        		\draw[ thick] (shiftv) circle (0.2);
        		\draw[very thick, postaction={decorate}] ($(180:1)+ (shiftv)$) to ($(180:0.2) + (shiftv)$);
        		\draw[very thick, postaction={decorate}] ($(60:0.2)+(shiftv)$) to ($(60:1)+(shiftv)$);
        		\draw[very thick, postaction={decorate}] ($(-60:0.2)+(shiftv)$) to ($(-60:1)+(shiftv)$);
        		\draw[fill,thick] ($-1*(shiftv)$) circle (0.2);
        		\draw[very thick, postaction={decorate}] ($(120:1)- (shiftv)$) to ($(120:0.2) - (shiftv)$);
        		\draw[very thick, postaction={decorate}] ($(-120:1)-(shiftv)$) to ($(-120:0.2)-(shiftv)$);
        		
        		\node (p1t) at ($(120:1.3)-(shiftv)$){$1^-$};
        		\node (p2t) at ($(-120:1.3)-(shiftv)$){$3^{-}$};
        		\node (p3t) at ($(60:1.3)+(shiftv)$){$2^{+}$};
        		\node (p4t) at ($(-60:1.3)+(shiftv)$){$4^{+}$};
    \end{tikzpicture}}}.
    \label{eq:resinfinity}
\end{aligned}
\end{equation}
The result, as explained in \cite{Brown:2022wqr}, corresponds to a non-planar factorization channel. Indeed, the simplest way to guess the final result is to realize that, keeping the helicities fixed, the only diagram that materializes $\ab{24}= 0$ is the one above. As proved in \cite{Brown:2022wqr}, the residue of the on-shell form on this pole is given in terms of a \textbf{twisted} on-shell diagram. To see how this works, let us consider the merged diagram of \eqref{eq:pbexample}: a two-loop penta-box diagram in the $-+-++$ sector, 
\begin{equation}
  \begin{tikzpicture}[scale=0.8]
    \coordinate (p1) at (-1.2, 0.6);
    \coordinate (p2) at ( 0,   0.6);
    \coordinate (p3) at ( 1.2, 0.6);
    \coordinate (p4) at (-1.2,-0.6);
    \coordinate (p5) at ( 0,  -0.6);
    \coordinate (p6) at ( 1.2,-0.6);
    \coordinate (p1aux) at ($(p1)+(135:1)$);
    \coordinate (p3aux) at ($(p3)+(45:1)$);
    \coordinate (p6aux) at ($(p6)+(-45:1)$);
    \coordinate (p5aux) at ($(p5)+(-90:1)$);
    \coordinate (p4aux) at ($(p4)+(-135:1)$);
    \draw[very thick, intRarrow] (p1)--(p2);
    \draw[very thick, intRarrow] (p3)--(p2);
    \draw[very thick, intRarrow] (p2)--(p5);
    \draw[very thick, intRarrow] (p5)--(p4);
    \draw[very thick, intRarrow] (p5)--(p6);
    \draw[very thick, intRarrow] (p4)--(p1);
    \draw[very thick, intRarrow] (p6)--(p3);
    \draw[very thick, extRarrow] (p1)--(p1aux);
    \draw[very thick, extRarrow] (p3)--(p3aux);
    \draw[very thick, extLarrow] (p6)--(p6aux);
    \draw[very thick, extRarrow] (p5)--(p5aux);
    \draw[very thick, extLarrow] (p4)--(p4aux);
    \draw[fill=white, thick] (p1) circle (0.2);
    \draw[fill, thick]       (p2) circle (0.2);
    \draw[fill=white, thick] (p3) circle (0.2);
    \draw[fill, thick]       (p4) circle (0.2);
    \draw[fill=white, thick] (p5) circle (0.2);
    \draw[fill, thick]       (p6) circle (0.2);
    \node at ($(p1aux)+(135:0.35)$) {$5$};
    \node at ($(p3aux)+(45:0.35)$) {$4$};
    \node at ($(p6aux)+(-45:0.35)$) {$3$};
    \node at ($(p5aux)+(-90:0.35)$) {$2$};
    \node at ($(p4aux)+(-135:0.35)$) {$1$};
  \end{tikzpicture}
\end{equation}
In this case, there are two spurious collinear poles corresponding to the vanishing of $\langle24\rangle$ or $\langle25\rangle$. In terms of the loop momenta these map to taking either the left or right loop momenta to infinity. On these poles, the diagram reduces to a twisted diagram where we remove the loop that we are taking to infinity. Diagrammatically, this is 

\begin{equation}
  \vcenter{\hbox{\begin{tikzpicture}[scale=0.8]
    \coordinate (p1) at (-0.6, 0.6);
    \coordinate (p2) at ( 0.6, 0.6);
    \coordinate (p3) at ( 0.6,-0.6);
    \coordinate (p4) at (-0.6,-0.6);
    \coordinate (p1aux) at ($(p1)+(135:1)$);
    \coordinate (p2aux) at ($(p2)+(45:1)$);
    \coordinate (p3aux) at ($(p3)+(-45:1)$);
    \coordinate (p4auxL) at ($(p4)+(180:1)$);
    \coordinate (p4auxD) at ($(p4)+(-90:1)$);
    \draw[very thick,intLarrow] (p1)--(p2);   
    \draw[very thick,intLarrow] (p2)--(p3);   
    \draw[very thick,intLarrow] (p3)--(p4);   
    \draw[very thick,intLarrow] (p4)--(p1);   

    \draw[very thick, extLarrow] (p1)--(p1aux);
    \draw[very thick, extRarrow] (p2)--(p2aux);
    \draw[very thick, extLarrow] (p3)--(p3aux);
    \draw[very thick, extRarrow] (p4)--(p4auxL);
    \draw[very thick, extRarrow] (p4)--(p4auxD);
    \draw[fill, thick]       (p1) circle (0.2);
    \draw[fill=white, thick] (p2) circle (0.2);
    \draw[fill, thick]       (p3) circle (0.2);
    \draw[fill=white, thick] (p4) circle (0.2);
    \node at ($(p1aux)+(135:0.35)$) {$1$};
    \node at ($(p2aux)+(45:0.35)$) {$4$};
    \node at ($(p3aux)+(-45:0.35)$) {$3$};
    \node at ($(p4auxD)+(-90:0.35)$) {$2$};
    \node at ($(p4auxL)+(180:0.35)$) {$5$};
    \node at (0,2.4) {left loop removed};
    \node at (0,-2.8) {$\langle 25\rangle = 0$};
  \end{tikzpicture}}} \, , \qquad 
  \vcenter{\hbox{
  \begin{tikzpicture}[scale=0.8]
    \coordinate (p1) at (-0.6, 0.6);
    \coordinate (p2) at ( 0.6, 0.6);
    \coordinate (p3) at ( 0.6,-0.6);
    \coordinate (p4) at (-0.6,-0.6);
    \coordinate (p1aux) at ($(p1)+(135:1)$);
    \coordinate (p2aux) at ($(p2)+(45:1)$);
    \coordinate (p3auxR) at ($(p3)+(0:1)$);
    \coordinate (p3auxD) at ($(p3)+(-90:1)$);
    \coordinate (p4aux) at ($(p4)+(-135:1)$);
    \draw[very thick, intRarrow] (p1)--(p2);
    \draw[very thick, intRarrow] (p2)--(p3);
    \draw[very thick, intRarrow] (p3)--(p4);
    \draw[very thick, intRarrow] (p4)--(p1);
    \draw[very thick] (p1)--(p1aux);
    \draw[very thick, extLarrow] (p2)--(p2aux);
    \draw[very thick, extRarrow] (p3)--(p3auxR);
    \draw[very thick, extRarrow] (p3)--(p3auxD);
    \draw[very thick, extLarrow] (p4)--(p4aux);
    \draw[fill=white, thick] (p1) circle (0.2);
    \draw[fill, thick]       (p2) circle (0.2);
    \draw[fill=white, thick] (p3) circle (0.2);
    \draw[fill, thick]       (p4) circle (0.2);
    \node at ($(p1aux)+(135:0.35)$) {$5$};
    \node at ($(p2aux)+(45:0.35)$) {$3$};
    \node at ($(p3auxR)+(0:0.35)$) {$4$};
    \node at ($(p3auxD)+(-90:0.35)$) {$2$};
    \node at ($(p4aux)+(-135:0.35)$) {$1$};
    \node at (0,2.4) {right loop removed};
    \node at (0,-2.8) {$\langle 24\rangle = 0$};
  \end{tikzpicture}
  }}
\end{equation}
Before seeing how this generalizes to higher loops, let us make a parallel with the story in QCD. 

\paragraph{One pair of fermions: }For OSDs with fermions, the form \eqref{eq:RuleFermionPlanar} is highly suggestive - even in diagrams without any helicity cycle we will inevitably have spurious poles. For example, let us look at the following two diagrams
\begin{equation}
\begin{aligned}
\vcenter{\hbox{\begin{tikzpicture}[scale=0.8]
			
        		\coordinate (p1) at (-0.6,0.6);
        		\coordinate (p2) at (0.6,0.6);
        		\coordinate (p3) at (0.6,-0.6);
        		\coordinate (p4) at (-0.6,-0.6);

        		\draw[very thick, rarrow] (p1) to (p2);
			\draw[very thick, rarrow] (p2) to (p3);
			\draw[very thick, blue,larrow] (p3) to (p4);
			\draw[very thick, rarrow] (p4) to (p1);
			
			\draw[very thick, rarrow] ($(p1) + (135:1)$) to (p1);
			\draw[very thick, larrow]  ($(p2) + (45:1)$) to (p2);
			\draw[very thick, larrow,blue] ($(p3)+(-45:1)$) to (p3);
			\draw[very thick, rarrow,blue] ($(p4) + (-135:1)$) to (p4);
			\draw[fill,thick] (p1) circle (0.2);
        		\draw[fill=white, thick] (p2) circle (0.2);
        		\draw[fill, thick] (p3) circle (0.2);
        		\draw[fill=white, thick] (p4) circle (0.2);
        		\node at ($(p1) + (135:1.35)$) {$3^-$};
        		\node at ($(p2) + (45:1.35)$) {$4^+$};
        		\node at ($(p3) + (-45:1.35)$) {$1^+$};
        		\node at ($(p4) + (-135:1.35)$) {$2^-$};
        
    	\end{tikzpicture}}} = \frac{\langle23\rangle^3}{\langle12\rangle\langle34\rangle\langle24\rangle}\, ,\ \ 
    	\vcenter{\hbox{\begin{tikzpicture}[scale=0.8]
			
        		\coordinate (p1) at (-0.6,0.6);
        		\coordinate (p2) at (0.6,0.6);
        		\coordinate (p3) at (0.6,-0.6);
        		\coordinate (p4) at (-0.6,-0.6);

        		\draw[very thick, blue,rarrow] (p1) to (p2);
			\draw[very thick, blue,rarrow] (p2) to (p3);
			\draw[very thick, larrow] (p3) to (p4);
			\draw[very thick, blue,rarrow] (p4) to (p1);
			
			\draw[very thick, rarrow] ($(p1) + (135:1)$) to (p1);
			\draw[very thick, larrow]  ($(p2) + (45:1)$) to (p2);
			\draw[very thick, larrow,blue] ($(p3)+(-45:1)$) to (p3);
			\draw[very thick, rarrow,blue] ($(p4) + (-135:1)$) to (p4);
			\draw[fill,thick] (p1) circle (0.2);
        		\draw[fill=white, thick] (p2) circle (0.2);
        		\draw[fill, thick] (p3) circle (0.2);
        		\draw[fill=white, thick] (p4) circle (0.2);
        		\node at ($(p1) + (135:1.35)$) {$3^-$};
        		\node at ($(p2) + (45:1.35)$) {$4^+$};
        		\node at ($(p3) + (-45:1.35)$) {$1^+$};
        		\node at ($(p4) + (-135:1.35)$) {$2^-$};
        
    	\end{tikzpicture}}} = \frac{\langle23\rangle^2}{\langle14\rangle\langle24\rangle} \, ,
    	\end{aligned}
    	\label{eq:1FermPairUV}
\end{equation}
both of these have poles when $\langle24\rangle=0$. On this locus, the residues again correspond to the twisted factorization channels,
\begin{equation}
    \frac{\langle23\rangle^3\delta(\langle24\rangle)}{\langle12\rangle\langle34\rangle}=\vcenter{\hbox{\begin{tikzpicture}[scale=0.8,decoration={,markings,mark=at position 0.7 with {\arrow{latex}}}]
    		\coordinate (shiftv) at (0.6,0);
 
        		\coordinate (p1) at ($({cos(0)},{sin(0)})$);
       		\coordinate (p2) at ($({cos(120)},{sin(120)})$);
        		\coordinate (p3) at ($({cos(-120)},{sin(-120)})$);
        		\coordinate (p1a) at ($0.2*({cos(0)},{sin(0)})$);
        		\coordinate (p2a) at ($0.2*({cos(120)},{sin(120)})$);
        		\coordinate (p3a) at ($0.2*({cos(-120)},{sin(-120)})$);

        		\draw[fill, thick] (shiftv) circle (0.2);
        		\draw[very thick, postaction={decorate}, blue] ($(180:1)+ (shiftv)$) to ($(180:0.2) + (shiftv)$);
        		\draw[very thick, postaction={decorate}] ($(60:1)+(shiftv)$) to ($(60:0.2)+(shiftv)$) ;
        		\draw[very thick, postaction={decorate},blue] ($(-60:0.2)+(shiftv)$) to ($(-60:1)+(shiftv)$);
        		\draw[fill=white,thick] ($-1*(shiftv)$) circle (0.2);
        		\draw[very thick, postaction={decorate}]
                ($(120:0.2) - (shiftv)$) to ($(120:1)- (shiftv)$) ;
        		\draw[very thick, postaction={decorate},blue] ($(-120:1)-(shiftv)$) to ($(-120:0.2)-(shiftv)$);
        		
        		\node (p1t) at ($(120:1.3)-(shiftv)$){$4^+$};
        		\node (p2t) at ($(-120:1.3)-(shiftv)$){$2^{-}$};
        		\node (p3t) at ($(60:1.3)+(shiftv)$){$3^{-}$};
        		\node (p4t) at ($(-60:1.3)+(shiftv)$){$1^{+}$};
        		\node (p4t) at ($(0,0.3)$){$I$};

    \end{tikzpicture}}} =   -\frac{\langle23\rangle^2\delta(\langle24\rangle)}{\langle14\rangle}
\end{equation}
which is strikingly similar to the story for pure gluon diagrams above.

\paragraph{Fermion loops: } In the case of the presence of internal fermion cycles, we have higher degree poles, for example 
\begin{equation}
        \vcenter{\hbox{\begin{tikzpicture}[scale=0.8]
			
        		\coordinate (p1) at (-0.6,0.6);
        		\coordinate (p2) at (0.6,0.6);
        		\coordinate (p3) at (0.6,-0.6);
        		\coordinate (p4) at (-0.6,-0.6);

        		\draw[very thick, rarrow,blue] (p1) to (p2);
			\draw[very thick, rarrow,blue] (p2) to (p3);
			\draw[very thick, rarrow,blue] (p3) to (p4);
			\draw[very thick, rarrow,blue] (p4) to (p1);
			
			\draw[very thick, larrow] ($(p1) + (135:1)$) to (p1);
			\draw[very thick, rarrow]  ($(p2) + (45:1)$) to (p2);
			\draw[very thick, larrow] ($(p3)+(-45:1)$) to (p3);
			\draw[very thick, rarrow] ($(p4) + (-135:1)$) to (p4);
			\draw[fill=white,thick] (p1) circle (0.2);
        		\draw[fill, thick] (p2) circle (0.2);
        		\draw[fill=white, thick] (p3) circle (0.2);
        		\draw[fill, thick] (p4) circle (0.2);
        		\node at ($(p1) + (135:1.35)$) {$2^+$};
        		\node at ($(p2) + (45:1.35)$) {$3^-$};
        		\node at ($(p3) + (-45:1.35)$) {$4^+$};
        		\node at ($(p4) + (-135:1.35)$) {$1^-$};
        
\end{tikzpicture}}}=\frac{\langle14\rangle^2\langle23\rangle^2}{\langle24\rangle^4} \, ,
\end{equation}
In this case, the residue on $\langle24\rangle=0$ is 0. Diagrammatically, if the residue were non-zero, it would have to be a four-gluon factorization channel with an internal fermion edge. Since such a diagram is impossible, the residue has to be zero.

\paragraph{Two pairs of fermions: } Still in $G(2,4)$, consider the following diagram for four fermions,
\begin{equation}
\vcenter{\hbox{\begin{tikzpicture}[scale=0.8]
  \coordinate (p1) at (-0.6, 0.6);
  \coordinate (p2) at ( 0.6, 0.6);
  \coordinate (p3) at ( 0.6,-0.6);
  \coordinate (p4) at (-0.6,-0.6);

  \coordinate (p1aux) at ($(p1)+(135:1)$);
  \coordinate (p2aux) at ($(p2)+(45:1)$);
  \coordinate (p3aux) at ($(p3)+(-45:1)$);
  \coordinate (p4aux) at ($(p4)+(-135:1)$);

  \draw[very thick, intRarrow,blue] (p1)--(p2);
  \draw[very thick, intRarrow] (p2)--(p3);
  \draw[very thick, intRarrow,blue] (p3)--(p4);
  \draw[very thick, intRarrow] (p4)--(p1);

  \draw[very thick, extLarrow,blue] (p1)--(p1aux);
  \draw[very thick, extRarrow,blue] (p2)--(p2aux);
  \draw[very thick, extLarrow,blue] (p3)--(p3aux);
  \draw[very thick, extRarrow,blue] (p4)--(p4aux);

  \draw[fill, thick]       (p1) circle (0.2);
  \draw[fill=white, thick] (p2) circle (0.2);
  \draw[fill, thick]       (p3) circle (0.2);
  \draw[fill=white, thick] (p4) circle (0.2);


  \node at ($(p1aux)+(135:0.35)$) {$1$};
  \node at ($(p2aux)+(45:0.35)$) {$2$};
  \node at ($(p3aux)+(-45:0.35)$) {$3$};
  \node at ($(p4aux)+(-135:0.35)$) {$4$};
\end{tikzpicture}}} = \frac{\ab{13}^3\ab{24}}{\ab{12}\ab{23}\ab{34}\ab{41}} \left( \frac{\ab{14}\ab{23}}{\ab{13}\ab{24}} \right)^3 = \frac{ \ab{14}^2\ab{23}^2}{\ab{12}\ab{34}\ab{24}^2} \, ,
\end{equation}
we find that it once again has a pole $\ab{24}$, but now of second order. If we then take the residue at that pole, we find 
\begin{equation}
\vcenter{\hbox{\begin{tikzpicture}[scale=0.8]
  \coordinate (p1) at (-0.6, 0.6);
  \coordinate (p2) at ( 0.6, 0.6);
  \coordinate (p3) at ( 0.6,-0.6);
  \coordinate (p4) at (-0.6,-0.6);

  \coordinate (p1aux) at ($(p1)+(135:1)$);
  \coordinate (p2aux) at ($(p2)+(45:1)$);
  \coordinate (p3aux) at ($(p3)+(-45:1)$);
  \coordinate (p4aux) at ($(p4)+(-135:1)$);

  \draw[very thick, intRarrow,blue] (p1)--(p2);
  \draw[very thick, intRarrow] (p2)--(p3);
  \draw[very thick, intRarrow,blue] (p3)--(p4);
  \draw[very thick, intRarrow] (p4)--(p1);

  \draw[very thick, extLarrow,blue] (p1)--(p1aux);
  \draw[very thick, extRarrow,blue] (p2)--(p2aux);
  \draw[very thick, extLarrow,blue] (p3)--(p3aux);
  \draw[very thick, extRarrow,blue] (p4)--(p4aux);

  \draw[fill, thick]       (p1) circle (0.2);
  \draw[fill=white, thick] (p2) circle (0.2);
  \draw[fill, thick]       (p3) circle (0.2);
  \draw[fill=white, thick] (p4) circle (0.2);


  \node at ($(p1aux)+(135:0.35)$) {$1$};
  \node at ($(p2aux)+(45:0.35)$) {$2$};
  \node at ($(p3aux)+(-45:0.35)$) {$3$};
  \node at ($(p4aux)+(-135:0.35)$) {$4$};
\end{tikzpicture}}}  \xrightarrow{\text{Res}_{\ab{24} = 0}}
   \vcenter{\hbox{\begin{tikzpicture}[scale=0.8]
    \coordinate (p1) at (-0.6,0);
    \coordinate (p2) at ( 0.6,0);
    \coordinate (e1) at ($(p1)+(135:1)$);
    \coordinate (e2) at ($(p1)+(225:1)$);
    \coordinate (e3) at ($(p2)+(-45:1)$);
    \coordinate (e4) at ($(p2)+( 45:1)$);

    \draw[very thick,dashed] (p1)--(p2);

    \draw[very thick,extLarrow,blue] (p1)--(e1);
    \draw[very thick,extLarrow,blue] (p1)--(e2);
    \draw[very thick,extRarrow,blue] (p2)--(e3);
    \draw[very thick,extRarrow,blue] (p2)--(e4);

    \draw[fill, thick] (p1) circle (0.2);
    \draw[fill=white, thick] (p2) circle (0.2);


    \node at ($(p1)+(135:1.35)$) {$1$};
    \node at ($(p1)+(225:1.35)$) {$3$};
    \node at ($(p2)+(-45:1.35)$) {$4$};
    \node at ($(p2)+( 45:1.35)$) {$2$};
  \end{tikzpicture}}}  \, ,
\end{equation}
where the dashed line corresponds to a scalar edge! It is quite surprising that scalars play a role in determining the UV structure of the fermion interactions in QCD. From a diagrammatic point of view, provided the residue were non-zero, we could have predicted this since the external helicity distribution would force the internal edge to have vanishing helicity. Following the analysis of \cite{Brown:2022wqr}, it is expected that this structure will play a role at higher-loop orders.

\subsection{UV residues and infinity operator}
\label{sec:uv-residues-prefactors}

The boundaries studied above constrain the external kinematics of an on-shell function whose internal variables have already been localized. At higher loop orders, the cut conditions can instead leave unfixed internal variables, and the associated on-shell object is then a differential form. Further residues in these variables provide additional contour data. In particular, a residue can occur where a loop momentum diverges while the external momenta remain generic. Such residues have been studied in YM theory in Ref.~\cite{Brown:2022wqr}. For the rational cut branch considered below, this residue, after the remaining cut conditions are localized, is a rational function of generic external data, with no additional external-kinematic delta function. We reserve the term \emph{UV residue} for this operation, and distinguish it from a \emph{pole at infinity} of an already localized on-shell function.

Consider now the four-gluon double box with cyclic external ordering
$(1,2,3,4)$ and helicities $(--++)$, for the internal helicity routing specified
by the one-form below. We suppress the overall external momentum-conservation delta function, while retaining local sewing constraints below.
Following \cite{Carrolo:2025agz}, we obtained a one-form 
\begin{equation}
\Omega_{db} = 
  \vcenter{\hbox{\begin{tikzpicture}[scale=0.8]
    \coordinate (p1) at (-1.2, 0.6);
    \coordinate (p2) at ( 0.0, 0.6);
    \coordinate (p3) at ( 1.2, 0.6);
    \coordinate (p4) at (-1.2,-0.6);
    \coordinate (p5) at ( 0.0,-0.6);
    \coordinate (p6) at ( 1.2,-0.6);

    \coordinate (p1aux) at ($(p1)+(135:1)$);
    \coordinate (p3aux) at ($(p3)+(45:1)$);
    \coordinate (p6aux) at ($(p6)+(-45:1)$);
    \coordinate (p4aux) at ($(p4)+(-135:1)$);

    \draw[very thick, intLarrow] (p1) to (p2);
    \draw[very thick, intRarrow] (p2) to (p3);
    \draw[very thick, intRarrow] (p4) to (p5);
    \draw[very thick, intLarrow] (p5) to (p6);
    \draw[very thick, intRarrow] (p1) to (p4);
    \draw[very thick, intLarrow] (p2) to (p5);
    \draw[very thick, intRarrow] (p3) to (p6);

    \draw[very thick, extLarrow] (p1) to (p1aux);
    \draw[very thick, extLarrow] (p3) to (p3aux);
    \draw[very thick, extRarrow] (p6) to (p6aux);
    \draw[very thick, extRarrow] (p4) to (p4aux);

    \draw[fill, thick] (p1) circle (0.2);
    \draw[fill=white, thick] (p2) circle (0.2);
    \draw[fill, thick] (p3) circle (0.2);
    \draw[fill=white, thick] (p4) circle (0.2);
    \draw[fill, thick] (p5) circle (0.2);
    \draw[fill=white, thick] (p6) circle (0.2);

    \node[left]  at ($(p1)!0.5!(p4)$) {$\ell_L$};
    \node[right] at ($(p3)!0.5!(p6)$) {$\ell_R$};
    \node[left] at ($(p3)!0.5!(p6)$) {$z$};

    \node at ($(p1aux)+(135:0.3)$) {$1$};
    \node at ($(p3aux)+(45:0.3)$) {$2$};
    \node at ($(p6aux)+(-45:0.3)$) {$3$};
    \node at ($(p4aux)+(-135:0.3)$) {$4$};
  \end{tikzpicture}}} = \frac{\dd z}{z} z^4 \frac{(\ab{12}-z\ab{13})^3\ab{34}^3}{\ab{14}\ab{23}(\ab{24} - z \ab{34})^4}
\end{equation}
The remaining variable $z$ is the BCFW bridge parameter for legs $2,3$, with $\widehat\lambda_2=\lambda_2-z\lambda_3$ and $\widehat{\widetilde\lambda}_3=\widetilde\lambda_3+z\widetilde\lambda_2$. The momenta of the two labeled propagators are
\begin{align}
 \ell_R&=z\lambda_3\widetilde\lambda_2,
 \label{eq:uv-doublebox-right-loop}\\
 \ell_L
 &=-\frac{\langle12\rangle-z\langle13\rangle}
 {\langle24\rangle-z\langle34\rangle}
 \lambda_4\widetilde\lambda_1.
 \label{eq:uv-doublebox-left-loop}
\end{align}
We can therefore see that the two poles of higher degree in the one-form, above
\begin{equation}
    z = \frac{\ab{24}}{\ab{34}}, \infty \, , 
\end{equation}
correspond to the UV poles when either $\ell_L$ or $\ell_R$ go to infinity. Because of the global residue theorem, the residues on these poles are equal and opposite in sign. We define $\mathcal R_\infty$ as the residue at $z\to \infty$. To be precise, this corresponds to  the following operation
\begin{equation}
    \mathcal{R}_\infty = \text{Res}_{z=\infty}(\eta(z) dz) = \text{Res}_{w=0}\left[ -\eta\left(\frac{1}{w}\right) \frac{dw}{w^2} \right] \, .
\end{equation}
Applied on the form above, this gives rise to the following expression
\begin{equation}
	\mathcal{R}_\infty \Omega_{db}(z) = -\frac{\ab{12}^3}{\ab{14} \ab{23} \ab{34}}+\frac{12 \ab{13} \ab{24} \ab{12}^2}{\ab{14} \ab{23} \ab{34}^2}-\frac{30 \ab{13}^2 \ab{24}^2 \ab{12}}{\ab{14} \ab{23} \ab{34}^3}+\frac{20 \ab{13}^3 \ab{24}^3}{\ab{14} \ab{23} \ab{34}^4} \, ,
\end{equation}
which corresponds to an independent kinematic prefactor in the $--++$ sector in pure YM at two loops \cite{Carrolo:2025agz}. Following the discussion above at one loop, in \cite{Brown:2022wqr}, they noticed that this residue can be obtained from the diagram where we remove the loop going to infinity and \textbf{twist} it. More concretely, the operation they show is that given any box attached to an on-shell form $\Omega_2$, its residue around $\ab{1\ell_3} = 0$ is obtained by the following diagrammatic operation
\begin{equation}
  \mathcal R_{\mathrm{UV}}\!\left[\,
  \underbrace{\vcenter{\hbox{\begin{tikzpicture}[scale=0.8]
    \coordinate (p1) at (-0.6,-0.6);  \coordinate (p2) at (-0.6, 0.6);
    \coordinate (p3) at ( 0.6, 0.6);  \coordinate (p4) at ( 0.6,-0.6);
    \coordinate (rest) at (2.53,0);
    \coordinate (p1aux) at ($(p1)+(-135:1)$); \coordinate (p2aux) at ($(p2)+(135:1)$);
    \coordinate (p3aux) at (2.0, 0.6); \coordinate (p4aux) at (2.0,-0.6);
    \draw[very thick] (p1)--(p2)--(p3)--(p4)--(p1);
    \draw[very thick] (p1)--(p1aux);
    \draw[very thick] (p2)--(p2aux);
    \draw[very thick] (p3)--(p3aux);
    \draw[very thick] (p4)--(p4aux);
    \draw[very thick] ($(rest)+(35:0.8)$)--($(rest)+(35:1.5)$);
    \draw[very thick] ($(rest)+(-35:0.8)$)--($(rest)+(-35:1.5)$);
    \draw[fill=black!7, thick] (rest) circle (0.8); \node at (rest) {$\Omega_2$};
    \node at ($(rest)+(1.45,0)$) {$\cdots$};
    \draw[fill=white, thick] (p1) circle (0.2); \draw[fill, thick] (p2) circle (0.2);
    \draw[fill=white, thick] (p3) circle (0.2); \draw[fill, thick] (p4) circle (0.2);
    \node at ($(p1aux)+(-135:0.4)$) {$1^{h_1}$}; \node at ($(p2aux)+(135:0.4)$) {$2^{h_2}$};
    \node at (1.25, 1.0) {$\ell_3^{h_3}$}; \node at (1.25,-1.0) {$\ell_4^{h_4}$};
  \end{tikzpicture}}}}_{\Omega_G}
  \,\right]
  =\mathcal O_{\mathrm{YM}}\otimes
  \underbrace{\vcenter{\hbox{\begin{tikzpicture}[scale=0.8]
    \coordinate (pw) at (0,-0.8);  \coordinate (pb) at (0, 0.8);
    \coordinate (rest) at (3.13,0);
    \coordinate (p1aux) at ($(pw)+(-135:1)$); \coordinate (p2aux) at ($(pb)+(135:1)$);
    \coordinate (p3aux) at (2.6, 0.6); \coordinate (p4aux) at (2.6,-0.6);
    \draw[very thick] (pb)--(pw);
    \draw[very thick] (pw)--(p1aux);
    \draw[very thick] (pb)--(p2aux);
    \draw[very thick] (pw)--(p3aux);
    \draw[white, line width=4pt] ($(pb)!0.43!(p4aux)$)--($(pb)!0.57!(p4aux)$);
    \draw[very thick] (pb)--(p4aux);
    \draw[very thick] ($(rest)+(35:0.8)$)--($(rest)+(35:1.5)$);
    \draw[very thick] ($(rest)+(-35:0.8)$)--($(rest)+(-35:1.5)$);
    \draw[fill=black!7, thick] (rest) circle (0.8); \node at (rest) {$\Omega_2$};
    \node at ($(rest)+(1.45,0)$) {$\cdots$};
    \draw[fill=white, thick] (pw) circle (0.2); \draw[fill, thick] (pb) circle (0.2);
    \node at ($(p1aux)+(-135:0.4)$) {$1^{h_1}$}; \node at ($(p2aux)+(135:0.4)$) {$2^{h_2}$};
    \node at (1.95, 0.9) {$\ell_3^{h_3}$}; \node at (1.95,-0.9) {$\ell_4^{h_4}$};
  \end{tikzpicture}}}}_{\Omega_{\mathrm{tw}}}\,.
  \label{eq:uv-sewing-YM-general}
\end{equation}
where $\mathcal{O} \sim \ab{\la_2 \partial_{\la_{\ell_3}}}$. In this section, we will first see how this non-planar twist can be rediscovered purely kinematically via a simple change of variables and then show how one can ``integrate'' this operator $\mathcal{O}$ on-shell in such a way as to only differentiate with respect to the kinematics of the lower-loop form. Moreover, by writing it in this way, it becomes trivial to generalize it for any diagram in QCD and we collect at the end of the section all possible such residues.

To begin, we want to interpret the operation above as the successive application of two helicity-changing BCFW bridges. In practice, this corresponds to gauge-fixing almost all internal edge variables to one except for the bridges,
\begin{equation}
  \Omega\;=\;
  \vcenter{\hbox{\begin{tikzpicture}[scale=0.8]
    \coordinate (p1) at (-0.6,-0.6);  \coordinate (p2) at (-0.6, 0.6);
    \coordinate (p3) at ( 0.6, 0.6);  \coordinate (p4) at ( 0.6,-0.6);
    \coordinate (rest) at (2.53,0);
    \coordinate (p1aux) at ($(p1)+(-135:1)$); \coordinate (p2aux) at ($(p2)+(135:1)$);
    \coordinate (p3aux) at (2.0, 0.6); \coordinate (p4aux) at (2.0,-0.6);
    \draw[very thick, intRarrow] (p2)--(p1);
    \draw[very thick, intRarrow] (p3)--(p2);
    \draw[very thick, intRarrow] (p4)--(p3);
    \draw[very thick, intRarrow] (p1)--(p4);
    \draw[very thick, extRarrow] (p1)--(p1aux);
    \draw[very thick, extLarrow] (p2)--(p2aux);
    \draw[very thick, extRarrow] (p3)--(p3aux);
    \draw[very thick, extLarrow] (p4)--(p4aux);
    \draw[fill=black!7, thick] (rest) circle (0.8); \node at (rest) {$\Omega_2$};
    \node at ($(rest)+(1.2,0)$) {$\cdots$};
    \draw[fill=white, thick] (p1) circle (0.2); \draw[fill, thick] (p2) circle (0.2);
    \draw[fill=white, thick] (p3) circle (0.2); \draw[fill, thick] (p4) circle (0.2);
    \node at ($(p1aux)+(-135:0.35)$) {$1$}; \node at ($(p2aux)+(135:0.35)$) {$2$};
    \node at (1.25, 0.95) {$\ell_3$}; \node at (1.25,-0.95) {$\ell_4$};
    \node at (-1.0,0) {$z_2$}; \node at (1.0,0) {$z_1$};
  \end{tikzpicture}}}  = dz_1 dz_2 z_1^3 z_2^3 \Omega_2 \begin{pmatrix}
  	\la_{\ell_3}=\la_2-z_2\la_1  \\
  	\la_{\ell_4}=(1+z_1 z_2)\la_1 - z_1\la_2  \\
  \end{pmatrix} 
  \label{eq:box}
\end{equation}
Despite its simplicity, note that in choosing this parameterization we have turned the UV-pole $\ab{1 \ell_3} \to 0$ into a residue at $z_2 \to \infty$. As we will see, in order to define it properly in these variables, we need to be precise in what is kept fixed in the limit. Concretely, let us look at the little-group invariant (in the internal legs) cross-ratios
 \begin{equation}
 	\frac{\ab{1\ell_3}}{\ab{2\ell_3}} = \frac{1}{z_2} \, , \quad \frac{\ab{1 \ell_4}}{\ab{2\ell_4}} = \frac{z_1}{1+z_1 z_2} \, .
 \end{equation}
 Given this, it is then clear that the limit we want to take is $z_2 \to \infty$, while keeping $z_1 / (1+z_1 z_2)$ finite and fixed. Let us change variables to these ratios
 \begin{equation}
 	\epsilon = \frac{1}{z_2} \, , \quad w = \frac{z_1}{1+z_1 z_2} \, .
 \end{equation}
 With this parameterization, the spinors become
 \begin{equation}
  \begin{aligned}
  \la_{\ell_3}&=\textcolor{blue}{\frac{1}{\epsilon}} \big(\la_1-\epsilon\la_2\big)\,,&\qquad
  \tl_{\ell_3}&=\frac{\textcolor{blue}{\epsilon}}{w-\epsilon} \big( w \tl_1+\tl_2 \big) \,,\\
  \la_{\ell_4}&=\frac{\textcolor{blue}{\epsilon}}{w-\epsilon} \big(\la_1-w\la_2\big)\,,&\qquad
  \tl_{\ell_4}&=\textcolor{blue}{\frac{1}{\epsilon}}\,\big(\tl_2+\epsilon\tl_1\big)\,.
  \end{aligned}
  \label{eq:spinors-ew}
\end{equation}
Here, the $\epsilon$ factors highlighted in blue can be trivially removed by performing the appropriate little group rescalings of the internal spinors. Under these rescalings, the form $\Omega_2$ transforms homogeneously as
\begin{equation}
	\Omega_2 \left( \frac{1}{\epsilon} \lambda_{\ell_3}^\prime \, , \epsilon \la_{\ell_4}^\prime \right) = \epsilon^{2(h_3 - h_4)}\Omega_2 (\la_{\ell_3}, \la_{\ell_4}) = \epsilon^{-4} \Omega_2(\la_{\ell_3}, \la_{\ell_4}) \, ,
\end{equation}
and with this, the full form for the diagram above is given by
\begin{equation}
\frac{\dd \epsilon}{\epsilon^4} \frac{w^3 \dd w}{(w-\epsilon)^5} \Omega_2\left( \la_{\ell_3} = \la_1 - \epsilon \la_2 \, ; \, \la_{\ell_4} = \frac{w}{w-\epsilon} \la_2 - \frac{1}{w-\epsilon} \la_1 \right) \, .
\end{equation}
Thus, under this variable change, we can trivially see where the non-planar twist comes from! It is precisely the kinematics of the internal legs in the limit $\epsilon \to 0$. Explicitly, 
\begin{equation}
	\la_{\ell_3} = \la_1 \, , \quad \la_{\ell_4} = \la_2 - \frac{1}{w} \la_1 \, ,
\end{equation}
which we will call a \textbf{twisted} BCFW shift on $\ell_3, \ell_4$ with a shift parameter $1/w$. Diagrammatically, this shift corresponds to the following diagram
\begin{equation}
  \Otw\;=\;
  \vcenter{\hbox{\begin{tikzpicture}[scale=0.8]
    \coordinate (pw) at (0,-0.8);  \coordinate (pb) at (0, 0.8);
    \coordinate (rest) at (3.13,0);
    \coordinate (p1aux) at ($(pw)+(-135:1)$); \coordinate (p2aux) at ($(pb)+(135:1)$);
    \coordinate (p3aux) at (2.6, 0.6); \coordinate (p4aux) at (2.6,-0.6);
    \draw[very thick, intRarrow] (pb)--(pw);
    \draw[very thick, extRarrow] (pw)--(p1aux);
    \draw[very thick, extLarrow] (pb)--(p2aux);
    \draw[very thick, decoration={markings,mark=at position 0.80 with {\arrow{latex}}},postaction={decorate}] (pw)--(p3aux);
    \draw[white, line width=4pt] ($(pb)!0.43!(p4aux)$)--($(pb)!0.57!(p4aux)$);
    \draw[very thick, decoration={markings,mark=at position 0.76 with {\arrow{latex reversed}}},postaction={decorate}] (pb)--(p4aux);
    \draw[fill=black!7, thick] (rest) circle (0.8); \node at (rest) {$\Omega_2$};
    \node at ($(rest)+(1.2,0)$) {$\cdots$};
    \draw[fill=white, thick] (pw) circle (0.2); \draw[fill, thick] (pb) circle (0.2);
    \node at ($(p1aux)+(-135:0.35)$) {$1$}; \node at ($(p2aux)+(135:0.35)$) {$2$};
    \node at (1.95, 0.85) {$\ell_3$}; \node at (1.95,-0.85) {$\ell_4$};
    \node at (-0.75,0) {$1/w$};
  \end{tikzpicture}}}
  \;=\;-\frac{\dd w}{w^5}\;\Omega_2(\ell_3,\ell_4)\Big|_{\epsilon=0}\,,
  \label{eq:twisted}
\end{equation}
which shows intuitively why the residue at infinity has to involve such an operation. The statement from \cite{Brown:2022wqr} that the UV residue can be written as a derivative operator acting on this form, can be seen more primitively from recognizing that the form $\Omega$ is obtained from the twisted shift via
\begin{equation}
\Omega_{\text{tw}}
	\begin{pmatrix}
		\la_1 \rightarrow \la_1 - \epsilon \la_2 \\
		\tl_2 \rightarrow \tl_2 + \epsilon \tl_1 \\ 
		w \rightarrow w - \epsilon 
	\end{pmatrix}  \sim \Omega \, ,
\end{equation}
This can be re-written in an operator form \begin{equation}
  \Omega=\frac{\dd\epsilon}{\epsilon^4}\,w^3\,e^{\epsilon\,(D-\partial_w)}\,\Otw\,,\qquad
  D=-\Big\langle\la_2\,\frac{\partial}{\partial\la_1}\Big\rangle+\Big[\tl_1\,\frac{\partial}{\partial\tl_2}\Big]\,.
  \label{eq:box-from-tw}
\end{equation}
which comes from the usual fact that derivative operators are the infinitesimal generators of shifts. Having established this, then the UV residue $\epsilon \to 0$ corresponds to the operation
\begin{equation}
  \RUV\,\Omega=\frac{w^3}{3!}\,\big(D-\partial_w\big)^3\,\Otw\,,
  \label{eq:RUV}
\end{equation}
with $D$ given by the operator in \eqref{eq:box-from-tw}. Before seeing how this operator generalizes to other on-shell forms in QCD let us notice that the residue around a fourth-order pole turns into a third-order derivative operator with a corresponding $w^3$. Schematically, the same can be expected from other diagrams with varying pole degrees. In particular, for theories with some degree of supersymmetry $\mathcal{N}$, the pole degree decreases and the operator is
\begin{equation}
	\mathcal{R}_{\text{UV}} \Omega = \frac{w^{3-\mathcal{N}}}{(3-\mathcal{N})!} (D- \partial_w)^{3-\mathcal{N}} \Omega_{\text{tw}} \, .
\end{equation}
This is in perfect analogy with the derivation of \cite{Brown:2022wqr}. We will now show how the two are related.

\paragraph{Matching with the infinity operator of \cite{Brown:2022wqr}: } 

In their analysis, the UV residue of $\Omega$ is written as 
\begin{equation}
	\mathcal{R}_{\text{UV}}\Omega = \int \dd \la_{\ell_3} \tl_{\ell_3} \frac{1}{3!} \mathcal{O}^3 \Omega_{\text{tw}} \, ,
\end{equation}
with the operator $\mathcal{O}$ given by
\begin{equation}
	\cO= \frac{\ab{2\ell_3}[2\ell_3]}{\ab{12}[1\ell_3]} \,\Big\langle\la_2\,\frac{\dd}{\dd\la_{\ell_3}}\Big\rangle\,.
\end{equation}
The crucial difference with this construction is that the operator \eqref{eq:RUV} acts on the fully localized on-shell form, whereas this one is meant to act on the non $\ell_3$-localized one. In order to understand their relation, we will see how this operator gets integrated on-shell. Let us start by reproducing their parameterization of the internal spinors $\ell_3$,
\begin{equation}
	\la_{\ell_3}=\alpha\la_1+\beta\la_2 \, , \quad \tl_{\ell_3} = a\tl_1 + b\tl_2 \, ,
\end{equation}
On-shell, these four parameters are constrained by $\alpha a + \beta b -1 = 0$ as well as a little group rescaling $GL(1)$. Fixing these, we can exactly arrive at our parameterization of equation \eqref{eq:spinors-ew}, from which the rest of our proof follows. In particular, it's easy to see that the prefactor 
\begin{equation}
	\frac{\ab{2 \ell_3} [2 \ell_3 ] }{\ab{12} [1 \ell_3]} = \frac{\alpha a}{b } = w \, .
\end{equation}
To see how the derivative operator gets pulled out of the on-shell integration, notice that the way in which they parameterize $\ell_3$ subject to the on-shell constraints is exactly, up to variable identifications what our second BCFW shift in $\epsilon$ does. Concretely, for the twisted form $\Otw$, $\la_{\ell_3} = \la_1$ so there is no way to even expand it in the generic form above. That is only possible on the full on-shell diagram via a second BCFW shift, which we proved above that is generated by the differential operator $D - \partial_w$. Note, however, that in contrast with their analysis, our operator no longer commutes with $w$. This difference will play a role in the discussion for the remaining diagrams. Finally, we can easily check that, in $\mathcal N=4$, none of the previous discussion holds as all possible bridges have a dlog measure $\dd \log(z)$, and $\dd \log(z_1)\dd \log(z_2)=-\frac{\dd\epsilon \dd w}{w(w-\epsilon)}$ which has no pole in the UV $\epsilon=0$.

\subsection{All UV residues in one go}
\label{sec:UVQuarks}

\begin{table}[t]
  \centering
  \renewcommand{\arraystretch}{1.5}
  \setlength{\tabcolsep}{9pt}
  \begin{tabular}{c|c|c|c|l}
    row & $(h_1,h_2,h_3,h_4)$ & measure & $m$ & $\RUV\,\Omega$ \\ \hline
    1 & $(1,-1,1,-1)$ & $z_1^3z_2^3$ & 4 & $\displaystyle\frac{w^3}{3!}\,(D-\partial_w)^3\,\Otw$ \\
    2 & $(1,-1,1,-1)$ & $z_1^2z_2^2$ & 4 & $\displaystyle\frac{w^2}{3!}\,(D-\partial_w)^3\,\big[w\,\Otw\big]$ \\
    3 & $(1,-1,1,-1)$ & $1$ & 4 & $\displaystyle\frac{1}{3!}\,(D-\partial_w)^3\,\big[w^3\,\Otw\big]$ \\
    4 & $(1,-1,1,-1)$ & $z_1^{-1}z_2^{-1}$ & 4 & $\displaystyle\frac{1}{3!\,w}\,(D-\partial_w)^3\,\big[w^4\,\Otw\big]$ \\
    5 & $(1,-\frac12,\frac12,-1)$ & $z_1^2z_2^2$ & 3 & $\displaystyle\frac{w^2}{2!}\,(D-\partial_w)^2\,\Otw$ \\
    6 & $(\frac12,-\frac12,\frac12,-\frac12)$ & $z_1^{-1}z_2^{-1}$ & 2 & $\displaystyle\frac{1}{w}\,(D-\partial_w)\,\big[w^2\,\Otw\big]$ \\
    7 & $(\frac12,-\frac12,\frac12,-\frac12)$ & $z_1^2z_2^2$ & 2 & $\displaystyle w^2\,(D-\partial_w)\,\big[w^{-1}\,\Otw\big]$ \\ \hline
    8 & $(1,-1,-\frac12,\frac12)$ & $z_2^3$ & 1 & $-\Otw$ \\
    9 & $(1,-1,-\frac12,\frac12)$ & $z_1^{-1}z_2^{2}$ & 1 & $+\Otw$ \\
    10 & $(-\frac12,\frac12,1,-1)$ & $z_1^3$ & 1 & $-\Otw$ \\
    11 & $(-\frac12,\frac12,1,-1)$ & $z_1^{2}z_2^{-1}$ & 1 & $+\Otw$
  \end{tabular}
  \caption{Summary of the UV cases.}
  \label{tab:UVcases}
\end{table}

Notice that most of our discussion was purely kinematical. Once the variables $w$ and $\epsilon$ are defined, taking the residue is a simple algebraic problem on the remaining form. Thus, we can carry over the full previous discussion by recognizing that for any double BCFW bridge, the respective OSD will have the following form
\begin{equation}
  \Omega=z_1^{a}z_2^{b}\,\dd z_1\,\dd z_2\;\Omega_2(z_1, z_2) \,,
  \label{eq:form-ab}
\end{equation}
where the exponents $a$ and $b$ are determined by the helicities of the particles running in the internal legs. Helicity conservation determines that $h_3=h_2+\frac{1}{2}(b-a)$ and $h_4 = h_1 - \frac{1}{2}(b-a)$ and thus given the helicities of the external legs and the types of bridges, we can define 
\begin{equation}
  \Omega=\frac{\dd\epsilon}{\epsilon^{m}}\;\frac{w^{a}\,\dd w}{(w-\epsilon)^{a+2}}\;\Omega_2(\ell_3,\ell_4)\,,\qquad
  m=2\,(h_1-h_2)-(b-a)\,.
  \label{eq:form-ab-ew}
\end{equation}
Now, the UV pole has order $m$. For example, in the case where $a=b$, $m = 2(h_1-h_2)$ for any particle in the loop. Moreover, as noticed in the gluon case,  in the $\epsilon \to 0$ limit, the kinematics correspond to that of a twisted BCFW bridge with a shift parameter $c = 1/w$. Define 
\begin{equation}
	\Otw = w^{-m-1} dw \Omega_2 |_{\epsilon=0} \, ,
\end{equation}
then
\begin{equation}
	\Omega = \frac{\dd \epsilon}{\epsilon^m} w^a (w-\epsilon)^{m-1-a} e^{\epsilon (D - \partial_w)}\Otw \, . 
\end{equation}
The UV residue is, as before, computed as the action of $D-\partial_w$ on the twisted form as
\begin{equation}
	\mathcal{R}_{\text{UV}} \Omega = \frac{w^a}{(m-1)!}(D-\partial_w)^{m-1} \left[ w^{m-1-a} \Otw \right] \, .
\end{equation}
As an application, in the table \eqref{tab:UVcases} we present all possible UV residues of QCD diagrams. For the sake of conciseness, we present the corresponding diagrams in appendix \ref{app:UVDiags} - they are labeled by the number of the respective row. Notice that from rows $8$ to $11$ we can see precisely how the simple poles from the single quark pair diagrams in \eqref{eq:1FermPairUV} turn into simple twists in the respective UV residues of the bigger on-shell form $\Omega$.

Notice that all derivative operators are of degree at most 3. This means that in computing new leading singularities via residues of these higher-dimensional forms, the expressions that we get will not be linear combinations of lower loop diagrams. This simple fact is at the origin of the exploding complexity of QCD loop amplitudes, both at maximal weight and below as these on-shell forms also serve as input for those respective cuts.

\section{All-loop leading singularities and Saturation}
\label{sec:allloop}

We now turn to the last part of the paper, where we will take a first look at the structure of on-shell diagrams, and consequently leading singularities, when the number of loops $L$ becomes very large.

 At any fixed loop order $L$, to obtain the full set of leading singularities, we need to first consider all possible cut topologies. Naively, this classification gets increasingly more cumbersome the higher we go in multiplicity and loop order. However, in Yang-Mills quite remarkably because of the remaining square move, only topologies with $L$-helicity cycles can give rise to new leading singularities at that loop order. These, in turn, contribute directly to the respective unitarity cuts, as explained in section \ref{sec:QCDOSD-Grassman}. With this in mind, we will focus on studying on-shell diagrams at $L$ loops with $L$-helicity cycles.  By doing it recursively in the loop order, we will show that for four-point amplitudes, all leading singularities are captured by polynomials of degree at most four. More generally, we find that for certain classes of so called ``generalized ladder'' on-shell diagrams, the set of leading singularities is not only finite but it also admits a closed form expression as a function of $L$. This, in turn, will allow us to meaningfully address the limit as $L \to \infty$, giving us a first insight into QCD amplitudes at high loop orders in the planar limit.

\subsection{All-loop results in YM}

Let us consider on-shell diagrams for four external gluons. In this case, there are only two independent helicity configurations: split MHV ($--++$) and non-split ($-+-+$), with the remaining ones being related by cyclic permutations of the external labels. 

Starting with the top-cell of $G(2,4)$ from equation \eqref{eq:OSDex1}, we have seen before that we can only have helicity cycles in the non-split configuration. These give rise to the two independent leading singularities,
\begin{equation}
\label{eq:pt131loop}
	\text{PT}_{13} u^4 \, , \quad \text{PT}_{13} (1-u)^4 \, , 
\end{equation}  
where $u = \frac{\ab{12}\ab{34}}{\ab{13}\ab{24}}$ is a little group invariant cross-ratio. Note that by factoring out the trivial tree-level Parke-Taylor factor $\text{PT}_{13}$, all one-loop LS are polynomials of degree four in $u$. In fact, more invariantly, we know that, for any MHV diagram, the corresponding on-shell function is holomorphic in the $\lambda$s. Thus, by factoring out the Parke-Taylor factor, we are left with a little-group invariant holomorphic function,
\begin{equation}
	\mathcal{R} = \text{PT}_{ab} f(u_{ij}) \, , \quad \text{with } u_{ij} =  \frac{\ab{ia}\ab{jb}}{\ab{ij}\ab{ab}} \, ,
\label{eq:mhvLSdecomp}
\end{equation} 
where $f(u_{ij})$ is, in general, given by a rational function. What is nontrivial about the result above and we will show that holds at higher loops is that, by appropriately choosing the set of cross-ratios, $f$ is always a polynomial of a fixed degree! We already saw instances of this phenomenon in section \ref{sec:polesatinf} and in earlier work \cite{Carrolo:2025agz}. 

More concretely, we will prove the following statement:
\begin{center}
    \textit{
    For any four-particle leading singularity in the planar limit, the corresponding $f(u_{ij})$ is a polynomial of degree at most four in $u\equiv u_{24}$ for $(-+-+)$ and at most three in $\bar{u}=1/u$ for $(--++)$.} 
\end{center} 
Trivially then, because the set of polynomials of fixed degree forms a finite-dimensional space, any basis of such polynomials spans all-loop leading singularities. A particularly natural basis is then one obtained from a loop-by-loop analysis. We show this in what follows.

\subsubsection*{Proof of saturation} 

Consider the prefactors of equation \eqref{eq:pt131loop}. As discussed before, we want to see the action of the helicity-changing bridges. Since both of the expressions are polynomials of $u$, it is useful to see how these bridges act on the individual monomials,
\begin{equation}
	\text{PT}_{13} u^k \xrightarrow{\langle 2,3 ] \text{ shift}} \Omega_{k} = \frac{dz}{z} z^4  \frac{\ab{13}^{4-k} (\ab{12} - z \ab{13})^{k-1} \ab{34}^{k-1}}{(\ab{24}- z \ab{34})^k \ab{23} \ab{41}} \, ,
\end{equation}
with $k \in \{ 0, \dots, 4\}$. Now, if we perform a change of variables $z=t\,\frac{\ab{24}}{\ab{34}}$ to get rid of the little group weight in $z$, we get the following one-form
\begin{equation}
\label{eq:1formshift}
	\Omega_k = \frac{t^3 dt}{(1-t)^k} \text{PT}_{12} \left[ \bar{u}^{4-k} (1 - t \bar{u})^{k-1} \right] \, , 
\end{equation}
with 
\begin{equation}
	\bar{u} = \frac{1}{u} = \frac{\ab{13}\ab{24}}{\ab{12}\ab{34}} \, ,
	\label{eq:uDef}
\end{equation}
the natural cross-ratio of the $--++$ configuration. In this form, it is clear that for $k\geq 1$ any residue of the form yields a polynomial of degree at most $4-k + k -1 = 3$ in $\bar{u}$. For $k=0$, this is a BCFW shift on $\text{PT}_{13}$, which, by bubble deletion is $\text{PT}_{12}$ on all residues. Explicitly, we can take the form above for $k=0$ and rescale $t \rightarrow t/\bar{u}$ to get 
\begin{equation}
	\Omega_{0} = \frac{t^3 dt}{(1-t)} \text{PT}_{12} \, ,
\end{equation}
where the kinematic part $\text{PT}_{12}$ has trivially factorized. We conclude that 
\begin{equation}
	\text{PT}_{13} \mathcal{P}_4(u) \xrightarrow{\langle 2,3] \text{ shift}} \text{PT}_{12} \mathcal{P}^\prime_3 (\bar{u}) \, ,  
\end{equation}
where $\mathcal{P}_i$ and $\mathcal{P}^\prime_i$ are different polynomials of degree $i$. Now, to see how the other possible bridges act on polynomials, we note that these can be obtained from the one above by simple relabelings. For example, the shift $\langle 4,3]$ is obtained from $\langle 2,3]$ by $2\leftrightarrow4$.Under this transformation,
\begin{equation}
	u \rightarrow 1-u \, , \qquad \bar{u} \rightarrow \frac{1}{1-u} = \frac{\ab{13}\ab{24}}{\ab{14}\ab{23}} \, , \qquad \text{PT}_{12} \rightarrow \text{PT}_{14} \, ,
\end{equation}
and since the space of quartic polynomials in $u$ is invariant under $u\rightarrow 1-u$, the $\langle 4,3]$ shift maps $\text{PT}_{13}\,\mathcal{P}_4(u)$ to $\text{PT}_{14}\,\mathcal{P}_3\big(\tfrac{1}{1-u}\big)$, the split configuration with its natural cross-ratio. This shows that the equation above holds for \textbf{any shift}. 

To prove that these operations close on this space, we look at the reverse bridge acting on the split helicity polynomials,
\begin{equation}
	\text{PT}_{12} \bar{u}^k \xrightarrow{\langle 3,2] \text{ shift}} \overline{\Omega}_k = \frac{dz}{z} z^4 \frac{\ab{12}^{3-k} (\ab{13} - z \ab{12})^{k} \ab{24}^k}{(\ab{34} - z\ab{24})^{k+1} \ab{23}\ab{41}} \, ,
\end{equation} 
again changing variables to $z = t \frac{\ab{34}}{\ab{24}}$, we get
\begin{equation}
	\overline{\Omega}_k = \frac{t^3 dt}{(1-t)^{k+1}}\text{PT}_{13} [ u^{4-k} (1-tu)^k] \, ,
\end{equation}
which yields back a polynomial of degree at most four in $u$ for any $k=0,\dots,3$. The only other helicity-changing shift of the split configuration is $\langle 4,1]$, related to this one by $1\leftrightarrow2$, $3\leftrightarrow4$, which leaves $u$ invariant and gives $\text{PT}_{24}\,\mathcal{P}_4(u)$. 

Since all possible BCFW bridges map the two spaces as 
\begin{equation}
	\text{PT}_{13} \mathcal{P}_4(u) \xrightarrow{ \text{any shift}} \text{PT}_{12} \mathcal{P}_3(\bar{u}) \xrightarrow{\text{any shift}}  \text{PT}_{13} \mathcal{P}_4(u) \, ,
	\label{eq:closureBridges}
\end{equation}
we conclude that all four-gluon leading singularities saturate and belong to the space of polynomials of degree at most four in the corresponding cross-ratio, and hence we have concluded our proof. 

This proof reveals many simplifying features which we want to comment on. First, we have found that in the channel where $k$ and $l$ have positive helicity, the LS blows up when $\ab{kl} \rightarrow 0$, which cannot\footnote{In the split helicity sector, this is an allowed simple pole of the full amplitude. The fact that these prefactors increase the degree of the pole has to be canceled by both the accompanying function, see \cite{Carrolo:2026qpu}, and the lower weight contributions of the full amplitude.} be a pole of the full amplitude. In fact, at one loop it was shown that part of the purpose in life of lower weight terms is to cancel this divergent behavior, cf. \cite{Bern:1994zx}. Therefore, in studying these prefactors, which naively only know about maximal weight, we are extracting direct information on the structure of lower weight terms of the full amplitude. 

Second, part of the reason that this proof worked so simply was due to the on-shell diagrams being split according to the parity of the loop order. Namely, for odd loop orders, we only get cyclic diagrams for $(-+-+)$, whereas for even loop orders, we only get diagrams for $--++$. This is not the case for higher point cases and is one of the reasons for why this simplest version of saturation fails at higher multiplicity.

Finally, having established that the prefactors belong to a finite-dimensional space, it is natural to define a basis in terms of which all leading singularities can be expressed. Note that this is especially simple as the polynomials we get from taking residues have integer coefficients.

\subsubsection*{Basis of Leading singularities}

For non-split MHV, our basis consists only of ladder diagrams whose expressions are $\{PT_{13}, \mathcal{R}^{(1)}(u), \mathcal{R}^{(1)}(1-u),\mathcal{R}^{(3)}(u), \mathcal{R}^{(3)}(1-u)\}$ and correspond to the following diagrams
\begin{equation}
\begin{aligned}
	 \text{PT}_{13} &= \vcenter{\hbox{\begin{tikzpicture}[scale=0.8]
  \coordinate (p1) at (-0.6, 0.6);
  \coordinate (p2) at ( 0.6, 0.6);
  \coordinate (p3) at ( 0.6,-0.6);
  \coordinate (p4) at (-0.6,-0.6);

  \coordinate (p1aux) at ($(p1)+(135:1)$);
  \coordinate (p2aux) at ($(p2)+(45:1)$);
  \coordinate (p3aux) at ($(p3)+(-45:1)$);
  \coordinate (p4aux) at ($(p4)+(-135:1)$);

  \draw[very thick] (p1)--(p2);
  \draw[very thick] (p2)--(p3);
  \draw[very thick] (p3)--(p4);
  \draw[very thick] (p4)--(p1);

  \draw[very thick,rarrow] (p1aux)--(p1);
  \draw[very thick,larrow] (p2aux)--(p2);
  \draw[very thick,rarrow] (p3aux)--(p3);
  \draw[very thick,larrow] (p4aux)--(p4);

  \draw[fill=white, thick]       (p1) circle (0.2);
  \draw[fill, thick] (p2) circle (0.2);
  \draw[fill=white, thick]       (p3) circle (0.2);
  \draw[fill, thick] (p4) circle (0.2);


  \node at ($(p1aux)+(135:0.35)$) {$1$};
  \node at ($(p2aux)+(45:0.35)$) {$2$};
  \node at ($(p3aux)+(-45:0.35)$) {$3$};
  \node at ($(p4aux)+(-135:0.35)$) {$4$};
\end{tikzpicture}}} \, , \quad 
\mathcal{R}^{(1)}(u) = \vcenter{\hbox{\begin{tikzpicture}[scale=0.8]
  \coordinate (p1) at (-0.6, 0.6);
  \coordinate (p2) at ( 0.6, 0.6);
  \coordinate (p3) at ( 0.6,-0.6);
  \coordinate (p4) at (-0.6,-0.6);

  \coordinate (p1aux) at ($(p1)+(135:1)$);
  \coordinate (p2aux) at ($(p2)+(45:1)$);
  \coordinate (p3aux) at ($(p3)+(-45:1)$);
  \coordinate (p4aux) at ($(p4)+(-135:1)$);

  \draw[very thick,larrow] (p1)--(p2);
  \draw[very thick,larrow] (p2)--(p3);
  \draw[very thick,larrow] (p3)--(p4);
  \draw[very thick,larrow] (p4)--(p1);

  \draw[very thick,rarrow] (p1aux)--(p1);
  \draw[very thick,larrow] (p2aux)--(p2);
  \draw[very thick,rarrow] (p3aux)--(p3);
  \draw[very thick,larrow] (p4aux)--(p4);

  \draw[fill, thick]       (p1) circle (0.2);
  \draw[fill=white, thick] (p2) circle (0.2);
  \draw[fill, thick]       (p3) circle (0.2);
  \draw[fill=white, thick] (p4) circle (0.2);


  \node at ($(p1aux)+(135:0.35)$) {$1$};
  \node at ($(p2aux)+(45:0.35)$) {$2$};
  \node at ($(p3aux)+(-45:0.35)$) {$3$};
  \node at ($(p4aux)+(-135:0.35)$) {$4$};
\end{tikzpicture}}} = \text{PT}_{13} u^4 \\
 \mathcal{R}^{(3)}(u) &= \vcenter{\hbox{\begin{tikzpicture}[scale=0.8]
  \coordinate (p1) at (-1.8, 0.6);
  \coordinate (p2) at (-0.6, 0.6);
  \coordinate (p3) at ( 0.6, 0.6);
  \coordinate (p4) at ( 1.8, 0.6);
  \coordinate (p5) at (-1.8,-0.6);
  \coordinate (p6) at (-0.6,-0.6);
  \coordinate (p7) at ( 0.6,-0.6);
  \coordinate (p8) at ( 1.8,-0.6);

  \coordinate (p1aux) at ($(p1)+(135:1)$);
  \coordinate (p4aux) at ($(p4)+(45:1)$);
  \coordinate (p8aux) at ($(p8)+(-45:1)$);
  \coordinate (p5aux) at ($(p5)+(-135:1)$);

  \draw[very thick, intLarrow] (p1) -- (p2);
  \draw[very thick, intRarrow] (p2) -- (p3);
  \draw[very thick, intLarrow] (p3) -- (p4);
  \draw[very thick, intRarrow] (p5) -- (p6);
  \draw[very thick, intLarrow] (p6) -- (p7);
  \draw[very thick, intRarrow] (p7) -- (p8);
  \draw[very thick, intRarrow] (p1) -- (p5);
  \draw[very thick, intLarrow] (p2) -- (p6);
  \draw[very thick, intRarrow] (p3) -- (p7);
  \draw[very thick, intLarrow] (p4) -- (p8);

  \draw[very thick, extLarrow] (p1) -- (p1aux);
  \draw[very thick, extRarrow] (p4) -- (p4aux);
  \draw[very thick, extLarrow] (p8) -- (p8aux);
  \draw[very thick, extRarrow] (p5) -- (p5aux);

  \draw[fill, thick] (p1) circle (0.2);
  \draw[fill=white, thick] (p2) circle (0.2);
  \draw[fill, thick] (p3) circle (0.2);
  \draw[fill=white, thick] (p4) circle (0.2);
  \draw[fill=white, thick] (p5) circle (0.2);
  \draw[fill, thick] (p6) circle (0.2);
  \draw[fill=white, thick] (p7) circle (0.2);
  \draw[fill, thick] (p8) circle (0.2);

  \node at ( 0.0,0) {$\infty$};
  \node at ( 1.2,0) {$\infty$};

  \node at ($(p1aux)+(135:0.35)$) {$1$};
  \node at ($(p4aux)+(45:0.35)$) {$2$};
  \node at ($(p8aux)+(-45:0.35)$) {$3$};
  \node at ($(p5aux)+(-135:0.35)$) {$4$};
\end{tikzpicture}}} 
= \text{PT}_{13}(-20u+150u^2-276u^3 + 147u^4)
\end{aligned}
\label{eq:nsladders}
\end{equation}
while the remaining two are obtained from relabeling $2\leftrightarrow 4$. For split MHV instead, we also need a contribution from a non-ladder diagram. The basis is $\{\text{PT}_{12}, \mathcal{R}^{(2)}, \mathcal{R}^{(4,1)}, \mathcal{R}^{(4,2)}\}$, whose respective diagrams are 
\begin{equation}
	 \mathcal{R}^{(2)} = \vcenter{\hbox{\begin{tikzpicture}[scale=0.8]
    \coordinate (p1) at (-1.2, 0.6);
    \coordinate (p2) at ( 0.0, 0.6);
    \coordinate (p3) at ( 1.2, 0.6);
    \coordinate (p4) at (-1.2,-0.6);
    \coordinate (p5) at ( 0.0,-0.6);
    \coordinate (p6) at ( 1.2,-0.6);

    \coordinate (p1aux) at ($(p1)+(135:1)$);
    \coordinate (p3aux) at ($(p3)+(45:1)$);
    \coordinate (p6aux) at ($(p6)+(-45:1)$);
    \coordinate (p4aux) at ($(p4)+(-135:1)$);

    \draw[very thick, intLarrow] (p1) to (p2);
    \draw[very thick, intRarrow] (p2) to (p3);
    \draw[very thick, intRarrow] (p4) to (p5);
    \draw[very thick, intLarrow] (p5) to (p6);
    \draw[very thick, intRarrow] (p1) to (p4);
    \draw[very thick, intLarrow] (p2) to (p5);
    \draw[very thick, intRarrow] (p3) to (p6);

    \draw[very thick, extLarrow] (p1) to (p1aux);
    \draw[very thick, extLarrow] (p3) to (p3aux);
    \draw[very thick, extRarrow] (p6) to (p6aux);
    \draw[very thick, extRarrow] (p4) to (p4aux);

    \draw[fill, thick] (p1) circle (0.2);
    \draw[fill=white, thick] (p2) circle (0.2);
    \draw[fill, thick] (p3) circle (0.2);
    \draw[fill=white, thick] (p4) circle (0.2);
    \draw[fill, thick] (p5) circle (0.2);
    \draw[fill=white, thick] (p6) circle (0.2);

    \node at ( 0.6,0) {$\infty$};

    \node at ($(p1aux)+(135:0.3)$) {$1$};
    \node at ($(p3aux)+(45:0.3)$) {$2$};
    \node at ($(p6aux)+(-45:0.3)$) {$3$};
    \node at ($(p4aux)+(-135:0.3)$) {$4$};
  \end{tikzpicture}}} = \text{PT}_{12} (1 - 12 \bar{u} + 30 \bar{u}^2 - 20 \bar{u}^3) \, ,
\end{equation}
\begin{equation}
	\mathcal{R}^{(4,1)} = \vcenter{\hbox{\begin{tikzpicture}[scale=0.8]
  \coordinate (p1)  at (-2.4, 0.6);
  \coordinate (p2)  at (-1.2, 0.6);
  \coordinate (p3)  at ( 0.0, 0.6);
  \coordinate (p4)  at ( 1.2, 0.6);
  \coordinate (p5)  at ( 2.4, 0.6);
  \coordinate (p6)  at (-2.4,-0.6);
  \coordinate (p7)  at (-1.2,-0.6);
  \coordinate (p8)  at ( 0.0,-0.6);
  \coordinate (p9)  at ( 1.2,-0.6);
  \coordinate (p10) at ( 2.4,-0.6);

  \coordinate (p1aux)  at ($(p1)+(135:1)$);
  \coordinate (p5aux)  at ($(p5)+(45:1)$);
  \coordinate (p10aux) at ($(p10)+(-45:1)$);
  \coordinate (p6aux)  at ($(p6)+(-135:1)$);

  \draw[very thick, intLarrow] (p1)--(p2);
  \draw[very thick, intRarrow] (p2)--(p3);
  \draw[very thick, intLarrow] (p3)--(p4);
  \draw[very thick, intRarrow] (p4)--(p5);
  \draw[very thick, intRarrow] (p6)--(p7);
  \draw[very thick, intLarrow] (p7)--(p8);
  \draw[very thick, intRarrow] (p8)--(p9);
  \draw[very thick, intLarrow] (p9)--(p10);
  \draw[very thick, intRarrow] (p1)--(p6);
  \draw[very thick, intLarrow] (p2)--(p7);
  \draw[very thick, intRarrow] (p3)--(p8);
  \draw[very thick, intLarrow] (p4)--(p9);
  \draw[very thick, intRarrow] (p5)--(p10);

  \draw[very thick, extLarrow] (p1)--(p1aux);
  \draw[very thick, extLarrow] (p5)--(p5aux);
  \draw[very thick, extRarrow] (p10)--(p10aux);
  \draw[very thick, extRarrow] (p6)--(p6aux);

  \draw[fill, thick]       (p1)  circle (0.2);
  \draw[fill=white, thick] (p2)  circle (0.2);
  \draw[fill, thick]       (p3)  circle (0.2);
  \draw[fill=white, thick] (p4)  circle (0.2);
  \draw[fill, thick]       (p5)  circle (0.2);
  \draw[fill=white, thick] (p6)  circle (0.2);
  \draw[fill, thick]       (p7)  circle (0.2);
  \draw[fill=white, thick] (p8)  circle (0.2);
  \draw[fill, thick]       (p9)  circle (0.2);
  \draw[fill=white, thick] (p10) circle (0.2);

  \node at (-0.6,0) {$\infty$};
  \node at ( 0.6,0) {$\infty$};
  \node at ( 1.8,0) {$\infty$};

  \node at ($(p1aux)+(135:0.35)$) {$1$};
  \node at ($(p5aux)+(45:0.35)$) {$2$};
  \node at ($(p10aux)+(-45:0.35)$) {$3$};
  \node at ($(p6aux)+(-135:0.35)$) {$4$};
\end{tikzpicture}}} 
	=\text{PT}_{12}(760 \bar{u}^3-1548 \bar{u}^2 +936 \bar{u}-147) \, ,
\end{equation}

\begin{equation}
\mathcal{R}^{(4,2)} =
\vcenter{\hbox{\begin{tikzpicture}[scale=0.8]
  \coordinate (p1) at (-1.8, 0.6);
  \coordinate (p2) at (-0.6, 0.6);
  \coordinate (p3) at ( 0.6, 0.6);
  \coordinate (p4) at ( 1.8, 0.6);
  \coordinate (p5) at (-1.8,-0.6);
  \coordinate (p6) at (-0.6,-0.6);
  \coordinate (p7) at ( 0.6,-0.6);
  \coordinate (p8) at ( 1.8,-0.6);

  \coordinate (p9)  at (-1.8,-1.8);
  \coordinate (p10) at ( 1.8,-1.8);

  \coordinate (p1aux)  at ($(p1)+(135:1)$);
  \coordinate (p4aux)  at ($(p4)+(45:1)$);
  \coordinate (p10aux) at ($(p10)+(-45:1)$);
  \coordinate (p9aux)  at ($(p9)+(-135:1)$);

  \draw[very thick, green!60!black, intLarrow] (p1)--(p2);
  \draw[very thick, intRarrow]                 (p2)--(p3);
  \draw[very thick, green!60!black, intLarrow] (p3)--(p4);
  \draw[very thick, intRarrow]                 (p5)--(p6);
  \draw[very thick, green!60!black, intLarrow] (p6)--(p7);
  \draw[very thick, intRarrow]                 (p7)--(p8);
  \draw[very thick, green!60!black, intRarrow] (p1)--(p5);
  \draw[very thick, green!60!black, intLarrow] (p2)--(p6);
  \draw[very thick, green!60!black, intRarrow] (p3)--(p7);
  \draw[very thick, green!60!black, intLarrow] (p4)--(p8);
  \draw[very thick, green!60!black, intRarrow] (p5)--(p9);
  \draw[very thick, green!60!black, intLarrow] (p8)--(p10);
  \draw[very thick, green!60!black, intRarrow] (p9)--(p10);

  \draw[very thick, extLarrow] (p1)--(p1aux);
  \draw[very thick, extRarrow] (p4)--(p4aux);
  \draw[very thick, extRarrow] (p10)--(p10aux);
  \draw[very thick, extLarrow] (p9)--(p9aux);

  \draw[fill, thick]       (p1)  circle (0.2);
  \draw[fill=white, thick] (p2)  circle (0.2);
  \draw[fill, thick]       (p3)  circle (0.2);
  \draw[fill=white, thick] (p4)  circle (0.2);
  \draw[fill=white, thick] (p5)  circle (0.2);
  \draw[fill, thick]       (p6)  circle (0.2);
  \draw[fill=white, thick] (p7)  circle (0.2);
  \draw[fill, thick]       (p8)  circle (0.2);
  \draw[fill, thick]       (p9)  circle (0.2);
  \draw[fill=white, thick] (p10) circle (0.2);

  \node at ( 0.0, 0.0) {$\infty$};
  \node at ( 1.2, 0.0) {$\infty$};
  \node[green!60!black] at ( 0.0,-1.2) {$\infty$};

  \node at ($(p1aux)+(135:0.35)$) {$1$};
  \node at ($(p4aux)+(45:0.35)$) {$4$};
  \node at ($(p10aux)+(-45:0.35)$) {$3$};
  \node at ($(p9aux)+(-135:0.35)$) {$2$};
\end{tikzpicture}}}
= \text{PT}_{12}\bigl(-596\bar{u}^{3}+1278\bar{u}^{2}-828\bar{u}+146\bigr) \, , 
\end{equation}
where we highlighted the non-trivial cycle in green for clarity. Then, with these, any leading singularity at higher loops is simply given by a linear combination of these elements. Having established this in Yang-Mills, we will now show how it generalizes to QCD.

\subsection{All-loop results in QCD}

In the previous section, the classification of on-shell diagrams for YM was especially simple because the only non-trivial shifts were those that gave rise to more helicity cycles. For QCD, however, we have to be more careful since, already at one loop, we have different prefactors coming from both cyclic and acyclic diagrams. Despite this, it turns out that the classification of fermion leading singularities is still simple in the planar limit and trivially follows from the discussion above. In that limit, there are only two ways in which a fermion line can run through the graph according to two types of diagrams,
\begin{equation}
\begin{aligned}
\text{Type I: } \quad
  \vcenter{\hbox{\begin{tikzpicture}[scale=0.8]
    \coordinate (t1) at (0,0.6);    \coordinate (b1) at (0,-0.6);
    \coordinate (t2) at (1.2,0.6);  \coordinate (b2) at (1.2,-0.6);
    \coordinate (t3) at (3.6,0.6);  \coordinate (b3) at (3.6,-0.6);
    \coordinate (t4) at (4.8,0.6);  \coordinate (b4) at (4.8,-0.6);
    \coordinate (t1aux) at ($(t1)+(135:1)$);
    \coordinate (t4aux) at ($(t4)+(45:1)$);
    \coordinate (b4aux) at ($(b4)+(-45:1)$);
    \coordinate (b1aux) at ($(b1)+(-135:1)$);
    \draw[very thick, blue, intLarrow] (t1)--(b1);
    \draw[very thick] (t1)--(t2)--(1.95,0.6);
    \draw[very thick] (2.85,0.6)--(t3)--(t4);
    \draw[very thick] (b1)--(b2)--(1.95,-0.6);
    \draw[very thick] (2.85,-0.6)--(b3)--(b4);
    \draw[very thick] (t2)--(b2);
    \draw[very thick] (t3)--(b3);
    \draw[very thick] (t4)--(b4);
    \node at (2.4,0.6) {$\cdots$};
    \node at (2.4,-0.6) {$\cdots$};
    \draw[very thick, blue, extRarrow] (t1)--(t1aux);
    \draw[very thick, blue, extLarrow] (b1)--(b1aux);
    \draw[very thick] (t4)--(t4aux);
    \draw[very thick] (b4)--(b4aux);
    \draw[fill=white, thick] (t1) circle (0.2);
    \draw[fill, thick] (b1) circle (0.2);
    \draw[fill, thick] (t2) circle (0.2);
    \draw[fill=white, thick] (b2) circle (0.2);
    \draw[fill=white, thick] (t3) circle (0.2);
    \draw[fill, thick] (b3) circle (0.2);
    \draw[fill, thick] (t4) circle (0.2);
    \draw[fill=white, thick] (b4) circle (0.2);
    \node at ($(t1)+(135:1.35)$) {$1$};
    \node at ($(t4)+(45:1.35)$) {$2$};
    \node at ($(b4)+(-45:1.35)$) {$3$};
    \node at ($(b1)+(-135:1.35)$) {$4$};
  \end{tikzpicture}}} \, .  \\
  \text{Type II: } \quad
	\vcenter{\hbox{
  \begin{tikzpicture}[scale=0.8]
    \coordinate (t1) at (0,0.6);    \coordinate (b1) at (0,-0.6);
    \coordinate (t2) at (1.2,0.6);  \coordinate (b2) at (1.2,-0.6);
    \coordinate (t3) at (3.6,0.6);  \coordinate (b3) at (3.6,-0.6);
    \coordinate (t4) at (4.8,0.6);  \coordinate (b4) at (4.8,-0.6);
    \coordinate (t1aux) at ($(t1)+(135:1)$);
    \coordinate (t4aux) at ($(t4)+(45:1)$);
    \coordinate (b4aux) at ($(b4)+(-45:1)$);
    \coordinate (b1aux) at ($(b1)+(-135:1)$);
    \draw[very thick, blue, intRarrow] (t1)--(t2);
    \draw[very thick, blue, decoration={markings,mark=at position 0.9 with {\arrow{latex}}},postaction={decorate}] (t2)--(1.95,0.6);
    \draw[very thick, blue, intRarrow] (2.85,0.6)--(t3);
    \draw[very thick, blue, intRarrow] (t3)--(t4);
    \draw[very thick] (b1)--(b2)--(1.95,-0.6);
    \draw[very thick] (2.85,-0.6)--(b3)--(b4);
    \draw[very thick] (t1)--(b1);
    \draw[very thick] (t2)--(b2);
    \draw[very thick] (t3)--(b3);
    \draw[very thick] (t4)--(b4);
    \node at (2.4,0.6) {$\cdots$};
    \node at (2.4,-0.6) {$\cdots$};
    \draw[very thick, blue, extLarrow] (t1)--(t1aux);
    \draw[very thick, blue, extRarrow] (t4)--(t4aux);
    \draw[very thick] (b4)--(b4aux);
    \draw[very thick] (b1)--(b1aux);
    \draw[fill, thick] (t1) circle (0.2);
    \draw[fill=white, thick] (b1) circle (0.2);
    \draw[fill=white, thick] (t2) circle (0.2);
    \draw[fill, thick] (b2) circle (0.2);
    \draw[fill, thick] (t3) circle (0.2);
    \draw[fill=white, thick] (b3) circle (0.2);
    \draw[fill=white, thick] (t4) circle (0.2);
    \draw[fill, thick] (b4) circle (0.2);
    \node at ($(t1)+(135:1.35)$) {$1$};
    \node at ($(t4)+(45:1.35)$) {$2$};
    \node at ($(b4)+(-45:1.35)$) {$3$};
    \node at ($(b1)+(-135:1.35)$) {$4$};
  \end{tikzpicture}}} \, , 
\end{aligned}
\end{equation}
where the coloring of the vertices is merely for illustration purposes. These may then be glued into more complicated gluon diagrams that we now know always reduce to the form $\mathcal{A}_{\text{tree}} \times \mathcal{P}_i(u)$.

Starting with type I, it is clear that these correspond to attaching a fermion BCFW bridge to the gluon ladders. As seen in Eq.\eqref{eq:fermionbcfw}, there are two possible shifts, but the only one that yields something besides the tree-level amplitude\footnote{To see why this is the case just amounts to a repeated application of the UV residue operation in row 10 of table \eqref{tab:UVcases} or the diagrammatic version in appendix \ref{app:UVDiags}.} is
\begin{equation}
  \mathcal{R}^{(I)} =
 \vcenter{\hbox{ \begin{tikzpicture}[scale=0.8]
    \coordinate (t1) at (-0.6,0.6); \coordinate (b1) at (-0.6,-0.6);
    \coordinate (t2) at (1.2,0.6);  \coordinate (b2) at (1.2,-0.6);
    \coordinate (t3) at (3.6,0.6);  \coordinate (b3) at (3.6,-0.6);
    \coordinate (t1aux) at ($(t1)+(135:1)$);
    \coordinate (t3aux) at ($(t3)+(45:1)$);
    \coordinate (b3aux) at ($(b3)+(-45:1)$);
    \coordinate (b1aux) at ($(b1)+(-135:1)$);
    \draw[very thick, blue, intRarrow] (b1)--(t1);
    \draw[very thick, intRarrow] (t1)--(t2);
    \draw[very thick] (t2)--(1.95,0.6);
    \draw[very thick, decoration={markings,mark=at position 0.5 with {\arrow{latex}}},postaction={decorate}] (b2)--(b1);
    \draw[very thick] (b2)--(1.95,-0.6);
    \draw[very thick] (2.85,0.6)--(t3);
    \draw[very thick] (2.85,-0.6)--(b3);
    \draw[very thick] (t2)--(b2);
    \draw[very thick] (t3)--(b3);
    \node at (2.4,0) {$\cdots$};
    \draw[very thick, blue, extRarrow] (t1)--(t1aux);
    \draw[very thick, blue, extLarrow] (b1)--(b1aux);
    \draw[very thick] (t3)--(t3aux);
    \draw[very thick] (b3)--(b3aux);
    \draw[thick, dashed] (0,1.1)--(0,-1.1);
    \draw[thick, decorate, decoration={brace, mirror, amplitude=6pt}] (0,-1.95)--(4.3,-1.95);
    \node at (2.15,-2.6) {$\mathcal{L}$};
    \draw[fill=white, thick] (t1) circle (0.2);
    \draw[fill, thick] (b1) circle (0.2);
    \draw[fill=white, thick] (t2) circle (0.2);
    \draw[fill=white, thick] (b2) circle (0.2);
    \draw[fill=white, thick] (t3) circle (0.2);
    \draw[fill=white, thick] (b3) circle (0.2);
    \node[blue] at (-1,0) {$z$};
    \node at ($(t1)+(135:1.35)$) {$1$};
    \node at ($(t3)+(45:1.35)$) {$2$};
    \node at ($(b3)+(-45:1.35)$) {$3$};
    \node at ($(b1)+(-135:1.35)$) {$4$};
  \end{tikzpicture}}} = dz z^2 \mathcal{L}(\lambda_4 \to \lambda_4 - z \lambda_1  ) \, .
\end{equation}
Using this, we can show that in both helicity sectors, the leading singularity is always given by the respective tree-level fermion-gluon amplitude times a polynomial of degree at most 3 in the respective cross-ratio. For example, for split helicity, the one-form above can be brought to the following form under a change of variables,
\begin{equation}
	\mathcal{R}^{(I)}_{s} = \mathcal{A}_q (1^{+1/2},+,-,4^{-1/2}) [\bar{u}^{3-k}(1-t \bar{u})^{k-1}]\frac{t^2 dt}{(1-t)^k} \, .
    \label{eq:FermSplitBridge}
\end{equation}
Now, as before, we can trivially see that any residue yields a polynomial of degree at most 2 in $\bar{u}$, with again $\bar{u}= \frac{1}{u} = \frac{\ab{13}\ab{24}}{\ab{12}\ab{34}}$. For the non-split helicity configuration, the form is
\begin{equation}
	\mathcal{R}^{(I)}_{\text{ns}} = \mathcal{A}_q(1^{+1/2},2^-,3^+,4^{-1/2})[u^{3-k}(1-tu)^k]\frac{t^2 dt}{(1-t)^{k+1}} \, ,
\end{equation}
and thus the bound on the polynomial degree in $u$ in this case is $3$. This proves that the ladder type-I diagrams above saturate exactly as it happened for gluons but with a one-lower degree polynomial. Furthermore, note that this analysis is more broadly applicable to gluing the bridge above to \textbf{any} gluon leading singularity as in writing the equations above, we have used the generic form $\text{PT}_{ij} u^k$.

Finally, it is easy to see that the diagrams of type-II all consist of repeated application of BCFW bridges with a simple pole at $z=0$. Following our results from the UV operators of section \ref{sec:polesatinf}, all the possible residues we can take are recursively going to be in the span of the one-loop prefactors, and so the type-II diagrams cannot yield any new structures at higher loops. This concludes the proof that any two-fermion leading singularities in the planar limit can be written as 
\begin{equation}
    \mathcal{R}_s \sim \mathcal{A}(-,-1/2,+1/2,+) \mathcal{P}_2(\bar{u}) \, , \text{and }\mathcal{R}_{ns} \sim\mathcal{A}(-,+1/2,-1/2,+) \mathcal{P}_3(u) \, .
\end{equation}

In this proof, we have purposely excluded the cases where, besides having gluon cycles, we also have fermion ones. The reason for this is because fermion cycles do not change the degree of the polynomial accompanying the tree-level amplitude. This can be trivially proved using the methods above. For example, for split helicity, adding a quark loop gives
\begin{equation}
  \text{PT}_{12}\,\bar u^k \longrightarrow
  \text{PT}_{12}\;\frac{t_1^2\,t_2^2\;dt_1\,dt_2}{(1-t_1)^{k+1}\,(1-t_2)^3}\;
  (1-t_2\bar u)^{3-k}\,\big[\bar u(1-t_2)-t_1(1-t_2\bar u)\big]^{k} \, , 
\end{equation}
which is again Parke-Taylor times a polynomial of at most degree three in $\bar{u}$. The same holds true for the non-split sector.

\paragraph{Basis of leading singularities} 

Starting with the split sector, the simplest loop-by-loop basis is given by $\{\mathcal{A}_{\text{tree}}, \mathcal{R}^{(2)}_s, \mathcal{R}^{(4)} \}$, where the latter two LS are given by the following diagrams 
\begin{equation}
\begin{aligned}
	\mathcal{R}^{(2)} &= \vcenter{\hbox{\begin{tikzpicture}[scale=0.8]
  \coordinate (p1) at (-1.2,0.6);
  \coordinate (p2) at (0,0.6);
  \coordinate (p3) at (1.2,0.6);
  \coordinate (p4) at (-1.2,-0.6);
  \coordinate (p5) at (0,-0.6);
  \coordinate (p6) at (1.2,-0.6);

  \coordinate (p1aux) at ($(p1)+(135:1)$);
  \coordinate (p3aux) at ($(p3)+(45:1)$);
  \coordinate (p6aux) at ($(p6)+(-45:1)$);
  \coordinate (p4aux) at ($(p4)+(-135:1)$);

  \draw[very thick, intRarrow] (p1)--(p2);
  \draw[very thick, intRarrow] (p3)--(p2);
  \draw[very thick, intRarrow] (p5)--(p4);
  \draw[very thick, intRarrow] (p5)--(p6);
  \draw[very thick, blue, intRarrow] (p4)--(p1);
  \draw[very thick, intRarrow] (p2)--(p5);
  \draw[very thick, intRarrow] (p6)--(p3);

  \draw[very thick, blue, extRarrow] (p1)--(p1aux);
  \draw[very thick, extRarrow] (p3)--(p3aux);
  \draw[very thick, extLarrow] (p6)--(p6aux);
  \draw[very thick, blue, extLarrow] (p4)--(p4aux);

  \draw[fill=white, thick] (p1) circle (0.2);
  \draw[fill, thick] (p2) circle (0.2);
  \draw[fill=white, thick] (p3) circle (0.2);
  \draw[fill, thick] (p4) circle (0.2);
  \draw[fill=white, thick] (p5) circle (0.2);
  \draw[fill, thick] (p6) circle (0.2);

  \node at ($(p1aux)+(135:0.35)$) {$1$};
  \node at ($(p3aux)+(45:0.35)$) {$2$};
  \node at ($(p6aux)+(-45:0.35)$) {$3$};
  \node at ($(p4aux)+(-135:0.35)$) {$4$};
\end{tikzpicture}}} = \mathcal{A}_{\text{tree}}\left(3-12\bar{u}+10\bar{u}^2\right) \, , \\ 
\mathcal{R}^{(4)} &= \vcenter{\hbox{\begin{tikzpicture}[scale=0.8]
  \coordinate (p1) at (-2.4,0.6);
  \coordinate (p2) at (-1.2,0.6);
  \coordinate (p3) at (0,0.6);
  \coordinate (p4) at (1.2,0.6);
  \coordinate (p5) at (2.4,0.6);
  \coordinate (p6) at (-2.4,-0.6);
  \coordinate (p7) at (-1.2,-0.6);
  \coordinate (p8) at (0,-0.6);
  \coordinate (p9) at (1.2,-0.6);
  \coordinate (p10) at (2.4,-0.6);

  \coordinate (p1aux) at ($(p1)+(135:1)$);
  \coordinate (p5aux) at ($(p5)+(45:1)$);
  \coordinate (p10aux) at ($(p10)+(-45:1)$);
  \coordinate (p6aux) at ($(p6)+(-135:1)$);

  \draw[very thick, intRarrow] (p1)--(p2);
  \draw[very thick, intRarrow] (p3)--(p2);
  \draw[very thick, intRarrow] (p3)--(p4);
  \draw[very thick, intRarrow] (p5)--(p4);
  \draw[very thick, intRarrow] (p7)--(p6);
  \draw[very thick, intRarrow] (p7)--(p8);
  \draw[very thick, intRarrow] (p9)--(p8);
  \draw[very thick, intRarrow] (p9)--(p10);
  \draw[very thick, blue, intRarrow] (p6)--(p1);
  \draw[very thick, intRarrow] (p2)--(p7);
  \draw[very thick, intRarrow] (p8)--(p3);
  \draw[very thick, intRarrow] (p4)--(p9);
  \draw[very thick, intRarrow] (p10)--(p5);

  \draw[very thick, blue, extRarrow] (p1)--(p1aux);
  \draw[very thick, extRarrow] (p5)--(p5aux);
  \draw[very thick, extLarrow] (p10)--(p10aux);
  \draw[very thick, blue, extLarrow] (p6)--(p6aux);

  \draw[fill=white, thick] (p1) circle (0.2);
  \draw[fill, thick] (p2) circle (0.2);
  \draw[fill=white, thick] (p3) circle (0.2);
  \draw[fill, thick] (p4) circle (0.2);
  \draw[fill=white, thick] (p5) circle (0.2);
  \draw[fill, thick] (p6) circle (0.2);
  \draw[fill=white, thick] (p7) circle (0.2);
  \draw[fill, thick] (p8) circle (0.2);
  \draw[fill=white, thick] (p9) circle (0.2);
  \draw[fill, thick] (p10) circle (0.2);

  \node at ($(p1aux)+(135:0.35)$) {$1$};
  \node at ($(p5aux)+(45:0.35)$) {$2$};
  \node at ($(p10aux)+(-45:0.35)$) {$3$};
  \node at ($(p6aux)+(-135:0.35)$) {$4$};
\end{tikzpicture}}} = \mathcal{A}_{\text{tree}}\left(165-408\bar{u}+244\bar{u}^2\right) \, .
\end{aligned}
\end{equation} 

For the non-split sector, the basis is $\{\mathcal{A}_{\text{tree}},\mathcal{A}_{\text{tree}}u^3,\mathcal{R}^{(3)}_{ns},\mathcal{R}^{(5)}_{ns}\}$, where the latter two coefficients correspond to the following OSDs
\begin{equation}
\mathcal{R}^{(3)} = 
\vcenter{\hbox{\begin{tikzpicture}[scale=0.8]
  \coordinate (p1) at (-1.8,0.6);
  \coordinate (p2) at (-0.6,0.6);
  \coordinate (p3) at (0.6,0.6);
  \coordinate (p4) at (1.8,0.6);
  \coordinate (p5) at (-1.8,-0.6);
  \coordinate (p6) at (-0.6,-0.6);
  \coordinate (p7) at (0.6,-0.6);
  \coordinate (p8) at (1.8,-0.6);

  \coordinate (p1aux) at ($(p1)+(135:1)$);
  \coordinate (p4aux) at ($(p4)+(45:1)$);
  \coordinate (p8aux) at ($(p8)+(-45:1)$);
  \coordinate (p5aux) at ($(p5)+(-135:1)$);

  \draw[very thick, intRarrow] (p2)--(p1);
  \draw[very thick, intRarrow] (p2)--(p3);
  \draw[very thick, intRarrow] (p4)--(p3);
  \draw[very thick, intRarrow] (p5)--(p6);
  \draw[very thick, intRarrow] (p7)--(p6);
  \draw[very thick, intRarrow] (p7)--(p8);
  \draw[very thick, blue, intRarrow] (p1)--(p5);
  \draw[very thick, intRarrow] (p6)--(p2);
  \draw[very thick, intRarrow] (p3)--(p7);
  \draw[very thick, intRarrow] (p8)--(p4);

  \draw[very thick, blue, extLarrow] (p1)--(p1aux);
  \draw[very thick, extRarrow] (p4)--(p4aux);
  \draw[very thick, extLarrow] (p8)--(p8aux);
  \draw[very thick, blue, extRarrow] (p5)--(p5aux);

  \draw[fill, thick] (p1) circle (0.2);
  \draw[fill=white, thick] (p2) circle (0.2);
  \draw[fill, thick] (p3) circle (0.2);
  \draw[fill=white, thick] (p4) circle (0.2);
  \draw[fill=white, thick] (p5) circle (0.2);
  \draw[fill, thick] (p6) circle (0.2);
  \draw[fill=white, thick] (p7) circle (0.2);
  \draw[fill, thick] (p8) circle (0.2);

  \node at ($(p1aux)+(135:0.35)$) {$1$};
  \node at ($(p4aux)+(45:0.35)$) {$2$};
  \node at ($(p8aux)+(-45:0.35)$) {$3$};
  \node at ($(p5aux)+(-135:0.35)$) {$4$};
\end{tikzpicture}}} = \mathcal{A}_{\text{tree}}\, u\left(30-84u+55u^2\right) \, ,
\end{equation}
\begin{equation}
\mathcal{R}^{(5)} = 
\vcenter{\hbox{\begin{tikzpicture}[scale=0.8]
  \coordinate (p1) at (-3,0.6);
  \coordinate (p2) at (-1.8,0.6);
  \coordinate (p3) at (-0.6,0.6);
  \coordinate (p4) at (0.6,0.6);
  \coordinate (p5) at (1.8,0.6);
  \coordinate (p6) at (3,0.6);
  \coordinate (p7) at (-3,-0.6);
  \coordinate (p8) at (-1.8,-0.6);
  \coordinate (p9) at (-0.6,-0.6);
  \coordinate (p10) at (0.6,-0.6);
  \coordinate (p11) at (1.8,-0.6);
  \coordinate (p12) at (3,-0.6);

  \coordinate (p1aux) at ($(p1)+(135:1)$);
  \coordinate (p6aux) at ($(p6)+(45:1)$);
  \coordinate (p12aux) at ($(p12)+(-45:1)$);
  \coordinate (p7aux) at ($(p7)+(-135:1)$);

  \draw[very thick, intRarrow] (p2)--(p1);
  \draw[very thick, intRarrow] (p2)--(p3);
  \draw[very thick, intRarrow] (p4)--(p3);
  \draw[very thick, intRarrow] (p4)--(p5);
  \draw[very thick, intRarrow] (p6)--(p5);
  \draw[very thick, intRarrow] (p7)--(p8);
  \draw[very thick, intRarrow] (p9)--(p8);
  \draw[very thick, intRarrow] (p9)--(p10);
  \draw[very thick, intRarrow] (p11)--(p10);
  \draw[very thick, intRarrow] (p11)--(p12);
  \draw[very thick, blue, intRarrow] (p1)--(p7);
  \draw[very thick, intRarrow] (p8)--(p2);
  \draw[very thick, intRarrow] (p3)--(p9);
  \draw[very thick, intRarrow] (p10)--(p4);
  \draw[very thick, intRarrow] (p5)--(p11);
  \draw[very thick, intRarrow] (p12)--(p6);

  \draw[very thick, blue, extLarrow] (p1)--(p1aux);
  \draw[very thick, extRarrow] (p6)--(p6aux);
  \draw[very thick, extLarrow] (p12)--(p12aux);
  \draw[very thick, blue, extRarrow] (p7)--(p7aux);

  \draw[fill, thick] (p1) circle (0.2);
  \draw[fill=white, thick] (p2) circle (0.2);
  \draw[fill, thick] (p3) circle (0.2);
  \draw[fill=white, thick] (p4) circle (0.2);
  \draw[fill, thick] (p5) circle (0.2);
  \draw[fill=white, thick] (p6) circle (0.2);
  \draw[fill=white, thick] (p7) circle (0.2);
  \draw[fill, thick] (p8) circle (0.2);
  \draw[fill=white, thick] (p9) circle (0.2);
  \draw[fill, thick] (p10) circle (0.2);
  \draw[fill=white, thick] (p11) circle (0.2);
  \draw[fill, thick] (p12) circle (0.2);

  \node at ($(p1aux)+(135:0.35)$) {$1$};
  \node at ($(p6aux)+(45:0.35)$) {$2$};
  \node at ($(p12aux)+(-45:0.35)$) {$3$};
  \node at ($(p7aux)+(-135:0.35)$) {$4$};
\end{tikzpicture}}} = \mathcal{A}_{\text{tree}}\, u\left(732-1704u+973u^2\right) \, .
\end{equation}
Thus, in full QCD only ladders suffice as a basis for all-loop leading singularities. In the diagrams above, it is clear that, as it happened for gluon ladders, here too do the coefficients get increasingly bigger as the number of loops grows. This growth can be more easily seen by studying what this recursive operation is on the space of polynomials. This is what we turn to next.

\subsection{Leading singularities as $L \to \infty$}

\begin{figure}[t]
  \centering
  \includegraphics[width=0.6\textwidth]{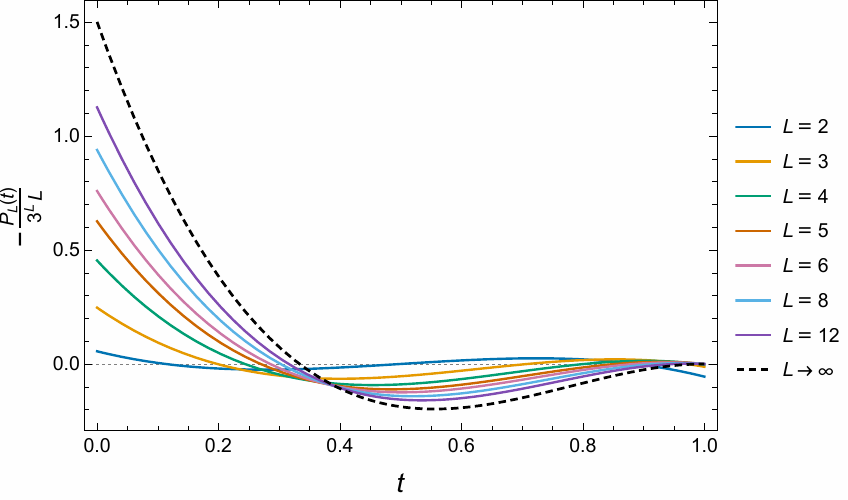}
  \caption{The normalized gluon ladder polynomials' behavior as $L\rightarrow \infty$}
  \label{fig:plotLinfty}
\end{figure}

As emphasized above, even though the leading singularities saturate, it is interesting that at each step they generate different polynomials with somewhat large integer coefficients. In fact, if we focus on the ladder diagrams, it turns out that this growth is captured by an all-loop formula. This is obtained quite simply from how the recursive operation above acts on the space of polynomials accompanying the respective tree-level amplitude. Quite remarkably, from our proof, we see that all ladder leading singularities can be written as 
\begin{equation}
    \mathcal{R}^{(L)} = \begin{cases}
        \text{PT}_{13} u P_L(u) \, , \quad L \text{ odd} \\
        \text{PT}_{12} P_L(\bar{u}) \, , \quad L \text{ even}
    \end{cases} \, ,
\end{equation}
where $P_L$ is a polynomial of degree 3. Crucially, when written in this global helicity-agnostic form, we find, by induction, that both of them can be captured by a \textbf{single} object, 
\begin{equation}
\begin{aligned}
    P_L(t)=&\frac{1}{2}\Big[\,11(L+1)(t-1)^3+7t^3-15t^2+6t+4\,\Big] +   \\ 
    &+\frac{3^{L+1}}{2}\Big[(L+1)(t-1)^2(3t-1)-(t-1)(9t^2-14t+4)\Big] \, ,
\end{aligned}
\end{equation}
where $t$ is $u$ for odd $L$ and $\bar{u}$ for even $L$. Interestingly, despite its complexity at each finite loop order, when $L\to \infty$ the polynomials tend to the much simpler (and factorized!) form
\begin{equation}
	P_L \xrightarrow{L \to \infty} 3^L\frac{ 3L}{2} \left[ (t-1)^2(3t-1) + \mathcal{O}\left(\frac{1}{L} \right) \right]\, . 
\end{equation}
In fact, we could have rediscovered this by looking at the (appropriately normalized) ladder polynomial's graphs. Plotting them, we find this simple asymptotic behavior graphically, see fig \ref{fig:plotLinfty}. 

Remarkably, we find that, in this large loop limit, the polynomial completely factorizes into linear functions with zeros at rational locations. This is not a coincidence and is intimately related to eigenvectors associated with the UV-residue operator we have used to generate the polynomials. We will see how this works in practice at higher multiplicities.

\begin{figure}[t]
  \centering
  \includegraphics[width=0.6\textwidth]{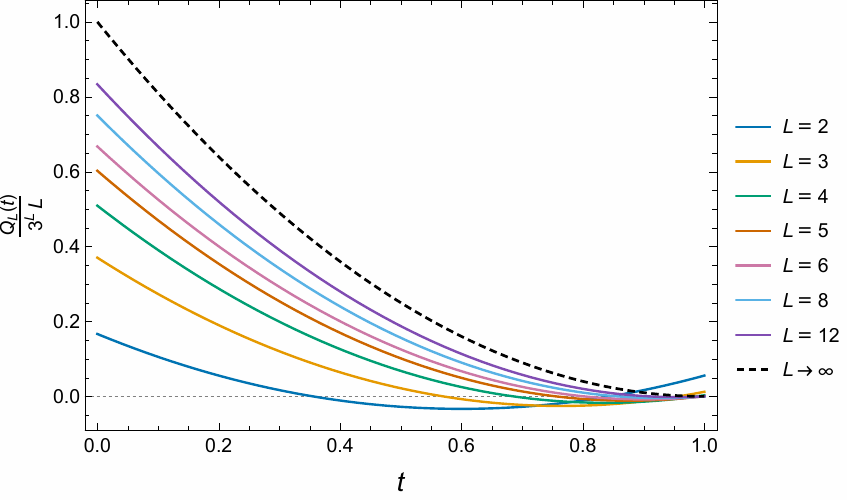}
  \caption{The ladder polynomials for a pair of quarks at the end, normalized by the combinatorial $3^L L$}
  \label{fig:plotLinftyQuarks}
\end{figure}

\paragraph{Quarks in $L\to \infty$ } Following exactly the same procedure as before, we can factorize all quark-ladder leading singularities as 
\begin{equation}
    \mathcal{R}^{(L)}_{q} = \begin{cases}
        \mathcal{A}^{\text{tree}}_{ns}\, u\, Q_L(u) \, , & L \text{ odd} \\
        \mathcal{A}^{\text{tree}}_{s}\, Q_L(\bar{u}) \, , & L \text{ even}
    \end{cases} \, 
\end{equation}
where $Q_L$ are some quadratic polynomials. Plotting them, we find exactly the same pattern as before - the zeros of $Q_L$ asymptote to a unique location, regardless of the helicity sector we are choosing, see fig \ref{fig:plotLinftyQuarks}.
Again, exactly as it happened for gluons, the combinatorics of their coefficients can be captured by an all-loop formula obtained by induction, which reads
\begin{equation}
    Q_L(t) = 1+\left(3^L-1\right)(t-1)+\left[(L-1)\,3^L+1\right](t-1)^2 \, .
    \label{eq:QuarksPoly}
\end{equation}
In the limit as $L\to \infty$, we get
\begin{equation}
    Q_L(t) \xrightarrow{L\to \infty } 3^L L \left[  (t-1)^2 + \mathcal{O}\left( \frac{1}{L} \right) \right]\, , 
\end{equation}
so, unlike the gluon ladders, both zeros collapse onto the collinear point $t=1$, as we can see graphically in the figure above. As mentioned above, we conjecture that, exactly as for one-loop amplitudes, these polynomials are central for determining the lower-weight contributions of the corresponding amplitudes and thus they provide us with a first step towards meaningfully addressing the $L \to \infty$ limit in QCD through possibly some resummation procedure.  Moreover, even though, as in the gluon case, we have an operational understanding of how these zeros come to life from the eigenvectors of this bridge operator, it would be fascinating to see them emerge from some effective description directly at $L=\infty$. We leave both these explorations for future work.

\subsection{Five points and beyond: Generalized ladder saturation}
\label{subsec:5pt-saturation}

At five points and beyond, the picture changes - successive applications of BCFW bridges land us on an increasingly bigger space of prefactors for which the $f(u_{ij})$ in Eq.\eqref{eq:mhvLSdecomp} are rational functions for any choice of cross-ratios. To test a similar saturation to the one at four points, we have checked linear independence of prefactors up to 25 loops. Even though this does not constitute a proof for the lack of lack of saturation, it suggests that our naive understanding above does not trivially apply to these prefactors. Nevertheless, this is consistent with the most straightforward expectation that provided no bound in degrees for the numerator and denominator, the space of such functions does not need to be finite dimensional.

In spite of this, there are still classes of diagrams whose leading singularities live in a finite-dimensional space. This happens very naturally for diagrams which are generalizations of ladders for higher multiplicity and thus we shall refer to them as \textbf{generalized ladders}. To see how they arise, let us start by considering the top cell of $G(2,5)$ with two cycles. This diagram is associated to non-split MHV and evaluates to
\begin{equation}
  \vcenter{\hbox{\begin{tikzpicture}[scale=0.8]
    \coordinate (v1) at (180:1);
    \coordinate (v2) at (108:1);
    \coordinate (v3) at (36:1);
    \coordinate (v4) at (-36:1);
    \coordinate (v5) at (-108:1);
    \coordinate (t1) at ($(v3)+(1.2,0)$);
    \coordinate (b1) at ($(v4)+(1.2,0)$);
    \coordinate (v1aux) at ($(v1)+(180:1)$);
    \coordinate (v2aux) at ($(v2)+(108:1)$);
    \coordinate (v5aux) at ($(v5)+(-108:1)$);
    \coordinate (t1aux) at ($(t1)+(45:1)$);
    \coordinate (b1aux) at ($(b1)+(-45:1)$);
    \draw[very thick, intRarrow] (v1)--(v5);
    \draw[very thick, intRarrow] (v5)--(v4);
    \draw[very thick, intRarrow] (v4)--(v3);
    \draw[very thick, intRarrow] (v3)--(v2);
    \draw[very thick, intRarrow] (v2)--(v1);
    \draw[very thick, intRarrow] (v3)--(t1);
    \draw[very thick, intRarrow] (b1)--(v4);
    \draw[very thick, intRarrow] (t1)--(b1);
    \draw[very thick, extLarrow] (v1)--(v1aux);
    \draw[very thick, extRarrow] (v2)--(v2aux);
    \draw[very thick, extLarrow] (t1)--(t1aux);
    \draw[very thick, extRarrow] (b1)--(b1aux);
    \draw[very thick, extRarrow] (v5)--(v5aux);
    \draw[fill, thick] (v1) circle (0.2);
    \draw[fill=white, thick] (v2) circle (0.2);
    \draw[fill=white, thick] (v3) circle (0.2);
    \draw[fill, thick] (v4) circle (0.2);
    \draw[fill=white, thick] (v5) circle (0.2);
    \draw[fill, thick] (t1) circle (0.2);
    \draw[fill=white, thick] (b1) circle (0.2);
    \node at ($(v1aux)+(180:0.3)$) {$1$};
    \node at ($(v2aux)+(108:0.35)$) {$2$};
    \node at ($(t1aux)+(45:0.35)$) {$3$};
    \node at ($(b1aux)+(-45:0.35)$) {$4$};
    \node at ($(v5aux)+(-108:0.35)$) {$5$};
  \end{tikzpicture}}}
  = \text{PT}_{13}\, u^4 v^4 \, , \quad u = \frac{\ab{12}\ab{35}}{\ab{13}\ab{25}} \, , \quad v = \frac{\ab{23}\ab{45}}{\ab{24}\ab{35}} \, .
\end{equation}
In the form above, the diagram can clearly be decomposed into an inverse soft-factor (ISF) acting on a four-point one-loop diagram. In the expression, this corresponds to
\begin{equation}
	\text{PT}_{13}\, u^4 v^4 = \underbrace{\frac{\ab{52}}{\ab{51}\ab{12}}}_{\text{ISF}} \left(\frac{\ab{12}}{\ab{52}}\right)^{4} \times \underbrace{\frac{\ab{35}^4}{\ab{23}\ab{34}\ab{45}\ab{52}}\, v^4}_{\text{one-loop box}} \, .
\end{equation}
Thus, with this decomposition, it is easy to check that any $(3,4)$ bridge commutes with the ISF, so for some penta-ladder diagrams we will always get an ISF acting on a four-point ladder polynomial. Denoting by $L_v$ the number of bridges in the $(3,4)$ direction, this yields
\begin{equation}
\vcenter{\hbox{\begin{tikzpicture}[scale=0.8]
    \coordinate (v1) at (180:1);
    \coordinate (v2) at (108:1);
    \coordinate (v3) at (36:1);
    \coordinate (v4) at (-36:1);
    \coordinate (v5) at (-108:1);
    \coordinate (t1) at ($(v3)+(1.2,0)$);
    \coordinate (b1) at ($(v4)+(1.2,0)$);
    \coordinate (t2) at ($(v3)+(3.8,0)$);
    \coordinate (b2) at ($(v4)+(3.8,0)$);
    \coordinate (t3) at ($(v3)+(5.0,0)$);
    \coordinate (b3) at ($(v4)+(5.0,0)$);
    \coordinate (v1aux) at ($(v1)+(180:1)$);
    \coordinate (v2aux) at ($(v2)+(108:1)$);
    \coordinate (v5aux) at ($(v5)+(-108:1)$);
    \coordinate (t3aux) at ($(t3)+(45:1)$);
    \coordinate (b3aux) at ($(b3)+(-45:1)$);
    \draw[very thick, intLarrow] (v1)--(v2);
    \draw[very thick, intLarrow] (v2)--(v3);
    \draw[very thick, intLarrow] (v3)--(v4);
    \draw[very thick, intLarrow] (v4)--(v5);
    \draw[very thick, intLarrow] (v5)--(v1);
    \draw[very thick, intLarrow] (t1)--(v3);
    \draw[very thick, intLarrow] (v4)--(b1);
    \draw[very thick, intLarrow] (b1)--(t1);
    \draw[very thick] (t1)--($(t1)+(0.7,0)$);
    \draw[very thick] (b1)--($(b1)+(0.7,0)$);
    \draw[very thick] (t2)--($(t2)-(0.7,0)$);
    \draw[very thick] (b2)--($(b2)-(0.7,0)$);
    \node at ($(t1)!0.5!(b2)$) {$\cdots$};
    \draw[very thick] (b2)--(t2);
    \draw[very thick] (t2)--(t3);
    \draw[very thick] (b3)--(b2);
    \draw[very thick ] (t3)--(b3);
    \draw[very thick, extLarrow] (v1)--(v1aux);
    \draw[very thick, extRarrow] (v2)--(v2aux);
    \draw[very thick ] (t3)--(t3aux);
    \draw[very thick] (b3)--(b3aux);
    \draw[very thick, extRarrow] (v5)--(v5aux);
    \draw[fill, thick] (v1) circle (0.2);
    \draw[fill=white, thick] (v2) circle (0.2);
    \draw[fill=white, thick] (v3) circle (0.2);
    \draw[fill, thick] (v4) circle (0.2);
    \draw[fill=white, thick] (v5) circle (0.2);
    \draw[fill, thick] (t1) circle (0.2);
    \draw[fill=white, thick] (b1) circle (0.2);
    \draw[fill=white, thick] (t2) circle (0.2);
    \draw[fill, thick] (b2) circle (0.2);
    \draw[fill, thick] (t3) circle (0.2);
    \draw[fill=white, thick] (b3) circle (0.2);
    \node at ($(v1aux)+(180:0.3)$) {$1$};
    \node at ($(v2aux)+(108:0.35)$) {$2$};
    \node at ($(t3aux)+(45:0.35)$) {$3$};
    \node at ($(b3aux)+(-45:0.35)$) {$4$};
    \node at ($(v5aux)+(-108:0.35)$) {$5$};
  \end{tikzpicture}}}  =
  \begin{cases}
      \text{PT}_{13}\, u_3^4\, v P_{L_v+1}(v) \, , L_v \text{ even}\\
      \text{PT}_{14}\, u_4^4\, P_{L_v+1}(\bar{v}) \, , L_v \text{ odd}\\
  \end{cases}
\end{equation}
with $P_L$ the four-point ladder polynomials of the previous section,  and
\begin{equation}
	 u_i = \frac{\ab{12}\ab{i5}}{\ab{1i}\ab{25}} \,.
\end{equation}
We see then that adding an inverse soft-factor at the end of a ladder diagram preserves the polynomial structure found at four points. This obviously also holds for the bridges in the $(5,1)$ direction. Doing $L_u$ of them, we obtain
\begin{equation}
  \text{PT}_{j3}\, v_j^4\, P_{L_u+1}(t_j) \, , \quad j \in \{1,5\} \, , \quad v_j = \frac{\ab{23}\ab{4j}}{\ab{24}\ab{3j}} \, , \quad t_1 = u_4 \, , \quad t_5 = 1/u_4 \, ,
\end{equation}
where $j=1$ for even $L_u$ and $j=5$ for odd $L_u$, such that $v_5 = v$. This follows from the previous case because the penta-box satisfies a reflection symmetry $1 \leftrightarrow 3$, $4 \leftrightarrow 5$, which acts on the cross-ratios as $u \leftrightarrow v_1 $ and $v \leftrightarrow u_4 $. Thus, the $(5,1)$ bridges act on the cross-ratios $(v_1,u_4)$ exactly as $(3,4)$ bridges act on $(u,v)$.

Now, it is easy to see that the clean separation above into an ISF plus a bridge is only possible when one of the pre-factors is raised to the power four and we only shift the other one. If we start increasing \textbf{both} $L_u$ and $L_v$, the factorized structure above is lost and we get a mixed polynomial of $u$ and $v$. For example, for $L_u = L_v = 2$, we get
\begin{equation}
\vcenter{\hbox{\begin{tikzpicture}[scale=0.75]
    \coordinate (t0) at (-3.6,0.6);
    \coordinate (t1) at (-2.4,0.6);
    \coordinate (tl) at (-1.2,0.6);
    \coordinate (m)  at (0,0.6);
    \coordinate (t3) at (1.2,0.6);
    \coordinate (t4) at (2.4,0.6);
    \coordinate (t5) at (3.6,0.6);
    \coordinate (b0) at (-3.6,-0.6);
    \coordinate (b1) at (-2.4,-0.6);
    \coordinate (bl) at (-1.2,-0.6);
    \coordinate (br) at (0,-0.6);
    \coordinate (b3) at (1.2,-0.6);
    \coordinate (b4) at (2.4,-0.6);
    \coordinate (b5) at (3.6,-0.6);
    \coordinate (t0aux) at ($(t0)+(135:1)$);
    \coordinate (maux)  at ($(m)+(90:1)$);
    \coordinate (t5aux) at ($(t5)+(45:1)$);
    \coordinate (b5aux) at ($(b5)+(-45:1)$);
    \coordinate (b0aux) at ($(b0)+(-135:1)$);
    \draw[very thick, intRarrow] (t1)--(t0);
    \draw[very thick, intRarrow] (t1)--(tl);
    \draw[very thick, intRarrow] (m)--(tl);
    \draw[very thick, intRarrow] (m)--(t3);
    \draw[very thick, intRarrow] (t4)--(t3);
    \draw[very thick, intRarrow] (t4)--(t5);
    \draw[very thick, intRarrow] (b0)--(b1);
    \draw[very thick, intRarrow] (bl)--(b1);
    \draw[very thick, intRarrow] (bl)--(br);
    \draw[very thick, intRarrow] (b3)--(br);
    \draw[very thick, intRarrow] (b3)--(b4);
    \draw[very thick, intRarrow] (b5)--(b4);
    \draw[very thick, intRarrow] (t0)--(b0);
    \draw[very thick, intRarrow] (b1)--(t1);
    \draw[very thick, intRarrow] (tl)--(bl);
    \draw[very thick, intRarrow] (br)--(m);
    \draw[very thick, intRarrow] (t3)--(b3);
    \draw[very thick, intRarrow] (b4)--(t4);
    \draw[very thick, intRarrow] (t5)--(b5);
    \draw[very thick, extLarrow] (t0)--(t0aux);
    \draw[very thick, extRarrow] (m)--(maux);
    \draw[very thick, extLarrow] (t5)--(t5aux);
    \draw[very thick, extRarrow] (b5)--(b5aux);
    \draw[very thick, extRarrow] (b0)--(b0aux);
    \draw[fill, thick] (t0) circle (0.2);
    \draw[fill=white, thick] (t1) circle (0.2);
    \draw[fill, thick] (tl) circle (0.2);
    \draw[fill=white, thick] (m) circle (0.2);
    \draw[fill, thick] (t3) circle (0.2);
    \draw[fill=white, thick] (t4) circle (0.2);
    \draw[fill, thick] (t5) circle (0.2);
    \draw[fill=white, thick] (b0) circle (0.2);
    \draw[fill, thick] (b1) circle (0.2);
    \draw[fill=white, thick] (bl) circle (0.2);
    \draw[fill, thick] (br) circle (0.2);
    \draw[fill=white, thick] (b3) circle (0.2);
    \draw[fill, thick] (b4) circle (0.2);
    \draw[fill=white, thick] (b5) circle (0.2);
    \node at ($(t0aux)+(135:0.35)$) {$1$};
    \node at ($(maux)+(90:0.35)$) {$2$};
    \node at ($(t5aux)+(45:0.35)$) {$3$};
    \node at ($(b5aux)+(-45:0.35)$) {$4$};
    \node at ($(b0aux)+(-135:0.35)$) {$5$};
  \end{tikzpicture}}}  =
  \begin{aligned}
  	&\text{PT}_{13}\, uv\,(-20 - 1020 u + 1020 u^2 \\
  				   &+1170 u v + 684 u^2 v - 1704 u^3 v \\
  				   &- 1980 u^2 v^2 + 1704 u^3 v^2 + 147 u^3 v^3)
  \end{aligned} \, .
\end{equation}
Remarkably, it turns out that these polynomials can also be captured by a single all-loop structure. However, in this case, the general finite-$L$ formula is not particularly enlightening, so we will give an intuitive explanation for how the large $L$ expressions arise as an eigenvalue problem on the BCFW bridge operations. 

At four points, since any leading singularity was a polynomial of only one cross-ratio, it was natural to see how BCFW bridges acted on $\text{PT} \times u^k$. However, as we saw this did not leave the degree invariant, but instead closed on a linear space. Since these operators act on the space of polynomials, it is much more natural to decompose the polynomials instead into building blocks that are the eigenvectors of the bridge operators. With this in mind, we start by decomposing the five-point leading singularities as
\begin{equation}
	\text{LS}(L_u,L_v) = \sum_{k+j \leq 3} a_{k,j}(L_u, L_v)\, B_{kj} \, ,
	\label{eq:LSbasis}
\end{equation}
where the $a_{kj}$ are numerical coefficients that depend on the numbers of bridges $L_u$ and $L_v$, and $B_{kj}$ the natural eigenvectors of the bridge operators in $(3,4)$ and $(5,1)$. Contrasting with the four point case, we now need to consider four helicity sectors instead of two since we would like to describe these expressions for a fixed labels of the external leg. Nevertheless, all sectors admit similar decompositions,
\begin{equation}
	B_{kj} =
	\begin{cases}
		\text{PT}_{13}\, u v\, [1-u]^k\, [u(1-v)]^j \, , & L_u \text{ even},\ L_v \text{ even} \, , \\
		\text{PT}_{35}\, v\, [1-\tfrac{1}{u}]^k\, [1-v]^j \, , & L_u \text{ odd},\ L_v \text{ even} \, , \\
		\text{PT}_{14}\, u_4\, [1-u_4]^k\, [u_4(1-\tfrac{1}{v})]^j \, , & L_u \text{ even},\ L_v \text{ odd} \, , \\
		\text{PT}_{45}\, [1-\tfrac{1}{u_4}]^k\, [1-\tfrac{1}{v}]^j \, , & L_u \text{ odd},\ L_v \text{ odd} \, ,
	\end{cases}
\end{equation}
and we will not distinguish them in the following discussion. We chose this decomposition because under a $(5,1)$ bridge only the $k$ index changes, while under a $(3,4)$ bridge only the $j$ index changes. 

Now, let us see how BCFW bridges act on these objects. Let us define $D_u$ the operation of attaching a $(5,1)$ bridge, and by $D_v$ that of attaching a $(3,4)$ bridge. These two commute and each of them change the $B_{kj}$ as follows,
\begin{equation}
	D_u\, B_{kj} = \binom{3}{k} \sum_{m=0}^{3-k-j} (-1)^m \binom{3-k-j}{m}\, B_{k+m,j} \, ,
\end{equation}
and analogously for $D_v$ with $k \leftrightarrow j$. The eigenvalues of this operator are therefore $1$ and $3$. It is not hard to see that the large-$L$ behavior is controlled by $3$ - the largest one, which is degenerate in $k=1$ and $k=2$. Crucially, though, since $D_u$ is degenerate, we see that by applying $D_u$ repeatedly, the result is not a trivial eigenvector decomposition. For example, 
\begin{equation}
\begin{cases}
	D_u\, B_{11} = 3 \left( B_{11} - B_{21} \right)  \\
	D_u\, B_{21} = 3\, B_{21}
\end{cases}
	 \Rightarrow \quad
	D_u^{\,L_u}\, B_{11} = 3^{L_u} \left( B_{11} - L_u\, B_{21} \right) ,
	\label{eq:jordanblock}
\end{equation}
Thus, each application of $D_u$ creates an extra linear growth in $L_u$, besides the already exponential one. Because of this linear growth, there are three interesting limits we can consider
\begin{equation}
	\begin{cases}
		\text{LS}(L_u,0) \, , & L_u \to \infty \, , \\
		\text{LS}(0,L_v) \, , & L_v \to \infty \, , \\
		\text{LS}(L_u,L_v) \, , & L_u, L_v \to \infty \, .
	\end{cases}
\end{equation}
The first limit is given by acting with $D_u^{L_u}$. Only the eigenvectors of $D_u$ from Eq.\eqref{eq:jordanblock} survive, and we find
\begin{equation}
	\text{LS}(L_u,0) \sim 3^{L_u}\, L_u \left[ B_{20} - \tfrac{3}{2} B_{30} - B_{21} \right] .
\end{equation}
For even $L_u$, this becomes
\begin{equation}
	\frac{\text{LS}(L_u,0)}{\text{PT}_{13}} \sim 3^{L_u} L_u \, v_1^4\; u_4 (1-u_4)^2 (3u_4 - 1) \, .
\end{equation}
The second limit follows from reflection symmetry, which exchanges $D_u$ and $D_v$,
\begin{equation}
	\frac{\text{LS}(0,L_v)}{\text{PT}_{13}} \sim 3^{L_v}\, L_v \left[ B_{02} - \tfrac{3}{2} B_{03} - B_{12} \right]	= 3^{L_v}\, L_v u^4 v (1-v)^2 (3v - 1) \, .
\end{equation}
Note that, these first two simply reduce to the respective four-point limits of the ladder polynomials, $t P_{L+1}(t) \simeq (-3)^{L}\, \tfrac{9}{2}\, L\, t(1-t)^2(3t-1)$, with the appropriate variables, exactly as we would naively expect.  

Finally, the new structure at five points that is not inherited from four points is the third limit above. In that case, the leading singularity is given by
\begin{equation}
	\text{LS}(L_u,L_v) \sim 3^{L_u+L_v} \left[L_u B_{21} + L_v B_{12} \right] .
\end{equation}
For even $L_u$ and $L_v$ this reads
\begin{equation}
	\frac{\text{LS}(L_u,L_v)}{\text{PT}_{13} } \sim 3^{L_u+L_v} u^2 v (1-u)(1-v) \left[ L_u (1-u) + L_v\, u(1-v) \right].
\end{equation}
Remarkably, once again we find not only a factorization in the large loop limit, but also that their building blocks are linear monomials with simple zeros in $1$ and $0$. The new structure we have when compared with the four point case is that the zero at $u,v = 1/3$ has been replaced by a one parameter line at $L_u (1-u) + L_v\, u(1-v) = 0$. Structurally, this is new at five points and is a consequence of having two different meaningful large loop limits to address.

It is fascinating that even though finite loop orders seem to suggest a hopeless combinatorial complexity, this recursive way of building the leading singularities organizes them into tractable building blocks, as in equation \eqref{eq:LSbasis}. In fact, for any MHV leading singularity, there are analogous generalized ladders for which a large $L$ limit yields similarly striking simplifications. These simplifications do not appear to extend to more general on-shell diagrams, such as those that resemble ``sheets''. Still, understanding which structures survive at large $L$, and why, may help identify the right language for describing this limit in the full amplitude. More concretely, we note that these ladder diagrams are ubiquitous in the study of Regge-limits and thus it would be interesting to see how these new higher multiplicity results can inform resummation of large logarithms. We leave this for future work.

\subsubsection*{Beyond MHV}

In this last part, we will have a first look at how these simplifications also affect other helicity sectors. The first nontrivial case is that of six-point NMHV diagrams. Contrary to MHV, where expressions are holomorphic and factoring out the Parke-Taylor factor leaves us with a much more constrained problem, in NMHV it is not, a priori, so clear how to proceed. However, just by proceeding in an analogous way as for MHV, we find that, diagrammatically, the most natural objects to factor out are the R-invariants corresponding to co-dimension-one cells of $G(3,6)$. For example, in the $---+++$ sector, let us consider one of the R-invariants $R_1$,
\begin{equation}
  R_1 = \vcenter{\hbox{\begin{tikzpicture}[scale=0.8]
    \coordinate (h1) at (120:1.2);
    \coordinate (h2) at (60:1.2);
    \coordinate (h3) at (0:1.2);
    \coordinate (h4) at (-60:1.2);
    \coordinate (h5) at (-120:1.2);
    \coordinate (h6) at (180:1.2);
    \coordinate (r1) at ($(h3)+(-30:1.2)$);
    \coordinate (r2) at ($(h4)+(-30:1.2)$);
    \coordinate (l1) at ($(h5)+(210:1.2)$);
    \coordinate (l2) at ($(h6)+(210:1.2)$);
    \coordinate (h1aux) at ($(h1)+(120:1)$);
    \coordinate (h2aux) at ($(h2)+(60:1)$);
    \coordinate (r1aux) at ($(r1)+(15:1)$);
    \coordinate (r2aux) at ($(r2)+(-75:1)$);
    \coordinate (l1aux) at ($(l1)+(255:1)$);
    \coordinate (l2aux) at ($(l2)+(165:1)$);
    \draw[very thick, intRarrow] (h2)--(h1);
    \draw[very thick, intRarrow] (h2)--(h3);
    \draw[very thick, intRarrow] (h3)--(h4);
    \draw[very thick, intRarrow] (h4)--(h5);
    \draw[very thick, intRarrow] (h6)--(h5);
    \draw[very thick, intRarrow] (h1)--(h6);
    \draw[very thick, intRarrow] (r1)--(h3);
    \draw[very thick, intRarrow] (r1)--(r2);
    \draw[very thick, intRarrow] (h4)--(r2);
    \draw[very thick, intRarrow] (h5)--(l1);
    \draw[very thick, intRarrow] (l1)--(l2);
    \draw[very thick, intRarrow] (h6)--(l2);
    \draw[very thick, extLarrow] (h1)--(h1aux);
    \draw[very thick, extLarrow] (h2)--(h2aux);
    \draw[very thick, extLarrow] (r1)--(r1aux);
    \draw[very thick, extRarrow] (r2)--(r2aux);
    \draw[very thick, extRarrow] (l1)--(l1aux);
    \draw[very thick, extRarrow] (l2)--(l2aux);
    \draw[fill, thick] (h1) circle (0.2);
    \draw[fill=white, thick] (h2) circle (0.2);
    \draw[fill, thick] (h3) circle (0.2);
    \draw[fill=white, thick] (h4) circle (0.2);
    \draw[fill, thick] (h5) circle (0.2);
    \draw[fill=white, thick] (h6) circle (0.2);
    \draw[fill=white, thick] (r1) circle (0.2);
    \draw[fill, thick] (r2) circle (0.2);
    \draw[fill=white, thick] (l1) circle (0.2);
    \draw[fill, thick] (l2) circle (0.2);
    \node at ($(h1aux)+(120:0.35)$) {$1$};
    \node at ($(h2aux)+(60:0.35)$) {$2$};
    \node at ($(r1aux)+(15:0.35)$) {$3$};
    \node at ($(r2aux)+(-75:0.35)$) {$4$};
    \node at ($(l1aux)+(255:0.35)$) {$5$};
    \node at ($(l2aux)+(165:0.35)$) {$6$};
  \end{tikzpicture}}}
  = -\frac{\ab{23}^3\, [56]^3}{\ab{34}\, \langle 2|3+4|5]\, \langle 4|2+3|1]\, s_{234}\, [16]} \, .
\end{equation}
If we then attach multiple helicity-changing BCFW bridges on legs $(3,4)$ as in the five-point case, we get
\begin{equation}
  \vcenter{\hbox{\begin{tikzpicture}[scale=0.8]
    \coordinate (a) at (-0.6,1.6);
    \coordinate (b) at (0.6,1.6);
    \coordinate (c) at (-1.2,0.6);
    \coordinate (g) at (1.2,0.6);
    \coordinate (f) at (-1.2,-0.6);
    \coordinate (h) at (1.2,-0.6);
    \coordinate (d) at (-2.4,0.6);
    \coordinate (e) at (-2.4,-0.6);
    \coordinate (t1) at (2.4,0.6);
    \coordinate (b1) at (2.4,-0.6);
    \coordinate (t2) at (5.0,0.6);
    \coordinate (b2) at (5.0,-0.6);
    \coordinate (aaux) at ($(a)+(120:1)$);
    \coordinate (baux) at ($(b)+(60:1)$);
    \coordinate (daux) at ($(d)+(135:1)$);
    \coordinate (eaux) at ($(e)+(-135:1)$);
    \coordinate (t2aux) at ($(t2)+(45:1)$);
    \coordinate (b2aux) at ($(b2)+(-45:1)$);
    \draw[very thick, intRarrow] (b)--(a);
    \draw[very thick, intRarrow] (a)--(c);
    \draw[very thick, intRarrow] (c)--(f);
    \draw[very thick, intRarrow] (h)--(f);
    \draw[very thick, intRarrow] (g)--(h);
    \draw[very thick, intRarrow] (b)--(g);
    \draw[very thick, intRarrow] (c)--(d);
    \draw[very thick, intRarrow] (e)--(d);
    \draw[very thick, intRarrow] (f)--(e);
    \draw[very thick, intRarrow] (t1)--(g);
    \draw[very thick, intRarrow] (t1)--(b1);
    \draw[very thick, intRarrow] (h)--(b1);
    \draw[very thick, intRarrow] ($(t1)+(0.9,0)$)--(t1);
    \draw[very thick, decoration={markings,mark=at position 0.85 with {\arrow{latex}}},postaction={decorate}] (b1)--($(b1)+(0.9,0)$);
    \draw[very thick, intRarrow] ($(t2)-(0.9,0)$)--(t2);
    \draw[very thick, decoration={markings,mark=at position 0.85 with {\arrow{latex}}},postaction={decorate}] (b2)--($(b2)-(0.9,0)$);
    \draw[very thick, intRarrow] (t2)--(b2);
    \draw[very thick, extLarrow] (a)--(aaux);
    \draw[very thick, extLarrow] (b)--(baux);
    \draw[very thick, extLarrow] (t2)--(t2aux);
    \draw[very thick, extRarrow] (b2)--(b2aux);
    \draw[very thick, extRarrow] (e)--(eaux);
    \draw[very thick, extRarrow] (d)--(daux);
    \draw[fill, thick] (a) circle (0.2);
    \draw[fill=white, thick] (b) circle (0.2);
    \draw[fill=white, thick] (c) circle (0.2);
    \draw[fill, thick] (g) circle (0.2);
    \draw[fill, thick] (f) circle (0.2);
    \draw[fill=white, thick] (h) circle (0.2);
    \draw[fill, thick] (d) circle (0.2);
    \draw[fill=white, thick] (e) circle (0.2);
    \draw[fill=white, thick] (t1) circle (0.2);
    \draw[fill, thick] (b1) circle (0.2);
    \draw[fill, thick] (t2) circle (0.2);
    \draw[fill=white, thick] (b2) circle (0.2);
    \node at ($(aaux)+(120:0.35)$) {$1$};
    \node at ($(baux)+(60:0.35)$) {$2$};
    \node at ($(t2aux)+(45:0.35)$) {$3$};
    \node at ($(b2aux)+(-45:0.35)$) {$4$};
    \node at ($(eaux)+(-135:0.35)$) {$5$};
    \node at ($(daux)+(135:0.35)$) {$6$};
  \end{tikzpicture}}} = R_1 P_L(x_1)\, ,
\end{equation}
where $P_L$ are again the ladder polynomials for even $L$, which in this case are a function of the cross-ratio
\begin{equation}
	x_1 = \frac{\ab{24}\, \langle 3|2+4|1]}{\ab{23}\, \langle 4|2+3|1]} \, .
\end{equation}
This result suggests that this factorization of the loop complexity from the helicity sector is a generic property of infinite action of BCFW bridges. 

In every case we have studied so far, the many-loop complexity of the bridge operation is captured by a set of functions of some fixed cross-ratios, and the helicity part is naturally associated with the diagram with no cycles.  Indeed, in our five point analysis, we have started seeing hints of this generalization, but a complete and simpler helicity-independent picture remains elusive.

\section{Discussion and Outlook}
\label{sec:discussion}

In this work, we have studied leading singularities for amplitudes in QCD using on-shell diagrams. Building on their formulation as differential forms in the Grassmannian \cite{Arkani-Hamed:2012zlh}, we extended both the edge and face variable formulations to describe gauge theories with arbitrary matter content and in particular QCD. We showed how to recursively construct diagrams of higher loop order and higher multiplicity using BCFW bridges and inverse-soft factors, and proposed a way of organizing loop-level unitarity preferring on-shell diagrams over unitarity cuts. The forms we get exhibit higher-order poles at infinity, whose residues give rise to twisted non-planar on-shell diagrams. We provided a differential operator prescription for computing these residues, thereby extending the findings of \cite{Brown:2022wqr} to arbitrary leading singularities in QCD.

We then explored how these poles constrain the structure of leading singularities at arbitrarily high loop orders. At four points, we proved that they span a finite-dimensional space and constructed a complete basis through a loop-by-loop analysis. For ladder on-shell diagrams, we obtained closed-form expressions valid at any loop order, which drastically simplify in the limit $L\to\infty$, factorizing into linear factors with zeros at rational locations. We established that similar simplifications occur for a broader class of diagrams, which we call ``generalized ladders'', and characterized their different $L\to\infty$ limits in terms of an eigenvector problem for a matrix associated with the UV residues of the BCFW bridge operator. These results extend beyond five points and the NMHV sector, suggesting a remarkably simpler picture directly at $L=\infty$.

Our work opens several avenues for further exploration. Having established a way of representing leading singularities of QCD amplitudes, it is natural to ask to what extent this picture can be extended to describe the rational prefactors of lower-transcendental-weight contributions. The absence of conformal invariance suggests that their description requires going beyond the current formulation in terms of Grassmannian forms, possibly through a more general contour prescription. Finding such a prescription at higher loop orders would constitute an important step towards a full amplitude bootstrap program, extending the work done at one loop in \cite{Berger:2006ci}. We expect that such a prescription should also naturally account for one-loop rational amplitudes, such as the all-plus and single-minus amplitudes as these feed into lower weight prefactors at higher loops.

Regarding the second part of our work, there are two directions that we wish to pursue. First, in contrast to $\mathcal{N}=4$ sYM, where leading singularities can be understood as residues of a single form on the Grassmannian, in QCD, the Grassmannian alone does not appear to be sufficient to accommodate all possible residues. In fact, we have recently found evidence that such a unifying object may live in a larger space containing $Gr(k,n)$ as a subspace. This direction is particularly promising at four points, where we have established the saturation of the space of leading singularities and have explicit all-loop expressions for certain families of diagrams. Second, and more speculatively, it would be fascinating to understand how such an object fits into the positive geometry program and whether it could provide a geometric description of QCD loop integrands in four dimensions.

Finally, our all-loop analysis raises several further questions. Our proof of saturation for generalized ladders provides a starting point for extending these results to other helicity sectors. Doing so could also provide better control over more general classes of leading singularities. Furthermore, our closed-form expressions for ladder leading singularities, together with their accompanying transcendental functions, could provide a way of resumming subsets of contributions to QCD amplitudes. This approach would be particularly promising for four-point amplitudes, where we have the most extensive control over the all-loop structure of leading singularities. Studying such resummations, together with the constraints imposed by the cancellation of spurious poles, could shed light on the structure of large logarithms in the multi-Regge limit of QCD amplitudes.

\section*{Acknowledgments}
We thank Nima Arkani-Hamed, Jacob Bourjaily, Dmitry Chicherin, Johannes Henn, Subramanya Hegde, Elia Mazzucchelli, Elizabeth Pratt, Jaroslav Trnka and Chia-Kai Kuo for important and stimulating discussions during the development of this work. 
This work was supported by the European Union (ERC, UNIVERSE PLUS, 101118787). Views and opinions expressed are however those of the authors only and do not necessarily reflect those of the European Union or the European Research Council Executive Agency. Neither the European Union nor the granting authority can be held responsible for them.

\paragraph{On the use of AI.} Throughout this work, we made use of both ChatGPT and Claude Code to assist with computational checks, the development of mathematical proofs, and the presentation of our results. On the computational side, these tools proved particularly useful in performing systematic checks of the formulas presented in this work and in exploring the structure of on-shell diagrams in QCD. We emphasize, however, that their use required substantial human guidance and independent verification at nearly every stage. Regarding the writing of this paper, we used these tools to improve the clarity of the presentation, proofread the text, draw the diagrams and ensure consistency in notation and terminology throughout the manuscript. The authors assume full responsibility for the content of this article.

\appendix

\section{UV residue diagrams}
\label{app:UVDiags}

\input{Sections/DiagramsUVPoles}

\bibliographystyle{JHEP}
\bibliography{refs}

\end{document}